\documentclass[a4paper,11pt]{article}
\usepackage{jheppub} 
\makeatletter
\def\@fpheader{}
\makeatother
\usepackage{lineno}

\usepackage{graphicx}
\usepackage{subcaption}
\usepackage{xcolor}
\usepackage{amsmath}
\usepackage{amsthm}
\usepackage{bm}
\usepackage{bbm}
\usepackage{comment}
\excludecomment{Omitir}

\usepackage{mathdots}
\usepackage{lipsum}
\usepackage{verbatim}
\usepackage{natbib}
\usepackage{nccmath}
\usepackage{physics}

\DeclareMathOperator{\sgn}{sgn}
\newtheorem{theorem}{Theorem}

\usepackage{comment}

\usepackage{amsfonts} 
\DeclareMathSymbol{\shortminus}{\mathbin}{AMSa}{"39}

\title{Spacetime states, temporal entanglement and the Unruh effect}

\author[a]{L. Manzo}
\author[b,c]{and N. L. Diaz}
\affiliation[a]{Departamento de Física, Facultad de Ciencias Exactas (UNLP), La Plata, Argentina.}
\affiliation[b]{Center for Nonlinear Studies, Los Alamos National Laboratory, Los Alamos, New Mexico, USA}
\affiliation[c]{Information Sciences, Los Alamos National Laboratory, Los Alamos, New Mexico, USA}

\emailAdd{lucasmanzo@fisica.unlp.edu.ar}
\emailAdd{nldiaz.unlp@gmail.com}

\abstract{We study the Unruh effect through spacetime states, operators encoding 
quantum correlations across space and time.
To this end, we first extend the recent framework of spacetime quantum mechanics from inertial to non-inertial observers, exploiting the fact that the spacetime quantization does not single out a preferred time direction. We then address the apparent obstruction posed by the Rindler 
horizon through two complementary constructions. First, we consider a spacetime state defined on a strip with compactified Euclidean time and show that its normal modes are off-shell. 
Using their discrete index, we recover Unruh thermality,
the thermofield double state as a time-reversed spacetime
state, and the usual Unruh modes. Second, we use Lorentz boosts, which generate Rindler time
translations within the wedge, to extend the bulk definition
of the Rindler spacetime state to all of Minkowski spacetime.
Partial traces of this global state reveal how spectral
properties and non-Hermiticity encode complementary
information about entanglement and causal propagation
within and across the Rindler horizons.
Finally, we explore spacetime states reduced to worldlines 
of accelerated observers.
We show numerically that the real part of the second R\'enyi
pseudo-entropy grows extensively in proper time when retaining
the full trajectory, while saturating when only the endpoints
are retained.
 This extensive scaling 
coexists with a logarithmic temporal area law as a function of the 
elapsed time measured by an inertial clock meeting the observer at 
both endpoints. Taken together, our results show that the standard canonical 
description of the Unruh effect captures only one aspect 
of a much richer structure of quantum correlations in spacetime.}
\begin{document}
\maketitle
\flushbottom

\section{Introduction}

A central question in quantum mechanics (QM) is what can be
learned about a system as a whole from the way its different
parts are correlated. In quantum field theory (QFT), this
question acquires a particularly interesting geometrical
significance, since subsystems can be naturally associated
with spatial regions. A remarkable example is provided by the area law for the
entanglement entropy of the vacuum
\cite{bombelli1986quantum,srednicki1993entropy,casini2004geometric} and,
more generally, by how the dependence of the entanglement entropy
on the size and shape of spatial regions can encode universal
properties of the underlying theory
\cite{calabrese2004entanglement,casini2007universal,casini2022lectures}.  The connection between
entanglement and geometry is particularly striking in the context of
the AdS/CFT correspondence \cite{maldacena1999large, ryu2006holographic} and has motivated
several proposals for the emergence of space from an underlying
quantum theory
\cite{van2010building,swingle2012entanglement,cao2017space}.
On the other hand, the restriction to a subsystem acquires a direct
physical motivation in the presence of causal horizons. A paradigmatic
example is the Unruh effect \cite{unruh1976notes}, where the thermal
properties of the Minkowski vacuum as seen by a uniformly accelerated
observer can be understood in terms of the entanglement between the
two Rindler wedges.

Interestingly, while the existence of a Rindler horizon depends on
the entire history of the observer, the above description of the
Unruh effect in terms of entanglement relies on a spatial bipartition
of the Minkowski vacuum at a given time. It is then natural to ask
what further insights can be gained by extending the very notion of
a subsystem from spatial regions to arbitrary regions of spacetime,
including causally connected ones. This question is also motivated
by the recent interest in the notion of entanglement between
timelike-separated regions
\cite{doi2023pseudoentropy,harper2023timelike,narayan2023sitter,chu2023time,  heller2025temporal, jiang2025timelike}.
Such an extension, however, faces a basic difficulty in the standard
canonical formulation of QM, where the tensor product structure
underlying the usual notion of a subsystem is defined at a given
time. In particular, while correlators of fields at different
spacetime points are ubiquitous in QFT, the reduced density matrices
from which quantum-informational quantities are traditionally
obtained are associated with spacelike correlators.

\emph{Spacetime states}, the analogues of ordinary quantum states in
the recently developed framework of spacetime quantum mechanics (SQM)
\cite{diaz2023spacetime,diaz2025spacetime,diaz2026unifying}, generalize the notion of a density matrix to directly encode
 correlators between arbitrary events. In this framework, the tensor product structure of the Hilbert
space extends over both space and time. With a discretization
of spacetime understood, one can thus associate a state with
an arbitrary region of spacetime by taking a partial trace
over its complement. Since
correlators of Hermitian operators at different times can be complex,
spacetime states are in general non-Hermitian. One can nevertheless
study their spectral and entropic properties, as well as the
information contained in their non-Hermiticity. Indeed, the relation between two-time spacetime states and timelike
entanglement has been studied in Ref.~\cite{milekhin2025observable}.
A lattice realization for a free scalar field was considered in
Ref.~\cite{wang2026timelike}. We refer the reader to  Ref.~\cite{diaz2026unifying} for a detailed comparison among 
spacetime approaches to QM.

In this work we revisit the Unruh effect from the perspective
of spacetime states, asking how the familiar entanglement
between the two Rindler wedges fits into the more general
structure of quantum correlations across space and time. 
To this end, we first extend the formulation of SQM for
relativistic quantum fields, so far restricted to inertial
observers \cite{diaz2023spacetime}, to non-inertial observers.
This extension relies on an interesting property of the
spacetime quantization scheme developed in
Ref.~\cite{diaz2023spacetime}. Namely, the canonical algebra
is independent of the choice of a time direction, while
this choice enters directly into the definition of the
spacetime state.
Indeed, the classical action admits an operator counterpart
on the spacetime Hilbert space, referred to as the
\emph{quantum action} (QA) $\mathcal{S}$
\cite{diaz2021spacetime,diaz2021path}, in terms of which the
spacetime state describing the vacuum is formally given by
$\mathcal{R}\propto e^{i\mathcal{S}}$. When written in phase-space variables, the QA depends
explicitly on the vector $n^\mu$ defining the Hamiltonian
time direction. We can thus allow $n^\mu$ to depend on
the spacetime point, accounting for the local notion of
time of a non-inertial observer, without changing the underlying Hilbert space.
Related to the role of $n^\mu$ is our treatment of the
Rindler horizons. Indeed, while Rindler coordinates cover only a wedge,
the vector field $n^\mu$ defining the Rindler time direction
generates Lorentz boosts throughout Minkowski spacetime
(or Euclidean rotations in imaginary time).
 We exploit this fact to extend the spacetime
description beyond the original wedge and study quantum
correlations both within and across the Rindler horizons.

\begin{figure}[t!]
    \centering
\includegraphics[width=\linewidth]{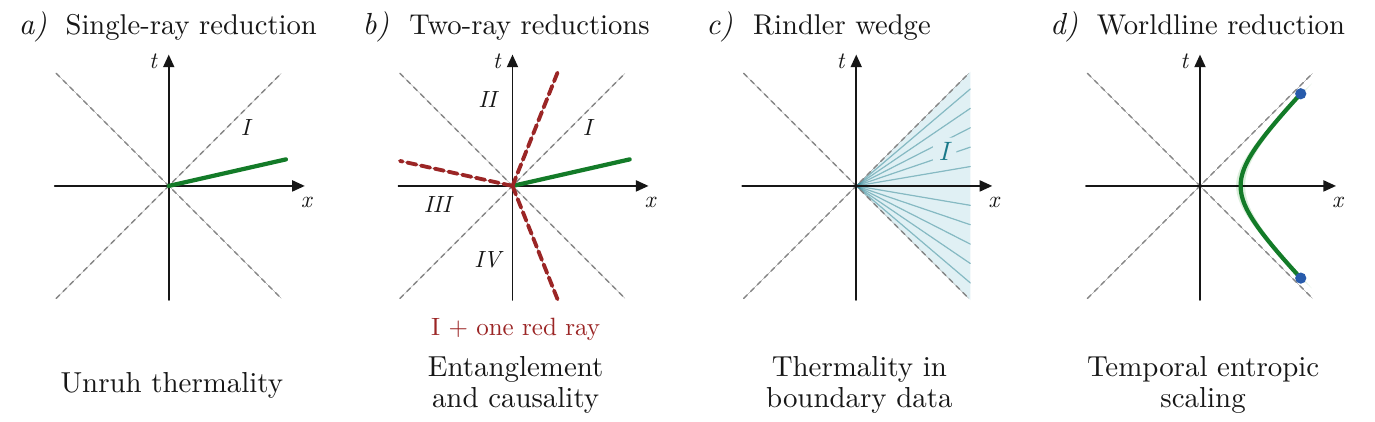}
    \caption{While ordinary density matrices describe spatial regions, spacetime states allow us to consider regions extended in time. Here we depict the different spacetime reductions studied in this work.
(a)  A single-ray reduction, recovering a standard density matrix
corresponding to the usual Unruh thermal state.
(b) Two-ray reductions involving different regions of Minkowski spacetime,
allowing us to explore entanglement and causal structure.
(c) Reduction to many rays in region I and the complete Rindler wedge.
(d) Reduction along the trajectory of an accelerated observer, for which
we compare the entropic properties of the full trajectory (green curve)
with those of its endpoints (blue dots).}
\label{fig:spacetime_reductions}
    \label{fig:reductionsscheme}
\end{figure}

To illustrate more explicitly the types of questions we wish
to address, let us consider the different spacetime reductions
depicted in Figure~\ref{fig:spacetime_reductions}.
In $1+1$ dimensions, the usual thermal density matrix associated
with the Unruh effect describes the field on a single ray of
constant Rindler time in the right wedge. Together with the
opposite ray in the left wedge (region~III), this ray defines
the familiar spatial bipartition of the Minkowski vacuum.
What further insights can we gain by allowing the second ray
to lie elsewhere in spacetime? For instance, we may consider
a second ray in the same wedge at a later Rindler time, or
even beyond the future or past horizon. It is then interesting to ask
which properties of the corresponding spacetime states reflect
the fundamentally different causal relations between these regions.
Moreover, by retaining all rays in the right wedge, we can ask
in what sense the spacetime state of the complete wedge is thermal.
Finally, a particularly natural spacetime region to consider in
the context of the Unruh effect is the worldline of the accelerated
observer itself. Here we are interested in understanding the role
played by a state representing the observer's complete history. In
particular, we may ask, what information is retained by the spacetime state
associated with an entire trajectory that is lost upon restricting
it to its endpoints?

The manuscript is organized as follows. In
Section~\ref{sec:introspacetimeqm} we briefly introduce the
framework of SQM and the notion of spacetime states. In
Section~\ref{sec:formalism} we develop the spacetime formalism
for arbitrary coordinates and non-inertial observers, both at
the classical and quantum levels. Section~\ref{sec:unruh} is
devoted to Rindler observers and the Unruh effect. We first
present a Euclidean construction through which we recover
several familiar features of the Unruh effect (Section~\ref{sec:unruheuclidean}).
We then introduce a global Lorentzian spacetime state and study
its reductions to different regions of Minkowski spacetime
(Section~\ref{sec:unruhlorentz}). In Section~\ref{sec:worldline} we consider
reductions along the worldline of an accelerated observer and
investigate numerically their entropic properties. Finally,
in Section~\ref{sec:conclusions} we present our conclusions and discuss future
perspectives. Appendices contain further details, including mathematical regularizations and a description of our numerical methods. \\

\section{Preliminaries: Introduction to spacetime states}\label{sec:introspacetimeqm}

In this opening section we briefly introduce the recent framework of spacetime quantum mechanics (SQM) \cite{diaz2023spacetime,diaz2025spacetime,diaz2026unifying}. The present discussion is mostly based on Ref.~\cite{diaz2026unifying}, while its application to QFT follows Ref.~\cite{diaz2023spacetime}. The central idea of SQM is that, while an ordinary density matrix packages correlation data on a spatial slice, one can introduce a spacetime state packaging correlation data across arbitrary spacetime points. This allows one to define entropy-like and correlation measures for arbitrary spacetime reductions, including timelike-separated ones. In relativistic theories these quantities are closely connected with recent proposals for entanglement in time and, in particular settings, with the timelike pseudoentropy obtained by analytic continuation \cite{milekhin2025observable}. See Ref.~\cite{diaz2026unifying} for an explicit comparison among related proposals.

Let us begin our discussion with a simple comparison with standard QM.
Ordinary quantum states are defined in a single Cauchy surface or on spatial subregions therein. For example, take two disjoint spatial regions $R_1,R_2$ on a common time slice. The corresponding density matrix $\rho_{12}$ is fully defined by the expectation values
\begin{equation}
 \tr\!\left[\rho_{12}(O^{(1)}\otimes O^{(2)})\right]
 =\langle O^{(1)}O^{(2)}\rangle_\rho
 \label{eq:spatial}
\end{equation}
for all $O^{(1)}$ in $R_1$ and $O^{(2)}$ in region $R_2$ and where the brackets on the r.h.s. indicate the expectation value of the Hermitian operator $O^{(1)}O^{(2)}$ ($[O^{(1)},O^{(2)}]=0$) computed with respect to the global state $\rho$. On the l.h.s. we have emphasized that the Hilbert space where these operators act can be formally separated as $h_{R_1}\otimes h_{R_2}$.

\begin{figure}[t!]
    \centering
\includegraphics[width=\linewidth]{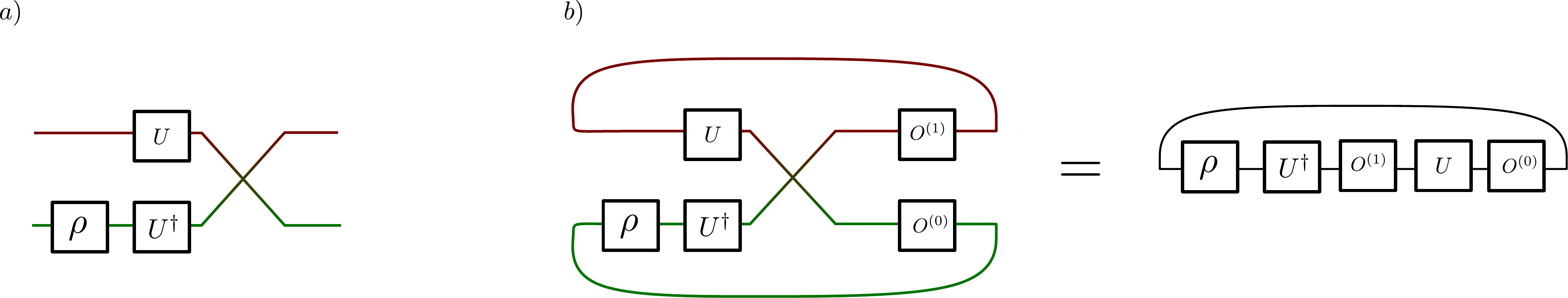}
    \caption{Spacetime state for two-slices and map to the corresponding Wightman function. On panel a) we depict $\mathcal{T}_{0,t}$ with $U\equiv U(t)$. The green lines correspond to $h_0$ and the red ones to $h_1$. The full operator acts on $h\otimes h$. The SWAP operator interchanges the corresponding lines, while the initial state $\rho$ acts on the first slice. On panel b) we depict the trace of the operator multiplied by two operator insertions. This corresponds to closing the lines and we recover Eq.\ \eqref{eq:temporal} diagrammatically. Notice that the trace on the r.h.s. is defined in the standard Hilbert space $h$.}
    \label{fig:discretemap}
\end{figure}

SQM generalizes the previous idea to arbitrary regions of spacetime through objects denoted as spacetime states. The simplest example corresponds to  two time slices separated by a time interval $t$. In this case the spacetime state $\mathcal{T}_{0,t}$ is fully defined by 
\begin{equation}
 \Tr\!\left[\mathcal{T}_{0,t}\,(O^{(0)}\otimes O^{(1)})\right]
 =\langle \hat{T} O^{(1)}_H(t) O^{(0)} \rangle_\rho
 \label{eq:temporal}\,,
\end{equation}
where $O_H(t)=U^\dag(t)OU(t)$, $\hat{T}$ denotes temporal-ordering and $U(t)=e^{-i H t}$ for $H$ time independent. A notion of ordering is required since, contrary to the standard case, in
general $[O^{(1)}_H(t),O^{(0)}]\neq 0$. Notice instead that, for Hermitian
$O^{(0)}$ and $O^{(1)}$, the operator on the l.h.s. is Hermitian, since
$[O^{(0)}_0,O^{(1)}_1]=0$ where we introduced the notation
$O_0\equiv O\otimes\mathbbm{1}$ and
$O_1\equiv\mathbbm{1}\otimes O$. The time-ordered product on the r.h.s.,
however, need not be Hermitian and its expectation value can therefore be
complex. As a consequence, the spacetime state $\mathcal{T}_{0,t}$ is in
general non-Hermitian. In fact, simple conjugation of
Eq.~\eqref{eq:temporal} implies
\begin{equation}\label{eq:temporalinverse}
    {\rm Tr}[\mathcal{T}^\dag_{0,t}\,(O^{(0)}\otimes O^{(1)})]
 =\langle \hat{\bar{T}} O^{(0)}  O^{(1)}_H(t) \rangle_\rho
\end{equation}
 for $\hat{\bar{T}}$ anti-temporal order. For this scenario, one can easily verify that the spacetime state takes the simple form
 \begin{equation}\label{eq:T0t}
     \mathcal{T}_{0,t}=(\rho \otimes \mathbbm{1}) (U^\dag(t) \otimes U(t)) \,\text{SWAP}\,,
 \end{equation}
where $\text{SWAP}|i_0i_1\rangle=|i_1i_0\rangle$ for $|i_0i_1\rangle \equiv |i_0\rangle \otimes |i_1\rangle$  an arbitrary basis of the \emph{extended} Hilbert space $h\otimes h$, where $h$ corresponds to the standard Hilbert space. We refer to previous work for a direct proof, here we simply illustrate the mechanism in tensor network notation in Figure \ref{fig:discretemap}. 
We notice also that Eq.\ \eqref{eq:T0t} implies ${\rm Tr}_{1}[\mathcal{T}_{0,t}]=\rho$, ${\rm Tr}_{0}[\mathcal{T}_{0,t}]=\rho(t)$, namely the fixed-time marginals of a spacetime state are standard quantum states.

Let us now generalize the previous idea to an arbitrary number of times. For a fixed time interval $T$ we consider $N$ equally spaced time-slices so that $T=\epsilon N$. 
Hence, if we denote as $h$ the Hilbert space of a given quantum system, the extended Hilbert space is given by $\mathcal{H}=\otimes_t h_t$. 
We define general spacetime states as follows
\begin{equation}\label{eq:spacetimestN}
    \mathcal{R}=\left[(\rho \,U^\dag(T))\otimes \mathbbm{1}^{\otimes N-1}\right]\,e^{i\mathcal{S}}\,,
\end{equation}
where the operator $\rho \,U^\dag(T)$ acts on the initial slice (with identities otherwise). 
Here we have introduced a \emph{quantum action operator} \cite{diaz2021spacetime, diaz2021path}
\begin{equation}
    e^{i\mathcal{S}}=e^{i\epsilon \mathcal{P}}\otimes_t e^{-i\epsilon H_t}=e^{i\epsilon (\mathcal{P}-\sum_t H_t)}\,,
\end{equation}
with $H$ the Hamiltonian of the system, $\epsilon$ the time spacing and where $e^{i\epsilon \mathcal{P}}$ denotes the time translation operator \emph{across slices}. The latter satisfies
\begin{equation}\label{eq:timetras}
    e^{i\epsilon \mathcal{P}}O_te^{-i\epsilon \mathcal{P}}=O_{t+1}\,,
\end{equation}
for $O_t$ a general operator $O$ acting on the slice $h_t$ (and as an identity otherwise; e.g. for $N=2$, $O_1=\mathbbm{1}\otimes O$).
These translations are geometrical and connect the different Hilbert spaces independently of the Hamiltonian. In particular, for $N=2$ we obtain $e^{i\mathcal{S}}=\text{SWAP}\,e^{-i\epsilon (H\otimes\mathbbm{1}+\mathbbm{1}\otimes H)}$ and we recover Eq.\ \eqref{eq:T0t} for $t=\epsilon$.  We also notice that $\mathcal{T}_{0,t}={\rm Tr}_{\bar{0,t}}[\mathcal{R}]$, namely one can recover $\mathcal{T}_{0,t}$ by reducing $\mathcal{R}$ to  $h_0\otimes h_t$. 
The defining property of $\mathcal{R}$ is that its expectation values are time-ordered Wightman functions, namely
\begin{equation}
    {\rm Tr}\big[\,\mathcal{R}\otimes_t O^{(t)}\,\big]={\rm tr}[\rho\, \hat{T}\prod_t O^{(t)}_H(t)]
\end{equation}
where each Heisenberg-picture operator on the r.h.s. is evaluated
at the time corresponding to its insertion on the l.h.s.
(in units of $\epsilon$). This equation is a direct consequence of the properties of the cyclic operator $e^{i\epsilon\mathcal{P}}$ and of the quantum action and can be proven in analogy with the $N=2$ case depicted in Figure \ref{fig:discretemap}. Let us also comment that one may analogously define ``folded'' spacetime states giving general Wightman functions. In this manuscript we focus on temporal and anti-temporal order.

An interesting consequence of this construction is that one may introduce spectral properties of spacetime states in analogy to those of ordinary density matrices. For example, one can see that
any spacetime state corresponding to a pure initial state and unitary evolution (namely a closed system) has
a single non-vanishing eigenvalue one \cite{diaz2026unifying}. In general, however, the spectrum of a given $\mathcal{R}$ can be negative and even complex, thus codifying temporal behavior.
 One may also consider
pseudo-entropies such as
$S(\mathcal{R})=-{\rm Tr}[\mathcal{R}\log\mathcal{R}]$, which are not ordinary entropies as they can in general be
complex. The non-Hermiticity itself also contains dynamical information. In
particular, Ref.~\cite{milekhin2025observable} introduced the concept of
imagitivity $\|\mathcal{R}-\mathcal{R}^\dagger\|$ (here we focus on the Hilbert-Schmidt norm), a quantity that  bounds expectation values of commutators of operators, in accordance of our discussion above regarding temporal order. 
The standard microcausality condition can then be expressed as
the vanishing of imagitivity outside the light cone, a property
that also holds approximately in discrete models
\cite{diaz2026unifying}. The relation between non-Hermiticity and causal influence
has also been explored in the context of timelike
entanglement and holography
\cite{harper2025non}.
In relativistic QFT these concepts are closely connected with familiar
analytic-continuation constructions, with the moments
${\rm Tr}[\mathcal{R}^n]$ corresponding to the analytic continuation of
spatial R\'enyi moments. In particular, in the $(1+1)$-dimensional CFT
setting, where the R\'enyi moments of a spatial subregion can be expressed
in terms of correlation functions of twist operators inserted at its
endpoints, the pseudo-entropy of suitable two-time reductions
\cite{milekhin2025observable} coincides with the timelike
pseudoentropy introduced in
Refs.~\cite{doi2023pseudoentropy,harper2023timelike}.

The previous considerations hold for arbitrary quantum systems. Let us now focus on relativistic QFTs. For concreteness, we assume that $h$ is the Hilbert space of a scalar QFT in $D=d+1$ Minkowski spacetime. 
The canonical algebra at equal times $[\phi(\textbf{x}),\pi(\textbf{x}')]=i\delta^{(d)}(\textbf{x}-\textbf{x}')$ is then promoted to 
\begin{equation}\label{eq:discretealg}
    [\phi_t(\textbf{x}),\pi_{t'}(\textbf{x}')]=i\delta_{tt'}\delta^{(d)}(\textbf{x}-\textbf{x}')\,,
\end{equation}
where the discrete indices $t,t'$ label the Hilbert spaces $h_t,h_{t'}$ in which the respective operators act. Operators at different times commute since they act on different Hilbert spaces. In particular, $[\phi_t(\textbf{x}),\phi_{t'}(\textbf{x}')]=0$ for all spacetime points. Let us emphasize that the index $t$ is just a label of Hilbert spaces (just as $\textbf{x}$ in standard QFT) and thus unrelated to evolution. Indeed, if we also discretize space, the usual tensor product structure extends to spacetime as
$h=\otimes_{\textbf{x}} h^{\phi}_{\textbf{x}}\to
\mathcal{H}=\otimes_{t,\textbf{x}} h^{\phi}_{t,\textbf{x}}$,
where $h^{\phi}$ is the Hilbert space of a single mode satisfying $[\phi,\pi]=i$.
Thus, even if at first sight it seems that we are imposing a condition stronger than microcausality, this condition is imposed at the kinematic level only. The formalism disentangles the quantization of fields in spacetime from evolution, whose information is contained in the spacetime states themselves.
Now, taking the continuum limit in time,
$\delta_{tt'}/\epsilon\to\delta(t-t')$,
Eq.~\eqref{eq:discretealg} becomes
\begin{equation}\label{eq:algprelim}
    [\phi(x),\pi(x')]=i\delta^{(D)}(x-x')\,,
\end{equation}
with all the other commutators vanishing, where the limit can be taken by redefining $\phi(x)\equiv \phi_t(\textbf{x})/\sqrt{\epsilon}$ and $\pi(x)\equiv \pi_t(\textbf{x})/\sqrt{\epsilon}$. Here $\phi(x)=\phi(t,\textbf{x})$ for $x^\mu=(t,\textbf{x})^\mu$. It is important to remark that this is not the field in the Heisenberg picture, which we will denote as $\phi_H(t,\textbf{x})=e^{iHt}\phi(\textbf{x})e^{-iHt}$. Instead, just as in the discrete case, $t$ simply labels
the time slice at which the field is inserted.

Let us now discuss the map provided by the QA in this case. In order to do so, let us return to discrete time.
The first thing to notice is that we can provide an explicit representation of the generator of time translations 
\begin{equation}
    \mathcal{P}=\sum_t \int d^dx \,\pi_t(\textbf{x})\dot{\phi}_t(\textbf{x})
\end{equation}
with the discrete derivative defined as 
$\dot{\phi}_t(\textbf{x})=\sum_{t',n} \frac{i\epsilon\omega_n}{T} e^{i\omega_n (t-t')\epsilon}\phi_{t'}(\textbf{x})$ for $\omega_n= \frac{2\pi n}{T}$ (and for odd $N$). Notably, $\mathcal{P}$ takes the form of the classical Legendre transform. One can check that it satisfies all the properties of the SWAP concatenation, in particular leading to \eqref{eq:timetras}. Moreover, the QA takes the form 
\begin{equation}
    \mathcal{S}=\sum_t \epsilon \int d^dx \,\Big[\pi_t(\textbf{x})\dot{\phi}_t(\textbf{x})-\mathcal{H}_t(\textbf{x})\Big]
\end{equation}
for $\mathcal{H}_t(\textbf{x})$ the Hamiltonian density, an operator acting on $h_t$. Remarkably, the QA has the form of the action of classical mechanics but where all fields are quantum operators. The map of Figure \ref{fig:discretemap} now leads to
\begin{equation}\label{eq:fieldcorreldiscrete}
\begin{split}
     {\rm Tr}\Big[|\phi(\textbf{x})\rangle_0 \langle \phi(\textbf{x})|e^{i\mathcal{S}}\phi_{t_1}(\textbf{x}_1)\phi_{t_2}(\textbf{x}_2)... \phi_{t_n}(\textbf{x}_n)\Big]\\=\langle \phi(\textbf{x}),T|\hat{T}\phi_H(t_1,\textbf{x}_1)\phi_H(t_2,\textbf{x}_2)... \phi_H(t_n,\textbf{x}_n)|\phi(\textbf{x})\rangle
\end{split}
\end{equation}
where, on the r.h.s., time is measured in units of $\epsilon$, $\hat{T}$ denotes the time ordering operator and $|\phi(\textbf{x})\rangle$ is an eigenstate of the field at a given time. If in addition we add a small imaginary time to the Hamiltonian, and consider large time limit, one recovers vacuum correlation functions. For this reason, with the proper limits understood, one can directly take
$\mathcal{R}\propto e^{i\mathcal{S}}$ as the \emph{vacuum spacetime state}.

At this point, it is worth making a few comments on the similarities of this results and the corresponding expression in the Path Integral (PI) formulation. Firstly, let us emphasize that Eq.\ \eqref{eq:fieldcorreldiscrete} is not a PI. As a matter of fact, the most natural ways to prove \eqref{eq:fieldcorreldiscrete} are either the one presented in Figure \ref{fig:discretemap} or through (for free theories) the diagonalization of the QA operator; see example below. In other words, the result  \eqref{eq:fieldcorreldiscrete} is grounded in Hilbert space techniques (see \cite{diaz2023spacetime} for details). On the other hand, one can attempt to expand the trace in some basis and compute it explicitly. This second option leads directly to a PI if the basis $\otimes_t |\phi(\textbf{x})\rangle$ of $\mathcal{H}$ is employed. This relation between the spacetime formalism and the PI formulation, explored in detail in \cite{diaz2021path}, is an important proof of consistency between the two approaches. In \cite{diaz2026unifying} the direct relation between folded spacetime states and Schwinger-Keldysh PIs was also discussed.
In what follows, we will only work within the canonical spacetime approach, referring to PIs only when highlighting similarities to the corresponding techniques.

Let us also mention that one can consider a continuum time from the start and recover a map similar to \eqref{eq:fieldcorreldiscrete} by introducing an arbitrary time scale $\tau$ that replaces the role of $\epsilon$ (for continuous time the notion of a single time step becomes meaningless) \cite{diaz2023spacetime}. The generator of time translations takes the form $\mathcal{P}=\int d^Dx \,\pi(x)\dot{\phi}(x)$ and has units of $\operatorname{time}^{-1}$, while $\tau \mathcal{P}$ is adimensional. In the following we will employ this continuum formalism; we refer to \cite{diaz2021path} and \cite{diaz2023spacetime} for more mathematical details. It is also instructive to showcase the diagonalization of a quantum action. Consider the example of a Klein-Gordon theory, which in the continuum case takes the form $\mathcal{S}=\int d^Dx\, \big(\pi(x)\dot{\phi}(x)-\frac{1}{2}\pi^2-\frac{1}{2}(\boldsymbol{\nabla}\phi)^2-\frac{1}{2}m^2\phi^2\big)$. This operator can be diagonalized by considering the expansions
\small
\begin{equation}
      \phi(x)\!=\!\int \!\frac{d^Dp}{(2\pi)^D \sqrt{2E_{\textbf{p}}}}\!\left[e^{-ipx}a(p)+e^{ipx} a^\dag(p)\right],\;\; \pi(x)\!=\!(-i)\!\int \!\frac{d^Dp}{(2\pi)^D}\sqrt{\frac{E_{\textbf{p}}}{2}}\!\left[e^{-ipx}a(p)-e^{ipx} a^\dag(p)\right],
\end{equation}
\normalsize
where $E_\textbf{p}=\sqrt{\textbf{p}^2+m^2}$ is the relativistic dispersion relation and depends only on the spatial momentum $\textbf{p}$. Instead, the ladder operators are a function of the full $D$-momentum $p$, with $p^0$ arbitrary, thus showcasing that the formalism is intrinsically off-shell. As a matter of fact, the algebra of Eq.\ \eqref{eq:algprelim}, which implies a momentum independent of the field, also
leads to $[a(p),a^\dag(k)]=(2\pi)^D \delta^{(D)}(p-k)$. We see that these are ``extended'' ladder-operators. A direct calculation shows that $\mathcal{S}=\int \frac{d^Dp}{(2\pi)^D}(p^0-E_\textbf{p})a^\dag(p)a(p)$, up to a vacuum energy constant. One can verify that this diagonal form, despite being off-shell, leads directly to Eq.\ \eqref{eq:fieldcorreldiscrete} with the exponential replaced by $e^{i\tau \mathcal{S}}$ and in the small $\tau$ limit.

Let us now discuss Lorentz invariance in the spacetime formalism. Having space and time on an equal footing at the Hilbert space level, with the time coordinate independent of evolution, allows one to define Lorentz transformation  independently of the dynamics. In particular, as the momentum operator $\pi(x)$ is not related to the field $\phi(x)$ or its derivatives,\footnote{The relation between $\pi(x)$ and $\dot{\phi}(x)$ is recovered inside correlators. See  Theorem \ref{th:map}.} both transform as a scalar (for scalar fields) and we can provide an explicit unitary representation. We define
\begin{equation}
U(\Lambda)=\exp\left(i\omega^{\mu\nu}L_{\mu\nu}/2\right)\,,
\end{equation}
for
\begin{equation}\label{eq:boostgenerator}
    L_{\mu\nu}=\int d^{D}x\, \pi(x_\mu \partial_\nu-x_\nu \partial_\mu) \phi
\end{equation}
the generator of Lorentz transformations and $\Lambda=e^\omega$. In particular, $L_{0i}$ generates boosts. We remark that the Hamiltonian is not involved in this definition. Similarly, the generators of spacetime translations are given by 
\begin{equation}
    \mathcal{P}_\mu=\int d^Dx\, \pi\partial_\mu\phi
\end{equation}
 with $\mathcal{P}_0\equiv \mathcal{P}$ the operator defining the first part of the QA. It is now a straightforward exercise to show that these operators close the Poincaré algebra leading to $U^\dag(\Lambda)\phi(x)U(\Lambda)=\phi(\Lambda x)$, $U^\dag(\Lambda)\pi(x)U(\Lambda)=\pi(\Lambda x)$ and $e^{ia^\mu \mathcal{P}_\mu}\phi(x)e^{-ia^\mu \mathcal{P}_\mu}=\phi(x+a)$, $e^{ia^\mu \mathcal{P}_\mu}\pi(x)e^{-ia^\mu \mathcal{P}_\mu}=\pi(x+a)$. We see that since the time index is now just another ``site'' index, 
Lorentz boosts and time translations are on par with rotations and space translations respectively. As we will show in section \ref{sec:unruh}, the operator $L_{\mu\nu}$ is related to time translations (in the geometrical sense) for \emph{Rindler observers} but not to Rindler's Hamiltonian. Notice also that $L_{\mu\nu}$ is well defined in \emph{all} Minkowski spacetime.

Let us close this introductory discussion by emphasizing a distinction that
will be central in what follows. In conventional Hamiltonian field theory,
choosing a time direction defines both the Hamiltonian evolution and the
hypersurfaces on which the canonical algebra is imposed. In the spacetime
formalism, instead, the algebra is independent of the time direction, which
is recovered only at the level of the quantum action. At first sight, the action in phase-space variables
would seem to reintroduce a preferred foliation. However, precisely because
the spacetime algebra is defined independently of this choice, the foliation
entering the quantum action can be kept arbitrary. This observation was
exploited in Ref.~\cite{diaz2023spacetime}, where a timelike vector $n^\mu$
was introduced to specify the Hamiltonian split while leaving the underlying
spacetime symplectic structure independent of $n^\mu$. This construction was
developed for inertial observers, for which the corresponding $n^\mu$ is a
constant vector defined globally. The extension to non-inertial observers
requires allowing this choice to become spacetime dependent.

\section{Formalism}\label{sec:formalism}

In this section we develop the SQM formalism for non-inertial observers. We focus on Minkowski spacetime in $D=d+1$ dimensions, denoting the manifold as $M$. 
We present first the corresponding classical approach, where several conceptual and mathematical novelties already appear. We then build on the classical case and on previous considerations to introduce the quantum formalism.
We will denote as $x$ the coordinates of a chart covering some subset $U$ of $M$. The corresponding metric $g_{\mu\nu}$ is a pull-back of the Minkowski metric $\eta_{\mu\nu}=\text{diag}(1,-1,-1,...,-1)$.

\subsection{Spacetime classical mechanics for arbitrary coordinates and observers}\label{sec:classicalmech}

\begin{figure}[t!]
    \centering
\includegraphics[width=\linewidth]{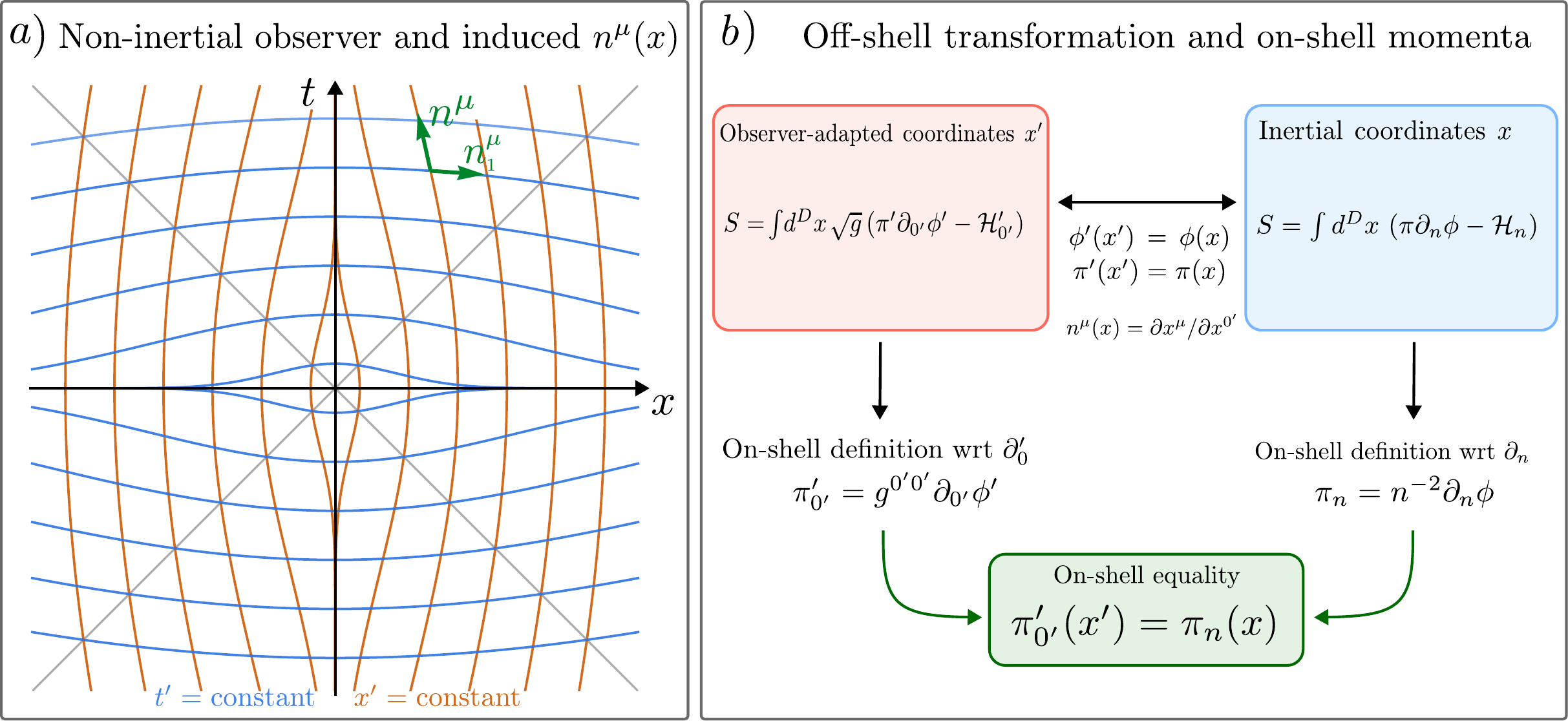}
 \caption{Non-inertial observers, induced time direction, and transformation of
momenta. 
(a) A generic observer-adapted coordinate system $x'$ in Minkowski spacetime.
The orange curves represent the observer worldlines $x'^1=\mathrm{const}$,
while the blue curves represent the spatial slices $t'=\mathrm{const}$.
The corresponding local frame directions $n^\mu$ and $n_1^\mu$ are shown at
one spacetime point. In inertial coordinates, the canonical time direction of
the observer induces the non-trivial vector field
$n^\mu(x)=\partial x^\mu/\partial x'^{0}$.
(b) The spacetime phase-space variables transform off shell as scalars, mapping the action written in
observer-adapted coordinates into its $n^\mu$-dependent form in inertial
coordinates. The scalar transformation of the momentum is compatible with the two distinct on-shell momentum conditions. }
\label{fig:noninertial_transformation}
\end{figure}

A Hamiltonian description requires a time direction. 
For an arbitrary observer this direction needs not coincide with the coordinate vector $\partial_0$. See Figure \ref{fig:noninertial_transformation}, panel a). 
Let us then consider the possibility of a dynamical classical description of fields with respect to an arbitrary 
(local) frame
$\{n^\mu,n_i^\mu\}\equiv \{n^\mu_{\; A}\}$ where $i=1,...,d$, $A=0,...,d$ with $n^\mu_{\;0}=n^\mu$. Here all the vectors can depend explicitly on the  coordinates $x$ and $n^\mu$ is the vector field defining the Hamiltonian split. Namely, given a Lagrangian defining a theory, we define a $n$-dependent Hamiltonian by performing a Legendre transform of the variable $n^\mu \partial_\mu \phi\equiv \partial_n \phi$, where $\phi$ is the field of interest. For simplicity and concreteness from now on we focus on a scalar field. Similar considerations hold for general fields.

The vectors define a Gram matrix $G_{AB}=g_{\mu\nu} n^\mu_{\; A}n^\nu_{\; B}$. To define a clear split between space and time we assume $G_{0i}=0$ so that $G_{00}=n^2=1/G^{00}$ where $G^{AB}$ is the inverse Gram matrix, satisfying
\begin{equation}\label{eq:gram}
    g_{\mu\nu}=G^{AB}n_{\mu A}n_{\nu B}=\frac{n_\mu n_\nu}{n^2} +G^{ij} n_{\mu\,i}n_{\nu\,j}\,,
\end{equation}
 which is just the standard completeness relation for linearly independent vectors. 
Using these vectors, one can separate generic derivatives of the field as follows 
\begin{equation}\label{eq:derivnmu}
   \partial_\mu \phi=g_{\mu\nu}\partial^\nu \phi =G^{AB}n_{\mu,A}n^{\nu}_{\; B}\partial_\nu \phi=n^{-2} n_\mu \partial_n \phi+
   G^{ij}n_{\mu\, i} \partial_{n_j}\phi\,,
\end{equation}
where we introduced the notation $\partial_n=n^\mu \partial_\mu$, $\partial_{n_i}=n^\mu_{\;i} \partial_\mu$.
From this relation one can easily perform the Legendre transform.

Let us show this explicitly in the main example of the manuscript, the scalar field theory whose Lagrangian density in arbitrary coordinates reads $\mathcal{L}=\frac{1}{2}g^{\mu\nu}\partial_\mu \phi \partial_\nu \phi -V(\phi)$ so that the action is $S=\int_U d^Dx\, \sqrt{g} \mathcal{L}$ with $U\subset M$, where $g = |\text{det } g_{\mu \nu}|$. We first use \eqref{eq:derivnmu} to write
\begin{equation}\label{eq:kineticterm}
    g^{\mu\nu}\partial_\mu \phi \partial_\nu \phi=n^{-2}(\partial_n \phi)^2+G^{ij}\partial_{n_i}\phi \partial_{n_j}\phi\,.
\end{equation}
 Then, we introduce $\pi=\frac{\partial \mathcal{L}}{\partial(\partial_n \phi)}$ which, using Eq.\ \eqref{eq:kineticterm} is equal to
 \begin{equation}\label{eq:nmoment}
     \pi=n^{-2}\partial_n \phi\,.
 \end{equation}
 Finally, the Hamiltonian density, defined by the $n$-Legendre transform of the Lagrangian density, as $ \mathcal{H}=\pi \partial_n \phi-\mathcal{L}$, is equal to 
 \begin{equation}
 \begin{split}
      \mathcal{H}&=\frac{n^2}{2}\pi^2-\frac{1}{2}G^{ij}\partial_{n_i}\phi \partial_{n_j}\phi +V(\phi)\\&=\frac{n^2}{2}\pi^2+\frac{1}{2}\left(\frac{n^\mu n^\nu}{n^2}-g^{\mu\nu}\right)\partial_{\mu}\phi \partial_{\nu}\phi +V(\phi)\,,
 \end{split}
 \end{equation}
 where we have written everything in terms of the single vector $n^\mu$ by using the completeness relation \eqref{eq:gram}.
Notice that for canonical vectors $n^\mu=\delta^\mu_{\;\,A}$,  $n^2=g_{00}=1/g^{00}$, $\frac{n^\mu n^\nu}{n^2}-g^{\mu\nu}=-G^{ij}=-g^{ij}$, thus recovering the standard form of a Hamiltonian density in curvilinear coordinates $\mathcal{H}=\frac{1}{2}g_{00}\pi^2-\frac{1}{2}g^{ij}\partial_i\phi \partial_j \phi+V(\phi)$, with $g_{0i}=0$.

Let us now write explicitly the corresponding Hamilton equations. The easiest way to do so is to consider the action principle in phase-space variables. Namely, we start with
\begin{equation}\label{eq:naction}
    S=\int_U d^Dx\, \sqrt{g}\left(\pi \partial_n \phi- \mathcal{H}\right)\,,
\end{equation}
where $\mathcal{H}$ is the Hamiltonian density above. Then, omitting boundary terms (e.g., considering variations that have compact support in $U$)
$$\delta S=\int_U d^Dx\, \sqrt{g}\left( \left[\partial_n \phi- \frac{\partial \mathcal{H}}{\partial \pi}\right] \delta\pi+\left[-\nabla_\mu (n^\mu \pi)-\frac{\partial \mathcal{H}}{\partial \phi}+\nabla_\mu \left(n^\mu_{\;i}\frac{\partial \mathcal{H}}{\partial(\partial_{n_i}\phi)}\right)\right] \delta\phi\right)$$
which set to zero yields the Hamilton equations
\begin{equation}\label{eq:Hamilton}
   \partial_n \phi=\frac{\partial \mathcal{H}}{\partial \pi}\,,\qquad -\nabla_\mu (n^\mu \pi)=\frac{\delta \mathcal{H}}{\delta \phi}\equiv\frac{\partial \mathcal{H}}{\partial \phi}-\nabla_\mu \left(n^\mu_{\;i}\frac{\partial \mathcal{H}}{\partial(\partial_{n_i}\phi)}\right)\,.
\end{equation}
Here $\nabla_\mu$ denotes the covariant derivative. 
This part of the derivation applies to any action of the form of Eq.\ \eqref{eq:naction}. For our scalar field theory, the first equation recovers the momentum definition, while the r.h.s.\ of the second is equal to $V'+\nabla_\mu (G^{ij} n^\mu_{\,i} n^\nu_{\,j}\partial_{\nu}\phi)$. Now, applying $\nabla_\mu (n^\mu \cdot)$ to the first equation and combining with the second one obtains $\nabla_\mu [G^{00}n^\mu n^\nu \partial_\nu \phi ]=- \nabla_\mu [G^{ij}n^\mu_{\;i} n^\nu_{\; j} \partial_\nu \phi]-V'[\phi]$. Combining the derivative terms we have
\begin{equation}
  0=  \nabla_\mu [G^{AB}n^\mu_{\;A} n^\nu_{\;B}\partial_\nu \phi ]+V'[\phi]= \nabla_\mu (g^{\mu\nu}\partial_\nu \phi) +V'[\phi]=\nabla_\mu \nabla^\mu \phi+V'[\phi]\,,
\end{equation}
where we used the completeness relation. We have thus recovered the Klein-Gordon equation in non-inertial coordinates.

Up to this point, keeping the Hamiltonian time direction $n^\mu$ arbitrary
amounts essentially to a covariant rewriting of the standard
Hamiltonian framework. The genuinely new step is to require the underlying
phase-space itself to be independent of this choice. In the standard
formulation, the symplectic structure is imposed on Cauchy surfaces
associated with $n^\mu$, so the field algebra (and its
quantization) inherits an explicit dependence on the chosen time
direction. We instead introduce a spacetime symplectic structure in which
all coordinates $x^\mu$ are treated on equal footing.
Accordingly, $\phi(x)$ and $\pi(x)$ are now regarded as independent
phase-space variables. In particular, the relation
$\pi=n^{-2}\partial_n\phi$ is not imposed initially.

We define spacetime symmetric Poisson brackets as
\begin{equation}
    \{f,g\}=\int_U d^Dx \sqrt{g}\, \left(\frac{\delta f}{\delta \phi(x)}\frac{\delta g}{\delta \pi(x)}-\frac{\delta f}{\delta \pi(x)}\frac{\delta g}{\delta \phi(x)} \right)\,,
\end{equation}
where the functional derivatives are defined by $$\frac{\delta \phi(x)}{ \delta \phi(y)}=\frac{\delta \pi(x)}{ \delta \pi(y)}=\frac{1}{\sqrt{g}}\delta^{(D)}(x-y) \; , \,\;\;\; \frac{\delta \phi(x)}{ \delta \pi(y)}=\frac{\delta \pi(x)}{ \delta \phi(y)}=0\,.$$ Let us remark that with this definition, the Poisson bracket is completely invariant under general diffeomorphisms. 
In particular, the field and its conjugate momentum satisfy the  canonical relation
\begin{equation}\label{eq:classicalg}
    \{\phi(x),\pi(y)\}=\frac{1}{\sqrt{g}}\,\delta^{(D)}(x-y)\,,
\end{equation}
which is invariant under the transformation 
\begin{equation}\label{eq:transform}
    \phi(x)\to \phi(x(x'))=\phi'(x')\,,\quad \pi(x)\to \pi(x(x'))=\pi'(x')\,.
\end{equation}
Let us notice that Eq.\ \eqref{eq:classicalg} is \emph{not} an equal-time relation. Instead, fields at different spacetime points (even those conventionally causally connected) are to be regarded as independent in the spacetime formalism. 
Let us also remark that while the transformation of the scalar field is the usual one, the use of a spacetime algebra means that we are regarding $\pi$ as a scalar as well.

Notably, and despite the fundamental differences with standard classical mechanics, the current approach allows one to derive equations of motion straightforwardly and in complete agreement with the principle of stationary action. The key point is that the spacetime PBs yield
\begin{equation}
    \{\phi(x),S\}=\frac{ \delta S}{\delta \pi}\,,\qquad   \{\pi(x),S\}=-\frac{ \delta S}{\delta \phi}\,.
\end{equation}
Thus the extended brackets naturally define variations, which is precisely what enters the action principle:
\begin{equation}
    \delta S=\int d^Dx\, \sqrt{g}\Big[ \{\phi(x),S\}\delta \pi- \{\pi(x),S\}\delta \phi\Big]\,.
\end{equation}
Thus imposing $\delta S=0$ is the same as imposing
\begin{equation}\label{eq:Sconstraints}
    \{\phi(x),S\}\approx 0\,,\qquad   \{\pi(x),S\}\approx 0\,,
\end{equation}
where ``$\approx$'' denotes that these relations are to be regarded as constraints, namely, are to be imposed after all the Poisson brackets have been evaluated. In this sense, the formalism treats evolution as a subspace of all possible configurations in spacetime.
One can explicitly verify that the Hamilton Eqs.\ \eqref{eq:Hamilton} are recovered from Eq.\ \eqref{eq:Sconstraints} when the action of Eq.\ \eqref{eq:naction} is considered. We also emphasize that these equations are local, meaning that they hold even if $U$ does not cover all $M$.

Let us also notice that $\mathcal{P}\equiv \int d^Dx \sqrt{g}\, \pi \nabla_n \phi$ generates translations in time. In fact, 
$\{\phi,\mathcal{P}\}=\nabla_n \phi$ which after ``exponentiation'' (to be read as a super-Liouvillian) leads to 
\begin{equation}\label{eq:superliouvi}
    \exp(-\lambda\bigg\{\mathcal{P},\,\dots\bigg\})\phi(x)=\phi(\Phi^n_\lambda(x))\,,
\end{equation}
where $\frac{d}{d\lambda }(\Phi^n_\lambda(x))^\mu=n^\mu(\Phi^n_\lambda(x))$ with $\Phi^n_0(x)=x$, namely the flow generated by $n^\mu$. 
As a consequence, the condition $\{ S ,...\}\approx 0$ corresponds to identifying time translations, in the geometrical sense $x^\mu \to [\Phi^n_\lambda(x)]^\mu$, with Hamiltonian evolution, a relation to be imposed a posteriori.

While the formalism yields precisely the standard equations of motion, the way the momentum is treated and how it transforms may seem peculiar. Let us explicitly discuss the consistency of the transformation rules. This is more than a conceptual matter since in the quantum case, and in the derivation of the Unruh effect in Section \ref{sec:unruh} we shall use the transformations explicitly.

Let us first simply assume the validity of Eqs.\ \eqref{eq:transform} and consider a non-inertial observer using its own adapted system of coordinates $x'$ so that $n^{\mu'}=\delta^{\mu'}_{\; 0'}$, namely they use their own canonical foliation. The corresponding action, for a scalar field with $V[\phi]=0$, is
\begin{equation}
 S=\int_U d^Dx' \sqrt{g} \, \left\{ \pi' (\partial_{0'} \phi') -\frac{1}{2}\left[g_{0'0'}\pi'^2-g^{i'j'} \partial_{i'}\phi'\partial_{j'}\phi'\right]\right\}\,.
\end{equation}
Now a direct change of variables from coordinates $x'$ to $x'(x)$ where $x$ are inertial coordinates leads one to 
\begin{equation}\label{eq:mainaction}
 S=\int_U d^Dx  \, \left\{ \pi (\partial_{n} \phi) -\frac{1}{2}\left[n^2\pi^2+\left(\frac{n^{\mu} n^{\nu}}{n^2}-\eta^{\mu\nu}\right)\partial_{\mu} \phi \partial_{\nu} \phi\right]\right\}\,,
\end{equation}
where we explicitly used transformation property \eqref{eq:transform}. The non-canonical foliation is induced by the change of coordinates:
\begin{equation}
    n^\mu(x)=\frac{\partial x^\mu}{\partial x^{0'}}\,,
\end{equation}
and $n^2=g_{\mu'\nu'}\delta^{\mu'}_{\;0'}\delta^{\nu'}_{\;0'}=g_{0'0'}$.
This is the specific mechanism by which non-inertial observers induce a non-trivial $n^\mu$.

Now, notice that under the constraint $\{\phi(x),S\}\approx 0$ one obtains $\pi(x)=n^{-2}\partial_n \phi(x)$, while applying the constraint $\{\phi'(x'),S\}\approx 0$ in the non-inertial coordinates yields $\pi'(x')=g^{0'0'}\partial_{0'}\phi'(x')$. But since $\partial_{0'}=\partial_n$ we recover
\begin{equation}\label{eq:pinonshelltrans}
    \pi'_{0'}(x')=\pi_{n}(x)\,,
\end{equation}
where the subindices emphasize that these momenta are now on-shell and defined with respect to the vectors $\partial_{0'}$, $\partial_n$ respectively.

We remark that the standard Lagrangian point of view already implies Eq.~\eqref{eq:pinonshelltrans} since \(\phi\) is a scalar, \(\partial_{0'}\phi'=\partial_n\phi\), while \(g^{0'0'}=n^{-2}\). The result above therefore shows that the off-shell transformation rules of the spacetime phase space are compatible with the standard classical theory.

Importantly, Eq.~\eqref{eq:pinonshelltrans} cannot be interpreted as a transformation within a fixed standard canonical phase space, since changing the time direction changes the very definition of the canonical momentum. Thus, in the standard formalism, Eq.~\eqref{eq:pinonshelltrans} is more naturally understood as an equality at the Lagrangian level, before the two momenta are promoted to canonical variables belonging to distinct, foliation-dependent symplectic structures.
In the spacetime
formalism, instead, the off-shell variable $\pi$ transforms
simply as a scalar, while the change of coordinates in the action induces $\partial_{0'}\to
\partial_n$. As a consequence, the corresponding constraints, imposed a posteriori,
are mapped into one another, so that the scalar off-shell transformation
of $\pi$ is fully compatible with the two different on-shell identifications. We depict this mechanism in Figure \ref{fig:noninertial_transformation}.

\subsection{Spacetime quantum mechanics for arbitrary coordinates and observers}\label{sec:quantization}

Having developed the classical case, here we discuss its quantization and as such the extension of the formalism of SQM summarized in Section \ref{sec:introspacetimeqm} to the non-inertial case.

The first step is to promote the spacetime symplectic structure of Eq.\ \eqref{eq:classicalg} to commutators. This step follows the standard canonical quantization and, as usual, it translates the main algebraic properties of the classical case to the quantum one. 
We thus impose
\begin{equation}\label{eq:fieldcomm}
    [\phi(x),\pi(y)] = \frac{i}{\sqrt{g}}\,\delta^{(D)}(x-y)\,.
\end{equation}
We emphasize that this is not an equal-time commutation relation. Instead, an independent field degree of freedom is present at each spacetime point in a $D=(d+1)$–dimensional spacetime. Moreover, space and time are indistinguishable at the algebraic level.  This becomes explicit if we define $\Pi(x)=\sqrt{g}\pi(x)$ so that 
\begin{equation}\label{eq:stalgebraiwthoutg}
    [\phi(x),\Pi(y)]=i\delta^{(D)}(x-y)\,,
\end{equation}
which is just the Weyl-Heisenberg algebra corresponding to $d+1$ dimensions. 
 This shows that the previous algebra is compatible with a standard (but extended) canonical algebra that is independent of $n$.

Other functions in the spacetime phase-space are also promoted to operators. In particular, $\mathcal{P}=\int d^Dx\, \sqrt{g} \pi \nabla_n \phi$ generates time translations just as in the (spacetime) classical case: 
\begin{equation}\label{eq:timetransltau}
e^{i\tau \mathcal{P}}\phi(x)e^{-i\tau \mathcal{P}}=\phi(\Phi^n_\tau(x))\,,
\end{equation}
where $\Phi^n_\tau(x)$ is the flow defined as in the classical case in Eq.\ \eqref{eq:superliouvi}.
 The action also gets promoted to a quantum operator $\mathcal{S} = \int d^Dx\, \sqrt{g} (\pi \nabla_n \phi-\mathcal{H})$ which exhibits covariance under arbitrary difeomorphisms just as in the classical case. 
Notice that this quantum action is a generalization of the operator we discussed in section \ref{sec:introspacetimeqm} to arbitrary observers and coordinate systems.

Just as in the classical case, since the momentum is not related to a timelike derivative of the field, the transformation rules under a general diffeomorphism are given by
\begin{equation}\label{eq:diffeomor}
   \phi(x)= \phi'(x'(x))\,,\quad \pi(x)=\pi'(x'(x))\,.
\end{equation}
Namely both the field and momentum transform as \emph{scalar quantities}. 
Moreover, this transformation is canonical as it preserves the spacetime algebra. On the other hand, this is equivalent with 
\begin{equation}
    \frac{\Pi(x)}{\sqrt{g}}=\frac{\Pi'(x'(x))}{\sqrt{g'}}\,.
\end{equation}
Since $\Pi$ transforms as a scalar density of weight one the algebra \eqref{eq:stalgebraiwthoutg} is also invariant. 
It is interesting to show that this algebra allows one to introduce explicit unitary representations of diffeomorphisms, thus extending what we discussed on Lorentz transformation in Section \ref{sec:introspacetimeqm}. We explain this in detail in the Appendix \ref{app:diffeom}. The compatibility of these transformations rules with the standard ones is recovered in complete analogy with the classical case (see Eq.\ \eqref{eq:pinonshelltrans}) once the on-shell condition is properly recovered. \\

Having considered the basic setting, we still need to provide a way to recover standard unitary evolution. Since the algebra \eqref{eq:fieldcomm} implies independent fields at all spacetime points, what we gain in symmetry seems to completely spoil unitary evolution. Moreover, a direct quantization of the constraints in Eq.\ \eqref{eq:Sconstraints} is not feasible since they are not first-class constraints \cite{dirac1950generalized}. This obstruction is discussed explicitly in \cite{diaz2026quantum} where it is shown that a direct application of the canonical quantization to the spacetime classical formalism collapses to standard QFT.
Instead, the obstacle is overcome by generalizing the discussion of 
Section \ref{sec:introspacetimeqm}, namely by introducing spacetime states through the quantum action. In what follows we will focus in the case of Minkowski spacetime as described by \emph{non-inertial observers}. Let us also remark that while up to this point the discussion holds for general charts covering $U\subset M$, in the results that follow we require a global chart $U=M$. We retake this discussion in the context of Rindler observers in Section \ref{sec:unruh} where $U$ is  not $M$ but only the Rindler wedge.

Consider our main example of the scalar field. The Klein-Gordon quantum action is simply obtained by replacing fields with field operators in the classical action corresponding to a non-inertial frame, namely we simply consider the quantum version of Eq.\ \eqref{eq:mainaction}. 
On the other hand, we recall that the formalism of SQM requires us to exponentiate the action (see e.g. Eqs.\ \eqref{eq:spacetimestN}, \eqref{eq:fieldcorreldiscrete}). If time is continuum, fields have rescaled units by a factor $time^{-1/2}$ with respect to standard QFT. This means that a quadratic action needs to be multiplied by an overall factor $\tau$ with units of time before exponentiation. This agrees with the role of the action as the generator of translations and with Eq.\ \eqref{eq:timetransltau}. In general, we introduce a factor $\tau^{1/2}$ for each field.
Our strategy now is to recover all the proper two-point correlators from an action with sources. 
We then define the dimensionless operator 
\begin{equation}
    \mathcal{S}_\tau[J,K] =  \tau  \int_M d^Dx  \, \bigg\{ \pi (\partial_n \phi) -\frac{1}{2}\left(n^2\pi^2+\bigg(\frac{n^\mu n^\nu}{n^2}-\eta^{\mu\nu}\bigg)\partial_\mu \phi \partial_\nu \phi\right) + \frac{J}{\sqrt{\tau}} \, \phi + \frac{K}{\sqrt{\tau}} \, \pi \bigg\}\;,
\end{equation}
where we emphasized that the integral run over the whole spacetime $M$. 
We can place both $\phi$ and $\pi$ on equal footing by defining $\Phi = \begin{pmatrix}
    \phi \\ \pi
\end{pmatrix} $ and $\Sigma = \begin{pmatrix}
    J \\ K
\end{pmatrix}$ so that 
\begin{equation}\label{eq:action1}
    \mathcal{S}_\tau[J,K]  \equiv \mathcal{S}_\tau[\Sigma]=\tau \int d^Dx  \, \bigg\{ \frac{1}{2} \Phi^t \, \hat{A} \, \Phi + \frac{\Sigma^t}{\sqrt{\tau}} \, \Phi \bigg\}\; ,
\end{equation}
and $[\Phi_i(x),\Phi_j(y)]=i\delta^{(D)}(x-y)\Pi_{ij}$ for $\Pi=\begin{pmatrix}
    0& 1\\
    -1& 0
\end{pmatrix}$ the symplectic form. Here we have introduced the matrix differential operator
\begin{equation}
    \hat{A} = \begin{pmatrix}
        \partial_\mu \Big(\frac{n^\mu n^\nu}{n^2}-\eta^{\mu\nu}\Big) \partial_\nu & \, & -\partial_\mu (n^\mu \, \cdot) \\ \partial_n & \, & -n^2
    \end{pmatrix} \; .
\end{equation}
As a differential operator $ \hat{A}$ is self-adjoint assuming the field vanishes asymptotically (no boundary condition is needed for $\pi$). Under this same condition $\hat{A}$ does not have zero modes, so, with the usual \(i\epsilon\) prescription understood, one can properly define its inverse $\hat{A}^{-1}$ via the matrix Green function $G(x,x')$
satisfying
\begin{equation}\label{eq:green function diff eq}
    \hat{A}_x G(x,x') = I_2 \, \delta(x-x') \; .
\end{equation}
Therefore, the action of $\hat{A}^{-1}$ can be expressed as $ \hat{A}^{-1} \Phi(x) = \int d^Dx' \, G(x,x') \, \Phi(x')$.
This allows us to perform the shifting $\Psi = \Phi + \tau^{-1/2}\hat{A}^{-1} \Sigma$, obtaining
\begin{equation}
    \mathcal{S}_\tau[\Sigma] = \tau\int d^Dx  \, \frac{1}{2} \Psi^t \, \hat{A} \, \Psi- \int d^Dx \, d^Dx'\, \frac{1}{2} \Sigma^t(x) \, G(x,x') \Sigma(x') \; .
\end{equation}
Notice that the last term is constant and independent of $\tau$. Moreover, the shifted operators satisfy $[\Psi_i(x),\Psi_j(y)]=i\delta^{(D)}(x-y)\Pi_{ij}$ so that the transformation $\Phi\to \Psi$ must be trace preserving. Putting everything together, we have shown that
\begin{equation}
  Z[\Sigma]=Z_0\,e^{-i \int d^Dx d^Dx'\, \frac{1}{2} \Sigma^t(x) \, G(x,x') \Sigma(x') }\,,
\end{equation}
for $Z[\Sigma]={\rm Tr}[e^{i\mathcal{S}_\tau[\Sigma]}]$, $Z_0\equiv Z[0]$. Notice that the quotient is independent of $\tau$ and this result holds for any $\hat{A}$ (we have not yet specified $G$). This relation allows us to write
\begin{equation}
    \frac{1}{Z_0}(-i)\frac{\delta}{\delta \Sigma_i(x)}(-i)\frac{\delta}{\delta \Sigma_j(x')}Z[\Sigma]\bigg|_{\Sigma=0}=iG_{ij}(x,x')\,.
\end{equation}
We see that the functional derivatives of the ``partition function'' with respect to the sources yield the entries of the Green function. This clearly reflects the standard PI construction, although we only made use of quantum operators. On the other hand, since the derivatives need to be applied to operators, not classical functions, some caution is needed. In general, one can employ operator relations to write these derivatives as integrals over auxiliary parameters \cite{diaz2021path}. For our purposes it is sufficient to notice that for small $\tau$ we can write (lowest order in Zassenhaus formula, the inverse of the Baker–Campbell–Hausdorff expansion)
\begin{equation}\label{eq:derivativestauorder}
     \frac{1}{Z_0}(-i)\frac{\delta}{\delta \Sigma_i(x)}(-i)\frac{\delta}{\delta \Sigma_j(x')}Z[\Sigma]\bigg|_{\Sigma=0}=\langle \sqrt{\tau}\, \Phi_i(x) \sqrt{\tau}\Phi_j(x')\,\rangle_\tau+\mathcal{O}(\tau^2)
\end{equation}
where we introduced the notation $\langle \dots \rangle_\tau=Z_0^{-1}{\rm Tr}[e^{i\mathcal{S}_\tau[0]}\dots]$ and assumed $x\neq x'$. Considering that $\tau$ is arbitrary, we are free to take the limit of $\tau\to 0$. This ``trick'' is actually capturing the intuition of $\tau$ being associated with the time spacing of an underlying discrete theory. As a matter of fact, if one works with a discrete framework, relations such as Eq.\ \eqref{eq:derivativestauorder} becomes exact when the field operators are inserted at times commensurable with the spacing. One may also reinterpret the parameter $\tau$ as a smearing scale of the fields (see Appendix \ref{app:regularization}).

The last piece of information needed in the previous general discussion is the actual form of the Green function. It is a straightforward exercise to show that
\begin{align}
    G_{11}(x,x') & = -iD(x-x') \; ,\\
    G_{21}(x,x') = G_{12}(x',x) & = \frac{-i}{n^2(x)} \, \partial_n D(x-x') \; ,\\
    G_{22}(x,x') & = \frac{-i}{n^2(x) \, n^2(x')} \, \partial_n \partial'_n D(x-x')-\frac{1}{n^2(x)}\delta(x-x') \; .
\end{align}
where we have introduced the usual Feynman propagator of a scalar field:
\begin{equation}
    D(x-x') = \int \frac{d^Dp}{(2 \pi)^D} \frac{i}{p^2  +i \epsilon} e^{-i p \cdot (x-x')} \; .
\end{equation}
One can explicitly verify that $G$ satisfies Eq.\ \eqref{eq:green function diff eq}. Proving the equality for the non-diagonal entries uses the distribution identity $h(x,x')\partial_\mu \delta(x-x')=\delta(x-x')(-\partial_\mu h)|_{x=x'}$ for $h(x,x)=0$. The calculation also shows that $n(x)$ can be completely arbitrary as long as $n^2(x)\neq 0$ (both positive and negative norms are allowed).
Considering all the previous results we can now state the following Theorem. 
\begin{theorem}\label{th:map}
Consider the two-point correlators evaluated with respect to
the exponential of the free Klein-Gordon quantum action with
foliation $n^\mu$. For two distinct spacetime points $x$ and
$y$, the following identities hold
    \begin{align}
        \lim_{\tau \to 0}\langle \sqrt{\tau}\phi(x)\sqrt{\tau}\phi(y)\rangle_\tau&={}_M\langle 0|\hat{T}\phi_H(x)\phi_H(y)|0\rangle_M \\
          \lim_{\tau \to 0}\langle \sqrt{\tau}\phi(x)\sqrt{\tau}\pi(y)\rangle_\tau&={}_M\langle 0|\hat{T}\phi_H(x)\frac{n^\mu(y)}{n^2(y)}\partial_\mu\phi_H(y)|0\rangle_M\\
            \lim_{\tau \to 0}\langle \sqrt{\tau}\pi(x)\sqrt{\tau}\pi(y)\rangle_\tau&={}_M\langle 0|\hat{T}\,\frac{n^\mu(x)}{n^2(x)}\partial_\mu\phi_H(x)\,\frac{n^\nu(y)}{n^2(y)}\partial_\nu\phi_H(y)|0\rangle_M
    \end{align}
    with $|0\rangle_M$ the Minkowski vacuum, i.e. the ground state of the free Hamiltonian $H$  and with $\phi_H(x)=e^{it H} \phi(0,\textnormal{\textbf{x}}) e^{-it H}$. 
\end{theorem}
This theorem shows that all the extended correlators of $\mathcal{S}$ are related, for small $\tau$ (see Appendix \ref{app:regularization} for further discussion on this regularization), to conventional propagators associated with the vacuum of Minkowski observers, even if the foliation is defined by an arbitrary $n^\mu(x)$ (with $n^2\neq 0$). Moreover, inside brackets the momentum is identified with $\pi\equiv \frac{n^\mu}{n^2}\partial_\mu\phi$ which is just the on-shell condition $\pi=\frac{\partial \mathcal{L}}{\partial (\partial_n \phi)}$ for the Klein-Gordon theory, as shown in Eq.\ \eqref{eq:nmoment}. 
This is a central result: on one hand, considering independent fields and momenta allows us to impose simple transformation rules for both. On the other hand, once we introduce correlators the proper dynamical  information is recovered. In this sense the classical constraints of Eq.\ \eqref{eq:Sconstraints} are translated to the quantum case. Notice also that as in Section \ref{sec:introspacetimeqm} we can define $\mathcal{R} \equiv \frac{1}{Z_0}e^{i\mathcal{S}_\tau}$ and interpret the map as a statement about
``expectation values'' of $\mathcal{R}$. This spacetime state is still describing the vacuum state of the Minkowski theory, as in the inertial case. But it is doing so through the Hamiltonian split associated with the non-inertial observer whose time flow is parameterized by $n^\mu$.

Let us now notice that, since the free action is quadratic, Wick's theorem holds in its algebraic time-independent version. This means that the two-point contractions completely determine the higher order ones. Since the two-point contractions also determine 
the standard time-dependent propagators through the time-dependent Wick's theorem, we can write as a direct corollary of theorem \ref{th:map}
\begin{equation}
     \lim_{\tau \to 0} \,\langle\; \prod_l \sqrt{\tau} \Phi_{i_l}(x_l)\,\rangle_\tau= {}_M\langle 0|\,\hat{T} \prod_l  (\Phi_H)_{i_l}(x_l)\,|0\rangle_M
\end{equation}
with $\Phi_H=\begin{pmatrix}
    \phi_H \\   n^{-2} n^\mu\partial_\mu\phi_H
\end{pmatrix}$. 
It will also be convenient to introduce the simplified notation
\begin{equation}
    \Phi_{i_l}(x_l)\mapsto (\Phi_H)_{i_l}(x_l)\,,
\end{equation}
 when referring to this map. When we do so we are omitting $\tau$-dependent factors, the expectation values (which might include additional operators and a time ordering) and the small $\tau$ limit.

The previous result can also be  used to introduce interactions. In fact, in the small $\tau$ limit adding a potential $V(\sqrt{\tau} \phi)$ to the action leads to expectation values that are equal to all orders in perturbative expansions of the corresponding interacting propagators defined with a potential $V(\phi)$. This shows that one simply needs to consider interacting quantum actions to recover interacting correlation functions. From this, physical quantities such as S-matrix elements can be easily extracted. This is  explained in detail in \cite{diaz2023spacetime, diaz2025spacetime, diaz2026quantum} for inertial observers. In this manuscript we focus on non-interacting theories where the effects due to non-inertial observers are most apparent.

\section{Rindler observers and The Unruh effect}\label{sec:unruh}

In the main Theorem of Section \ref{sec:quantization} we assumed that the non-inertial observer can cover all $M$ with its own adapted coordinates. On the other hand, it is well-known that an accelerated observer 
may be unable to receive information from part of
spacetime. Uniformly accelerated, or Rindler, observers provide the
paradigmatic example: their coordinates cover only a wedge of Minkowski
spacetime leading to the renowned Unruh effect \cite{unruh1976notes}. The latter has
played a central role in discussions of observer-dependent particle
content \cite{fulling1973nonuniqueness}, horizon-induced thermality and entanglement \cite{crispino2008unruh}. It also provides a
flat-spacetime setting for understanding ideas that remain relevant in
QFT on curved spacetime, including the study of Hawking radiation
\cite{unruh1976notes, hawking1975particle}.

In this section we address the issue of a non-global chart within SQM, taking Rindler observers as a concrete
and physically relevant example. 
We will show that the formalism can handle the resulting horizon
obstruction by properly exploiting the covariant structure we have developed in the previous section. 
This not only provides a novel point of view on the standard Unruh
physics, but also allows us to explore temporal and causal properties
beyond the usual fixed-time description.

We will use
 Rindler coordinates
\begin{equation}\label{eq:rindlercoordinates}
    t=\frac{1}{a}e^{a\xi}\sinh(a\eta),\qquad
    x=\frac{1}{a}e^{a\xi}\cosh(a\eta)\,,
\end{equation}
where $a>0$ and $\eta,\xi\in\mathbb{R}$. These coordinates cover the
right wedge $U=M_R=\{(t,x):x>|t|\}$, with metric
$ds^2=e^{2a\xi}(d\eta^2-d\xi^2)$. From now on we consider a free massless
scalar in $1+1$ dimensions, with the usual infrared regularizations
understood and zero modes treated separately when relevant. Choosing
the observer's canonical time direction $\partial_\eta$ and applying
the quantization of Section~\ref{sec:quantization}, the corresponding
quantum action is
\begin{equation}
    \mathcal{S}^R
    =\int_{-\infty}^{\infty}d\eta
     \int_{-\infty}^{\infty}d\xi\,e^{2a\xi}
    \left\{
        \pi\partial_\eta\phi
        -\frac{1}{2}\left[
            e^{2a\xi}\pi^2
            +e^{-2a\xi}(\partial_\xi\phi)^2
        \right]
    \right\}\,,
\end{equation}
where all fields are evaluated at $(\eta,\xi)$. The spacetime algebra is
$[\phi(\eta,\xi),\pi(\eta',\xi')]
=i e^{-2a\xi}\delta(\eta-\eta')\delta(\xi-\xi')$ with $\sqrt{g}=e^{2a\xi}$.
Notice that the horizon poses no obstruction to this local quantization
or to the construction of the quantum action.

Using the transformation rules of Eq.~\eqref{eq:diffeomor}, we can
rewrite the same action in inertial Minkowski coordinates as
\begin{equation}\label{eq:rindlerminkowski}
    \mathcal{S}^R
    =\int_{M_R}dt\,dx\left\{
        \pi\partial_n\phi
        -\frac{1}{2}\left[
            n^2\pi^2
            +\frac{\big[a(t\partial_t+x\partial_x)\phi\big]^2}{n^2}
        \right]
    \right\}\,,
\end{equation}
where $n^\mu=\partial x^\mu/\partial\eta=a(x,t)^\mu$,
$n^2=a^2(x^2-t^2)$ and
$\partial_n=\partial_\eta=a(x\partial_t+t\partial_x)$. This is precisely the $n$-dependent quantum version of the action of Eq.\ \eqref{eq:mainaction} described in the formalism Section \ref{sec:formalism}. 
Let us immediately notice an important property of the geometrical
part of the action,
$\mathcal{P}_n^R=\int_{M_R}dt\,dx\,\pi\partial_n\phi=a\int_{M_R}dt\,dx\,\pi(x\partial_t+t\partial_x)\phi$. If we compare this with $L_{0i}$ in Eq.\ \eqref{eq:boostgenerator} we see that $\mathcal{P}_n^R\equiv a L_{01}\big|_{M_R}$, i.e. $\mathcal{P}_n^R$ acts as $a$ times the generator of boosts within the wedge $M_R$.
In other words, the flow generated by $n^\mu$, in the sense of Eq.\ \eqref{eq:timetransltau}, is a Lorentz boost. While this holds in all $M$ with $aL_{01}=\int_{M}dt\,dx\,\pi\partial_n\phi$, the Rindler quantum action is restricted to $M_R$. 
Let us also remark  the  distinct role the geometrical Lorentz boosts and the Rindler's Hamiltonian have within the formalism. \\

Let us now discuss the problem posed by $\mathcal{S}^R$. 
Its local form
agrees with the one considered in Theorem~\ref{th:map}. However, the region of integration only covers the Rindler wedge $M_R$  so a direct application of the theorem is not feasible. In fact, there are no proper  boundary conditions for the field at the edge of the wedge (and hence for a corresponding Green function), as there is no physical difference between those points and the rest from the Minkowski observer point of view.

We provide two complementary ways of addressing the Rindler horizon. 
We first consider Euclidean time. With the Euclidean Rindler time
compactified with period $\beta=2\pi/a$, the coordinate domain
parametrizes the Euclidean plane $M_E$. This restores the global setting needed for
the Euclidean counterpart of Theorem~\ref{th:map}. Notably, this leads
to a derivation of the Unruh effect in terms of ``extended'' ladder
operators defined in spacetime. At the level of spacetime states,
a reduction to a single Euclidean ray gives the thermal Rindler
state, while retaining two antipodal rays yield, after the
appropriate time reversal, the Minkowski-vacuum thermofield double. A straightforward self-contained derivation of the Unruh modes also follows.

We then explore a second, intrinsically Lorentzian route. The global
boost generator $L_{01}$ motivates
an extension of $\mathcal{S}^R$ to a quantum action defined
over all $M$. We show that the corresponding global spacetime state recovers the
same thermal and TFD reductions, but also allows us to consider
genuinely Lorentzian multi-ray reductions across all four regions of
Minkowski spacetime. As we shall see, these states encode not only
entanglement and spectral information, but also causal connection
and its orientation through their non-Hermiticity. We also explain how to reduce the global spacetime state to the Rindler wedge, thus obtaining an action which agrees with $\mathcal{S}^R$ in the bulk of $M_R$ but containing appropriate boundary conditions, induced by the global object.

Finally, we consider reductions of the Lorentzian spacetime
state along the worldline of a uniformly accelerated observer.
In particular, we compare the entropic properties of two such
reductions, one retaining the full trajectory over a finite
proper-time interval and the other retaining only the initial
and final events.

\subsection{Euclidean approach and the Euclidean spacetime state}\label{sec:unruheuclidean}

Consider the Wick rotation $\eta=-i\eta_E$, $t=-it_E$, applied to both Rindler and Minkowski time. The change of coordinates \eqref{eq:rindlercoordinates} becomes
\begin{align}
    t_E=\frac{1}{a}e^{a\xi} \sin(a\eta_E),\,\qquad
    x=\frac{1}{a}e^{a\xi} \cos(a\eta_E)\,.
\end{align}
We now define the corresponding Euclidean action in the region $\eta_E\in (0,2\pi/a)$, $\xi\in (-\infty,\infty)$ as
\begin{equation}
     \mathcal{S}_E^R=\int_{0}^{2\pi/a} d\eta_E \int_{-\infty}^{\infty} d\xi \, \left(-\Pi(\eta_E,\xi)i\partial_{\eta_E} \phi(\eta_E,\xi)+\left[\frac{1}{2}\Pi^2(\eta_E,\xi)+\frac{1}{2}(\partial_\xi \phi(\eta_E,\xi))^2 \right]\right)\,.
\end{equation}
The Euclidean action is defined so that $e^{-\tau\mathcal{S}_E}\equiv e^{i\tau\mathcal{S}}$. In these variables the spacetime algebra is given by 
\begin{equation}
[\phi(\eta_E,\xi),\Pi(\eta'_E,\xi')]=i\delta(\eta_E-\eta'_E)\delta(\xi-\xi')
\end{equation}
 with $\Pi(\eta_E,\xi)= e^{2a\xi}\pi(\eta_E,\xi)$.

Under these transformations, the region $\eta_E\in (0,2\pi/a)$, $\xi\in (-\infty,\infty)$ is mapped to the plane $M_E \simeq \mathbb{R}^2$. 
By making use of the diffeomorphism invariance \eqref{eq:diffeomor} of the field operators $\phi(\eta(t,x),\xi(t,x))=\phi(t,x)$, $\pi(\eta(t,x),\xi(t,x))=\pi(t,x)$ we can write the same action in Minkowski coordinates as
\begin{equation}\label{eq:euclideanactioninmink}
\begin{split}
    \mathcal{S}_E^R
    =\int_{M_E} dt_E \, dx\,\bigg\{ \pi (-i\partial_n \phi) + \frac{1}{2} \bigg( n^2 \pi^2 + \frac{(\partial_\perp \phi)^2}{n^2_\perp} \bigg)\bigg\}\,,
\end{split}
\end{equation}
for the vectors
\begin{equation}\label{eq:nmuunruheuclidean}
    n^\mu(x)=\frac{\partial x^\mu}{\partial \eta_E}=a(x,-t_E)^\mu\,,\qquad n^\mu_\perp(x)=\frac{\partial x^\mu}{\partial \xi}=a(t_E,x)^\mu\,.
\end{equation}
Notice that $n^\mu(t_E,x)$ and the Lagrangian density are well defined in the complete Euclidean spacetime $M_E$. In particular, $n^2=a^2(x^2+t_E^2)=n_\perp^2$.
The only singular point of the integral of the action is the Euclidean origin, corresponding to $\xi\to-\infty$ so that integrals reaching this point are understood in the limiting sense. 
Interestingly, $\partial_n=a(x\partial_{t_E}- t_E \partial_x)$ which is just $a$ times the angular momentum operator $L=x\partial_{t_E}- t_E \partial_x$ in the Euclidean plane $(t_E,x)$. 
Thus the geometrical part of the action $\int_{M_E} dt_E \, dx\, \pi \partial_n \phi$ is the generator of rotations in $M_E$, which is precisely the Euclidean version of the Boost generator. We remark that this generator is not coming from the Hamiltonian part since, contrary to standard QFT, here the time labels are geometrical and not a Heisenberg parameter. Below we relate this comment with the existence of normal modes containing a discrete spectrum from which thermal properties follow. 

\subsubsection{Unruh effect via Euclidean action diagonalization}\label{sec:euclidean}

Here we provide a direct derivation of the Unruh effect based on the normal modes of the operator $\mathcal{S}_E^R$.

The diagonalization of the action is straightforward.
By noting that  $\mathcal{S}_E^R$ has the same form of the flat thermal case, previously studied in \cite{diaz2023spacetime,diaz2025spacetime}, we can readily write
\begin{align}\label{eq:expans}
    \phi(\eta_E,\xi)&=\sum_{k=-\infty}^\infty\!\int_{-\infty}^\infty \frac{dp}{2\pi\sqrt{2 |p| \beta}}\left[e^{-i\omega_k \eta_E}e^{i p \xi} b_k(p)+\text{h.c.}\right]\nonumber\\
     \Pi(\eta_E,\xi)&=(-i) \sum_{k=-\infty}^\infty\!\int_{-\infty}^\infty \frac{dp}{2\pi}\sqrt{\frac{|p|}{2\beta}}\left[e^{-i\omega_k \eta_E}e^{i p \xi} b_k(p)-\text{h.c.}\right]\,,
\end{align}
leading to 
\begin{equation}\label{eq:diagsrindler}
    \mathcal{S}^R_E=\sum_{k=-\infty}^\infty  \int \frac{dp}{2\pi} \,\left(-i\omega_k+|p|\right) b^\dag_k(p)b_k(p)\,,
\end{equation}
for $\omega_k=2\pi k /\beta$ and $\beta=2\pi/a$. The result is direct to verify. We have thus obtained a normal form for the quadratic action operator. 
Let us now remark that the ladder operators constitute \emph{extended} modes as manifest in their algebra
\begin{equation}
    [b_k(p),b^\dag_{k'}(p')]=\delta_{kk'}2\pi \delta(p-p')\,.
\end{equation}
Here $p$ corresponds to the standard momentum but $k$ is an off-shell discrete label which arises as a consequence of the compactified time. As we show below, this discrete label is responsible for the thermal features of the Unruh effect.

On the other hand, we can invert the previous relations to write
\begin{equation}\label{eq:binv}
    b_k(p)= \int_0^{\beta} \frac{d\eta_E}{\sqrt{\beta}} \int_{-\infty}^\infty d\xi\, e^{i\omega_k \eta_E}e^{-ip \xi} \left(\sqrt{\frac{|p|}{2}}\phi(\eta_E,\xi)+\frac{i}{\sqrt{2 |p|}}\Pi(\eta_E,\xi)\right)\,,
\end{equation}
which shows that the normal modes of the action are not localized, neither in space nor in time. We can nonetheless define a Fourier transform in time
\begin{equation}
    b(\eta_E,p)=\frac{1}{\sqrt{\beta}}\sum_{k} e^{-i\omega_k \eta_E}b_k(p)\,.
\end{equation}
This is a unitary transformation leading to  $[b(\eta_E,p),b^\dag(\eta'_E,p')]=\delta(\eta_E-\eta'_E)2\pi\delta(p-p')$. One can easily see that these modes are operators acting trivially except at constant $\eta_E$. Let us show this in the particular case $\eta=0$. In fact, by definition, and by using Eq.\ \eqref{eq:binv},  we find 
\begin{equation}\label{eq:b0fields}
       b(0_\eta,p)=\int_{-\infty}^\infty d\xi\, e^{-ip \xi} \left(\sqrt{\frac{|p|}{2}}\phi(0_\eta,\xi)+\frac{i}{\sqrt{2 |p|}}\Pi(0_\eta,\xi)\right)\,,
\end{equation}
 where we used that $\frac{a}{2\pi}\sum_k e^{i\omega_k (\eta-\eta')}=\delta(\eta-\eta')$. Notice also that if we write this mode in terms of $(t_E,x)$ coordinates, and use the transformation rules \eqref{eq:diffeomor}, it becomes explicit that this ladder operator acts only in the right ray $(0,x)$ for $x>0$.

 Let us now return to $M_E$. 
In these coordinates we notice that the discrete spectrum seen in $(\eta_E,\xi)$ variables can be directly understood from the spectrum of $\partial_n$ in first quantization language, where $n^\mu$ is the one defined in Eq.\ \eqref{eq:nmuunruheuclidean}. In fact, by defining
$
    x_i=\frac{a_{x_i}+a_{x_i}^\dagger}{\sqrt{2}}
$, $p_i=\frac{a_{x_i}-a_{x_i}^\dagger}{i\sqrt{2}}$, $
    x_0=t_E, x_1=x$,
a direct calculation yields
\begin{equation}\label{eq:Lrotations}
   \frac{i}{a}\partial_n=L=-i\left(a_t^\dagger a_x-a_x^\dagger a_t\right)
    =a_+^\dagger a_+-a_-^\dagger a_-,
\end{equation}
where we have introduced the unitary transformation
$
    a_t=\frac{a_++a_-}{\sqrt{2}}$, $
    a_x=\frac{a_--a_+}{i\sqrt{2}}$. Here $L$ is just the standard angular-momentum operator acting on the Euclidean plane $M_E$ brought to normal form. We remark that the spectrum of $L$ is not bounded from below, contrary to what happens to a Hamiltonian.

Let us now notice that in $M_E$ it becomes feasible to apply 
 Theorem \ref{th:map}, since the action is defined in the full plane. There is no horizon in Euclidean coordinates. Thus, in complete analogy with our Lorentzian derivation, one obtains 
\small
\begin{align}\label{eq:euclideantheorem}
        \lim_{\tau \to 0}\langle \sqrt{\tau}\phi(t_E,x)\sqrt{\tau}\phi(t'_E,y)\rangle_\tau&={}_M\langle 0|\hat{T}_E\,\phi_H(t_E,x)\phi_H(t'_E,y)|0\rangle_M \nonumber\\
          \lim_{\tau \to 0}\langle \sqrt{\tau}\phi(t_E,x)\sqrt{\tau}\pi(t'_E,y)\rangle_\tau&=[a^2(y^2+t'^2_E)]^{-1}\;{}_M\langle 0|\hat{T}_E\,\phi_H(t_E,x)i\partial_{\eta_E} \phi_H(t'_E,y)|0\rangle_M\nonumber \\
            \lim_{\tau \to 0}\langle \sqrt{\tau}\pi(t_E,x)\sqrt{\tau}\pi(t'_E,y)\rangle_\tau&=[a^2(x^2+t^2_E)]^{-1}[a^2(y^2+t'^2_E)]^{-1}\nonumber\\&\times{}_M\langle 0|\hat{T}_E\,i\partial_{\eta_E} \phi_H(t_E,x)i\partial_{\eta_E}\phi_H(t'_E,y)|0\rangle_M\,,
    \end{align}
    \normalsize
where we have written $\partial_{\eta_E}\equiv \partial_n$, $n^2=a^2(x^2+t^2_E)$, the Heisenberg picture corresponds to imaginary time evolution, and where the correlator indicates $\langle \dots \rangle_\tau\equiv {\rm Tr}[e^{-\tau \mathcal{S}_E^R}\dots]/{\rm Tr}[e^{-\tau \mathcal{S}_E^R}]$, namely ``expectation values'' with respect to $\mathcal{R}_E=e^{-\tau \mathcal{S}_E^R}/{\rm Tr}[e^{-\tau \mathcal{S}_E^R}]$. We see that the Euclidean action is still giving us information about the Minkowski vacuum. To make further progress we notice that diffeomorphism invariance implies
\begin{equation}
    [a^2(x^2+t^2_E)]\pi(t_E,x)=\Pi(\eta_E,\xi)\,,
\end{equation}
for $t_E=t_E(\eta_E,\xi)$, $x=x(\eta_E,\xi)$. On the other hand, on the r.h.s. we recognize that $i\partial_{\eta_E} \phi_H(t_E,x)=\Pi_H(\eta_E,\xi)$, the standard momentum analytically continued to Euclidean time and satisfying $[\phi(\xi),\Pi(\xi')]=i\delta(\xi-\xi')$. Thus, since both the scalar field and the momentum $\Pi$ are mapped to their corresponding Heisenberg version we can summarize Eqs.\ \eqref{eq:euclideantheorem} in a rather convenient way:
\begin{equation}
\phi(\eta_E,\xi)\longmapsto \phi_H(\eta_E, \xi),
 \qquad
\Pi(\eta_E,\xi)\longmapsto\Pi_H(\eta_E,\xi)\,,
 \label{eq:canonical-rindler-map}
\end{equation}
where this identification holds inside correlators of the quantum action and Minkowski vacuum respectively.

The result in Eq.\ \eqref{eq:canonical-rindler-map} is particularly useful since, considering Eq.\ \eqref{eq:b0fields} in particular, it immediately implies 
\begin{equation}
    b(0_\eta,p) \longmapsto b(p)\,,
\end{equation}
for $b(p)$ the standard Rindler modes diagonalizing $H$ at a given time (see Appendix \ref{app:rindlerexpl} for an explicit discussion on standard Rindler modes). This leads to 
\begin{equation}
    \lim_{\tau\to 0}\tau \langle b^\dag(0_\eta,p) b(0_\eta,p)\rangle_\tau=\langle 0_M|b^\dag(p) b(p) |0_M\rangle\,,
\end{equation}
with the r.h.s.  the standard expectation value of the number of particles at fixed momentum $p$ in the Minkowski vacuum according to the non-inertial observer. The importance of this result is that we have successfully identified the quantity in the spacetime approach that corresponds to this observable. Interestingly, the expression on the l.h.s. has a very simple and self-sustaining interpretation: we are computing the mean value in Minkowski spacetime of the number of particles at a given $\eta=0$. These particles are defined by an $\eta$-FT of the normal modes of the quantum action and, as a consequence, they diagonalize the Hamiltonian, defined at fixed $\eta$.\\

\textbf{Unruh effect.} With all the previous results at hand we can immediately derive Unruh's effect. Considering \eqref{eq:diagsrindler}, and the definition of the Fourier modes, we have
\begin{equation}
   \langle b^\dag(0_\eta,p)b(0_\eta,p)\rangle_\tau=\frac{a}{2\pi}\sum_{k,k'}\langle b^\dag_k(p)b_{k'}(p)\rangle_\tau\,.
\end{equation}
On the other hand, since the extended modes satisfy a canonical bosonic algebra, and $\mathcal{S}_E^R$ is quadratic, by using its diagonal form \eqref{eq:diagsrindler} we obtain
\begin{equation}
\langle b^\dag_k(p)b_{k'}(p')\rangle_\tau=\delta_{kk'}2\pi\delta(p-p')\frac{1}{\exp\{-\tau(i\omega_k- |p|)\}-1}\,,
\end{equation}
in complete analogy with the standard Bose-Einstein distribution.
As a consequence,
\begin{equation}\label{eq:vacuumexp}
     \lim_{\tau \to 0} \tau\langle b^\dag(0_\eta,p)  b(0_\eta,p)\rangle_\tau = V\frac{a}{2\pi}\sum_{k=-\infty}^\infty \frac{-1}{i\omega_k- |p|}=V \frac{1}{\exp\left(2\pi|p|/a\right)-1}\,,
\end{equation}
for $V\equiv 2\pi\delta(0_p)=2\pi \int_{-\infty}^\infty \frac{d\xi}{2\pi}$ the volume of space and where we recognized Matsubara's expansion \footnote{Strictly speaking, the Matsubara expansion is well-defined by considering the limit $\eta_E\to 0^+$ of $e^{i\omega_k \eta_E}$ in the numerator of the series. This corresponds to considering $
    \langle b^\dag(0_\eta^+,p)  b(0_\eta,p)\rangle_\tau $ which yields the same result as a limit, and avoid contact terms in Theorem \ref{th:map}.} of the particle density of a thermal state with temperature $\beta^{-1}=a/2\pi$. We have thus directly recovered the thermal mean value characteristic of the Unruh's effect from normal modes of the quantum action.

Let us now notice that the previous calculation also determines the complete reduced state on the right ray. Indeed, since the spacetime state $\mathcal{R}_{E,R}$ is Gaussian (and diagonal) we may  write
\begin{equation}\label{eq:quadraticops}
\mathcal{R}_{E,R}
=\mathcal{R}_{E,R}
\big[\langle b^\dag_{k'}(p')b_k(p)\rangle_\tau\big]\,,\quad
\rho_R
=\rho_R
\Big[\lim_{\tau\to0}\tau
\langle b^\dag(0_\eta,p')b(0_\eta,p)\rangle_\tau\Big]\,,
\end{equation}
where $\rho_R\equiv {\rm Tr}_{\eta_E\neq0}[\mathcal{R}_{E,R}]$
(with small $\tau$ limits understood), and the brackets emphasize
that the corresponding Gaussian operators are determined by the
indicated correlators. Notice that $\rho_R$ acts on the Hilbert
space $h_0$ associated with the ray $\eta_E=0$, and hence it must be a Gaussian function of the 
ladder operators $b(0_\eta,p)$ defined in Eq.~\eqref{eq:b0fields}.
The small $\tau$ limit encodes the regularization of these
operators so that schematically $\tau\delta(0_{\eta_E})\equiv 1$.
This subtlety and a regularization making the partial trace
rigorous are discussed in Appendix~\ref{app:regularization}.

Considering Eq.\ \eqref{eq:quadraticops}, and having computed the thermal occupation numbers in Eq.\ \eqref{eq:vacuumexp} we can readily conclude that $\rho_R=\frac{1}{Z}e^{-\beta H_R}$. The last ingredient required to conclude our derivation of the Unruh's effect is to notice that Eq.~\eqref{eq:canonical-rindler-map} implies
$
{\rm Tr}_{\eta_E\neq0}[\mathcal{R}_{E,R}]
=
{\rm Tr}_L|0_M\rangle\langle0_M|$, 
where the equality is understood as an equality among correlators of operator insertions in the right-wedge in the small $\tau$ limit.
Thus, with the aforementioned continuum subtleties understood, we may summarize our derivation of the Unruh effect in a single chain  of equalities:
\begin{equation}
{\rm Tr}_L|0_M\rangle\langle0_M|={\rm Tr}_{\eta_E\neq0}[\mathcal{R}_{E,R}]
=\frac{1}{Z}e^{-\beta H_R}
\,.
\label{eq:right-ray-reduced-state}
\end{equation}
The first equality is a consequence of the Euclidean version of Theorem \ref{th:map}. The second follows by recognizing that the right ray modes are the FT of the normal modes of $\mathcal{S}_E$, thus allowing one to compute the partial trace explicitly.  \\

We  remark that as usual the proper time of an observer at fixed $\xi$ is
$
d\tau_\xi=e^{a\xi}d\eta$. 
Thus $\partial_\eta$ coincides with the proper-time derivative only for the
trajectory $\xi=0$. This trajectory has proper acceleration \(a\). In this sense,
the normalization of the Rindler time \(\eta\), and hence of the corresponding
Hamiltonian and ladder operators, is tied to the observer with acceleration $a$. The corresponding reference frame is the one observing the thermal spectrum with temperature $a/2\pi$.

 Notice also that $\langle b^\dag(\eta_E,p)b(\eta_E,p)\rangle_\tau$ is independent of $\eta_E$ so that the result holds for all Rindler's times.
In addition, we notice that one can easily generalize this approach to describe excited states by similar means. Basically, for each additional ladder operator inserted  on the r.h.s. one should add a proper extended ladder operator on the l.h.s. multiplied by $\sqrt{\tau}$.

\subsubsection{Thermofield double state as a time-reversed spacetime state}
\label{sec:right-ray-reduction}

It is now interesting to frame the usual identification of the Minkowski vacuum with a thermofield double (TFD) state within the context of spacetime states. We provide a direct spacetime derivation of this result using that the 
TFD density matrix is related to a marginal of the spacetime state by a partial time-reversal.

If we want to recover the full Minkowski vacuum we need to consider the two Euclidean rays $\eta_0=0$ and
$\eta_1=\beta/2$. Using the Fourier transform introduced
above, the corresponding canonically normalized ladder
operators are
\begin{equation}
b_{t,p}=\sqrt{\frac{\tau}{V}}\,b(\eta_t,p)
=\sqrt{\frac{\tau}{\beta V}}\sum_k
e^{-i\omega_k\eta_t}b_k(p)
=\sqrt{\frac{\tau}{\beta V}}\sum_k(-1)^{kt}b_k(p)\,,
\end{equation}
where $t=0,1$, and with both temporal and spatial regulators. The latter is the usual finite volume $V$ regularization, employed in the standard definition of the TFD state. 
We can then write
\begin{equation}\label{eq:matrixformT}
\mathcal{T}_{0,\beta/2}={\rm Tr}_{\eta_E\neq 0,\beta/2}[\mathcal{R}_{E,R}]
=\frac{1}{Z}\prod_p \exp\left[
        \begin{pmatrix}
            b_0^\dag \quad b_1^\dag
        \end{pmatrix}M\begin{pmatrix}
            b_0 \\ b_1
        \end{pmatrix}
   \right]\,,
\end{equation}
where we omitted the momentum index for ease of notation. The product in $p$ is understood to hold under the same spatial regularization above. 
Let us now show how to determine $M$. Since $\mathcal{T}_{0,\beta/2}$ is gaussian we have 
\begin{equation}\label{eq:quadraticcorr}
    {\rm Tr}\big[\mathcal{T}_{0,\beta/2}\,b^\dag_{t}b_{t'}\,\big]=\big[(e^{-M}-\mathbbm{1})^{-1}\big]_{tt'}\,,
\end{equation}
at fixed equal $p$. 
On the other hand, we want to equate these correlators with the ones computed via $\mathcal{R}_{E,R}$. The latter are determined by our previous right-right correlator in Eq.\ \eqref{eq:vacuumexp}, and by the following left-left and right-left correlators: 
\begin{align}
     \tau\langle b^\dag(\beta/2,p)  b(\beta/2,p)\rangle_\tau&=\frac{a}{2\pi}\sum_{k,k'} (-1)^{k+k'} \tau\langle b^\dag_k(p)  b_{k'}(p)\rangle_\tau\longrightarrow V\frac{a}{2\pi}\sum_{k=-\infty}^\infty \frac{-1}{i\omega_k- |p|}\\
     \tau\langle b^\dag(0,p)  b(\beta/2,p)\rangle_\tau &=\frac{a}{2\pi}\sum_{k,k'} (-1)^{k'} \tau\langle b^\dag_k(p)  b_{k'}(p)\rangle_\tau\longrightarrow V\frac{a}{2\pi}\sum_{k=-\infty}^\infty \frac{-(-1)^k}{i\omega_k- |p|}\,,
\end{align}
where the last expressions hold on the $\tau\to 0$ limit.
Now the first series is just the Matsubara expansion of $V \frac{1}{e^{\beta|p|}-1}$ that we employed in Eq.\ \eqref{eq:vacuumexp}. The second is also a Matsubara expansion, yielding $V \frac{e^{-\beta|p|/2}}{1-e^{-\beta|p|}}$. We recall that $V$ comes from the factor $2\pi \delta(p-p')$. 
We can then write the correlators in compact form
\begin{equation}
    \frac{1}{V}\lim_{\tau\to 0}\tau \langle b^\dag(\eta_t,p)  b(\eta_{t'},p)\rangle_\tau=\frac{1}{1-q^2}
\begin{pmatrix}
q^2&q\\
q&q^2
\end{pmatrix}_{tt'}\equiv C_{tt'}\,,
\end{equation}
where $q=e^{-\beta |p|/2}$.  
By comparing with Eq.\ \eqref{eq:quadraticcorr}, we then impose
$
    (e^{-M}-\mathbbm{1})^{-1}=C
$
leading directly to 
\begin{equation}\label{eq:expM}
    e^M=\begin{pmatrix}
    0 &q\\
    q & 0
\end{pmatrix}\,, \qquad M=\begin{pmatrix}
            i\frac{\pi}{2}-\frac{\beta \omega}{2} & -i\frac{\pi}{2}\\
            -i\frac{\pi}{2} & i\frac{\pi}{2}-\frac{\beta \omega}{2}
        \end{pmatrix}\,,
\end{equation} where we have taken the principal branch of the  logarithm and where $\omega\equiv |p|$. By comparing with Eq.\ \eqref{eq:matrixformT}, and noting that the imaginary part of $M$ is a two-time Fourier transform, we finally obtain
\begin{equation}\label{eq:euclideansttwo}
\mathcal{T}_{0,\beta/2}
={\rm Tr}_{\eta_E\neq 0,\beta/2}[\mathcal{R}_{E,R}]
=\frac{1}{Z}e^{-\frac{\beta H_R}{2}}
\otimes e^{-\frac{\beta H_R}{2}}\,\text{SWAP}\,.
\end{equation}
We see that the left-right reduced state is precisely the Euclidean version of the two-time spacetime state introduced in Eq.~\eqref{eq:T0t}, with $U^\dagger\to U^{-1}$ for imaginary-time evolution. While we derived this result from gaussian considerations, a discrete time approach discussed in the Appendix~\ref{app:regularization} shows that this form of the reduced spacetime state holds for general theories.

Let us emphasize an interesting peculiarity characterizing Rindler observers. While a typical spacetime state associates $h_0$ and $h_1$ to two different (possibly Euclidean) time-slices, as in Figure \ref{fig:discretemap}, the current geometry associates $h_0$ to the right ray and $h_1$ to the left ray. 
This identification is not apparent from the r.h.s. of
Eq.~\eqref{eq:euclideansttwo}, but follows from the global
spacetime state $\mathcal{R}_{E,R}$ and the map of
Eq.~\eqref{eq:euclideantheorem}.

\begin{figure}[t!]
    \centering
    \includegraphics[width=\linewidth]{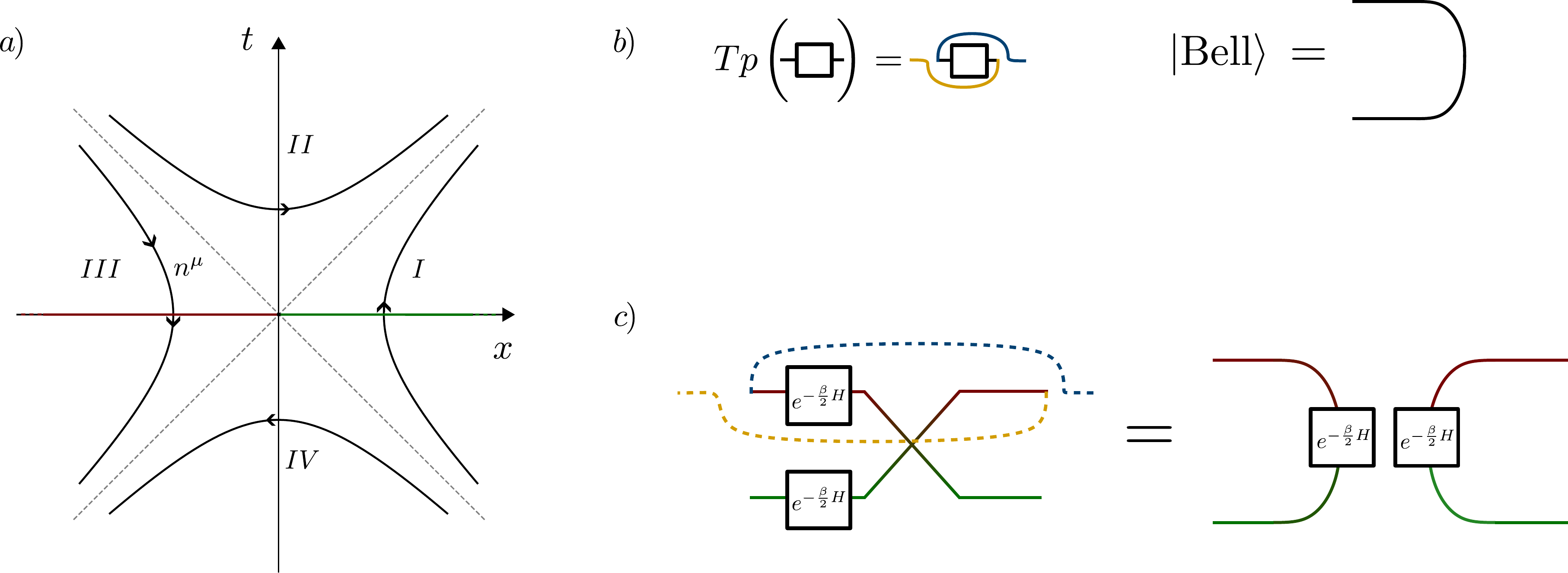}
    \caption{On panel a) we depict the full Minkowski spacetime and the $n^\mu \partial_\mu$ trajectories. The Euclidean and Lorentzian correlators can be directly compared within the right and left rays (highlighted in green and red respectively).
    Within these rays $n^\mu$ has opposite time orientations, leading to time-reversed correlators on the left ray. On panel b) the definition of the partial transpose implementing the time-reversal, and of a Bell state in diagrammatic notation. On panel c) applications of the transformation to a two-time spacetime state. We see that this operation converts the SWAP onto a Bell projector leading to a vectorization of $\sqrt{\rho}$ and hence to the canonical purification of $\rho_R$ via the TFD state.}
    \label{fig:timerevdiagram}
\end{figure}

With the two-rays spacetime state at hand, we can now discuss its relationship with the Minkowski vacuum. 
Recalling Theorem \ref{th:map} it is straightforward to see that the insertion of operators at initial and half $\eta_E$ yields 
\begin{equation}
 \begin{aligned}
 \phi(0,\xi)&\longmapsto\phi_R(\xi),
  &\qquad
 \Pi(0,\xi)&\longmapsto+\Pi_R(\xi),\\
 \phi(\beta/2,\xi)&\longmapsto\phi_L(\xi),
  &
\Pi(\beta/2,\xi)&\longmapsto-\Pi_L(\xi)\,,
 \end{aligned}
 \label{eq:two-ray-canonical-map}
\end{equation}
where the arrows indicate the proper correlators computed through $\mathcal{R}_{E,R}$ and the first Eq.\ is just Eq.\ \eqref{eq:canonical-rindler-map}). Here
$
 \Pi_R=\partial_{\eta_R}\phi_R \equiv i \partial_{\eta_E}\phi_R$,
 $\Pi_L=-\partial_{\eta_L}\phi_L \equiv  -i\partial_{\eta_E}\phi_L$
are the canonical \emph{Lorentzian} momenta defined according to the future orientation of Minkowski time. The left coordinate system corresponding with these derivatives is given by $at=-e^{a\xi}\sinh(a\eta_L)$, $ax=-e^{a\xi}\cosh(a\eta_L)$.
Let us remark that the sign in front of the left momentum is important and can be rigorously explained: take the global equal-time ($t=0$) Minkowski algebra $[\phi(x(\xi)),\pi(x(\xi'))]=i\delta(x(\xi)-x(\xi'))=i\delta(\xi-\xi')e^{-a\xi}$. Then, using that $\phi$ is a scalar, preservation of the algebra leads to $e^{a\xi}\pi(x(\xi))\equiv \Pi_L(\xi)$. But $\pi(x(\xi))=\partial_t \phi(x(\xi))=-e^{-a\xi} \partial_{\eta_L} \phi(\xi)$ leading to the extra sign.
In other words, $\Pi_L$ is the momentum compatible with the canonical symplectic structure inherited from the global Minkowski Cauchy surface. See also Figure \ref{fig:timerevdiagram}.

We see that while the right ray reproduces the standard momentum, the 
 antipodal ray produces the
time-reversed version of the left-canonical algebra. If we introduce a map so that  $\Theta_L(\phi_L)=\phi_L$, $
 \Theta_L(\Pi_L)=-\Pi_L$ and which preserves the right algebra we can write 
\begin{equation}\label{eq:partialtwotimes}
    \mathcal{T}_{0,\beta/2}=\Theta_L (|0_M\rangle \langle 0_M|)\,,
\end{equation}
 or, equivalently, to recover the Minkowski vacuum we need to apply this involution to the reduced spacetime state, i.e. 
 \begin{equation}
    |0_M\rangle \langle 0_M|=\Theta_L(\mathcal{T}_{0,\beta/2})=\Theta_L\left({\rm Tr}_{\eta_E\neq 0, \beta/2}[\mathcal{R}^{(\epsilon)}_{E,R}]\right)\,.
\end{equation}
 This is the main result connecting SQM to the standard Minkowski vacuum.

To make further progress we need to define the map $\Theta_L$ explicitly. Let us first notice that given a single mode and ladder operators a transpose in the Fock basis yields $b^T=b^\dag$, $(b^\dag)^T=b$ as it follows from $b=\sum_{n\geq 1}\sqrt{n}|n-1\rangle\langle n|$. Then, for position and momentum $q=\frac{b+b^\dag}{\sqrt{2\omega}}$, $p=-i\sqrt{\frac{\omega}{2}}(b-b^\dag)$ we obtain respectively $q^T=q$, $p^T=-p$. 
 In the QFT version what we actually need is 
 \begin{equation}
    \Theta(b(p))=b^\dag(-p)\,.
 \end{equation}
In fact,  a simple transposition would send $\phi(\xi)\to \phi(-\xi)$ as it follows from the plane-wave expansion containing $\sim b(p) e^{ip\xi}+b^\dag(p) e^{-ip\xi}$. 
We can then write the transformation as follows. Let $Tp(.)$ denote ordinary transposition
in this basis, and let $Sp(.)$ reverse the momentum labels of the
left modes, namely 
\begin{equation}
 Tp\!\left(|n\rangle_p\langle m|\right)
 =|m\rangle_p\langle n|,
 \qquad
  Sp (b_{L,p})=b_{L,-p}.
 \label{eq:fock-transpose-momentum-reflection}
\end{equation}
The full transformation is then 
$\mathbbm{1}_R\otimes \Theta_L=\mathbbm{1}_R\otimes \mathcal Sp\circ Tp$ where we emphasized that we need to apply it to the left modes only.

We can now apply the same two operations directly to $\mathcal{T}_{0,\beta/2}$. The result is particularly transparent
in diagrammatic form as we depict in Figure  \ref{fig:timerevdiagram}. We also notice that the type of realignment involved closely resembles the type of map connecting  spacetime states to superdensity operators \cite{cotler2018superdensity}  discussed in \cite{diaz2026unifying}. 
Let us begin by considering the SWAP operator in its factorized form
\begin{equation}
 \operatorname{SWAP}_{RL}
 =
 \prod_p\left[
 \sum_{n,m=0}^{\infty}
 |n\rangle_{R,p}\langle m|
 \otimes
 |m\rangle_{L,p}\langle n|
 \right],
 \label{eq:factorized-swap}
\end{equation}
where the product denotes a tensor product over the regulated modes.
First, ordinary transposition on the left converts each mode SWAP into a
rank-one operator:
\begin{equation}
 (\mathbbm{1}_R\otimes Tp)(\operatorname{SWAP}_{RL})
 =
 \prod_p\,
 |\text{Bell}_{p,p}\rangle
 \langle\text{Bell}_{p,p}|\,,
 \label{eq:swap-to-ordinary-bell}
\end{equation}
where $|\text{Bell}_{p,p}\rangle
 =
 \sum_{n=0}^{\infty}|n\rangle_{R,p}|n\rangle_{L,p}$. 
The second operation simply reverses every left momentum label. Defining
\(
|\text{Bell}_{p,-p}\rangle
=\sum_{n=0}^{\infty}|n\rangle_{R,p}|n\rangle_{L,-p}
\),
we therefore find
\begin{equation}
 (\mathbbm{1}_R\otimes \Theta_L)
 (\text{SWAP}_{RL})
 =
 \prod_p\,
 |\text{Bell}_{p,-p}\rangle
 \langle\text{Bell}_{p,-p}|.
 \label{eq:swap-to-reflected-bell}
\end{equation}
Finally, consider the full reduced spacetime state $\mathcal{T}_{0,\beta/2}$. 
Since the Rindler energies depend only on \(|p|\), applying the reflection
transpose gives
\begin{equation}
 \begin{aligned}
 (\mathbbm{1}_R\otimes \Theta_L)\mathcal{T}_{0,\beta/2}
 &=
 \frac{1}{Z_R}\prod_p
 \sum_{n,m=0}^{\infty}
 e^{-\frac{\beta|p|}{2}(n+m)}
 |n\rangle_{R,p}|n\rangle_{L,-p}
 \langle m|_{R,p}\langle m|_{L,-p} \\
 &=
 |\text{TFD}\rangle
 \langle\text{TFD}|,
 \end{aligned}
 \label{eq:thermal-swap-to-tfd}
\end{equation}
where
\begin{equation}
 |\text{TFD}\rangle
 =
 \prod_p\left[
 \sqrt{1-e^{-\beta|p|}}
 \sum_{n=0}^{\infty}
 e^{-\beta|p|n/2}
 |n\rangle_{R,p}|n\rangle_{L,-p}
 \right]\,.
 \label{eq:reflected-tfd}
\end{equation}
In fact,  $|\text{TFD}\rangle= |\sqrt{\rho}\rangle \rangle= (\sqrt{\rho_R}\otimes \mathbbm{1})\, \prod_p |\text{Bell}_{p,-p}\rangle$, namely, the canonical purification of $\rho_R$.  
This is the standard Minkowski-vacuum thermofield double. 
If we combine this result with Eq.\ \eqref{eq:partialtwotimes} we can conclude that $|0_M\rangle=|\text{TFD}\rangle$. 
We see that SQM provides a natural derivation of the standard identification of the Minkowski vacuum with the purification of the right thermal state seen by accelerated observers.

We can also directly derive Unruh modes from the previous construction. By using Eq.\ \eqref{eq:expM} and the commutation relations we have 
\begin{equation}
     b_0 \mathcal{T}_{0,\beta/2} = q \mathcal{T}_{0,\beta/2} b_1\,, \qquad
     b_1 \mathcal{T}_{0,\beta/2} = q \mathcal{T}_{0,\beta/2} b_0\,,
\end{equation}
holding for all $p$. 
 If we now apply the transformation $\Theta_L$ to both side of these equations, restoring the momentum dependence, using Eq.\ \eqref{eq:thermal-swap-to-tfd} and  that under transposition the product of two operators is inverted, we get 
 \begin{equation}
     b_{0,p} |0_M\rangle \langle 0_M|= q_p  b^\dag_{1,-p} |0_M\rangle \langle 0_M|\,, \qquad 
      b_{1,-p} |0_M\rangle \langle 0_M| =   q_p  b^\dag_{0,p} |0_M\rangle \langle 0_M|\,,
 \end{equation}
 where we also considered the adjoint of the second equation. 
By rearranging, this directly implies $d^R_p|0_M\rangle=d^L_{-p}|0_M\rangle=0$ for 
\begin{equation}
    d^R_p=\frac{1}{\sqrt{1-q_p^2}}(b_{R,p}-q_pb^{\dag}_{L,-p})\,,\quad  d^L_{-p}=\frac{1}{\sqrt{1-q_p^2}}(b_{L,-p}-q_pb^{\dag}_{R,p})\,,
\end{equation}
where we have relabeled the two Euclidean times with the corresponding ray so that one can directly recognize Unruh modes \cite{unruh1976notes}.

\subsection{Lorentzian approach and the global spacetime state}\label{sec:unruhlorentz}

While the quantum action $\mathcal{S}^R$ of \eqref{eq:rindlerminkowski} directly accessible to Rindler observers has the problem of the horizon, it is quite clear that no actual obstruction appears in Minkowski spacetime.
This means that in principle we could define an ``extension'' of the corresponding spacetime states so that its spacetime marginals in region I coincide with the Rindler ones. By recalling that the boost generator of Eq.\ \eqref{eq:boostgenerator} is well-defined in all $M$, and that it coincides with the geometrical time translations of Rindler observer, the choice is natural: we can define a quantum action in all
spacetime $M$ by simply taking $n^\mu=a(x,t)^\mu$. The corresponding vector field is
$B=a(x\partial_t+t\partial_x)$ and the Lorentzian action reads
\begin{equation}
 \mathcal{S}_B=\int_{M}dt\,dx\left\{
 \pi \partial_n \phi-\frac{1}{2}\left[
 n^2\pi^2+
n^{-2}\bigl[a(t\partial_t+x\partial_x)\phi\bigr]^2
 \right]\right\}.
 \label{eq:full-Minkowski-action}
\end{equation}
More precisely, this expression is understood as the usual small imaginary time limit
$\varphi\rightarrow0^+$ of the action for which 
$n^\mu=a(x,e^{-i\varphi}t)^\mu$ with $\varphi$ parameterizing the Wick rotation, so that at $\varphi=\pi$ the Euclidean $n^\mu$ is recovered.
In this way the action is regular
away from the origin before the real time limit is taken. The corresponding spacetime state is $\mathcal{R}_B=\frac{1}{Z}e^{i\tau \mathcal{S}_B}$ and it is defined in all standard Minkowski spacetime.

Notice that one can define a system of coordinates adapted to $n^\mu$ in the four Minkowski regions 
as
\begin{equation}
\begin{array}{lll}
 \text{I}: & at=e^{a\xi}\sinh(a\eta_R),
    & ax=e^{a\xi}\cosh(a\eta_R),\\
 \text{III}: & at=-e^{a\xi}\sinh(a\eta_L),
    & ax=-e^{a\xi}\cosh(a\eta_L),\\
 \text{II}: & at=e^{a\zeta}\cosh(a\chi_F),
    & ax= e^{a\zeta}\sinh(a\chi_F),\\
 \text{IV}: & at=-e^{a\zeta}\cosh(a\chi_P),
    & ax=-e^{a\zeta}\sinh(a\chi_P).
\end{array}
\label{eq:four-Minkowski-charts}
\end{equation}
Indeed, $B=\partial_{\eta_R}$ in I, $B=\partial_{\eta_L}$ in III,
$B=\partial_{\chi_F}$ in II, and $B=\partial_{\chi_P}$ in IV.
Accordingly, the metric is
$ds^2=e^{2a\xi}(d\eta_{R,L}^2-d\xi^2)$ in the Rindler regions and
$ds^2=e^{2a\zeta}(d\zeta^2-d\chi_{F,P}^2)$ in the complementary regions.
Thus the same action covers all four regions, even though $B$ is timelike
in I, III and spacelike in II, IV.  Contrary to the Euclidean case, no single observer coordinates can cover all four regions while retaining $n^\mu$ as the corresponding foliation.

Let us now notice that we may apply Theorem \ref{th:map} directly. It is useful to distinguish the canonical momentum density from the signed norm of the boost field. In each chart we define $\Pi(X)=\sqrt{g}\,\pi(X)$, so that $\sqrt{g}=e^{2a\xi}$ in regions I, III and $\sqrt{g}=e^{2a\zeta}$ in regions II, IV, while $n^2=a^2(x^2-t^2)$ is positive in I, III and negative in II, IV. Hence $[\phi(X),\Pi(Y)]=i\delta^{(2)}(X-Y)$ in all four charts. Theorem \ref{th:map} then implies for $\varphi\to 0^+$ \footnote{
Throughout this section we consider insertions away from the
Rindler horizons, where $n^2\neq 0$. Notice, however, that the
identification $n^2\pi\mapsto B\phi_H$ remains well defined
even on the horizons, since the boost vector field is smooth
throughout Minkowski spacetime.}
\begin{equation}\label{eq:SBmap}
    \phi(X)\mapsto\phi_H(X),\qquad
\Pi(X)\mapsto {\rm sgn}(n^2)\,B\phi_H(X)\,.
\end{equation}
Thus, using Eq.\ \eqref{eq:four-Minkowski-charts},
$\Pi_{\rm I}\mapsto\partial_{\eta_R}\phi_H$,
$\Pi_{\rm III}\mapsto\partial_{\eta_L}\phi_H$,
$\Pi_{\rm II}\mapsto-\partial_{\chi_F}\phi_H$, and
$\Pi_{\rm IV}\mapsto-\partial_{\chi_P}\phi_H$.
In region III, $\eta_L$ follows the boost flow and is therefore past-directed; with the future-directed left canonical momentum defined as $\Pi_L^H=-\partial_{\eta_L}\phi_H$, this becomes $\Pi_{\rm III}\mapsto-\Pi_L^H$, in agreement with the Euclidean construction above.

Let us now discuss in which sense the spacetime states $\mathcal{R}_B$ reduced to region I are what one would expect. 
To make the notion of reduction precise, we first notice that we may factorize (under any proper regularization) the spacetime Hilbert space as $\mathcal{H}=\mathcal{H}_{\rm I}\otimes\mathcal{H}_{\rm II}\otimes\mathcal{H}_{\rm III}\otimes\mathcal{H}_{\rm IV}$. We can then write $\mathcal{R}_{\rm I}={\rm Tr}_{{\rm II}\cup{\rm III}\cup{\rm IV}}[\mathcal{R}_B]$.
Let us now discuss how the partial traces are defined when rays are considered. Let us take first the following simple example within region I. We discretize the boost coordinate $\eta_R$ so that a reduction to a fixed ray $\Sigma_{\eta_0}$ is obtained by tracing all factors with $\eta_R\neq\eta_0$. In particular, $\mathcal{T}_0={\rm Tr}_{\eta_R\neq0}[\mathcal{R}_{\rm I}]$ reproduces, by construction, all correlators of $\mathcal{R}_B$ with insertions restricted to $\Sigma_0\equiv R$.  If we compare with the results in Section \ref{sec:euclidean} we see that all the following equalities hold
\begin{equation}
{\rm Tr}_{\eta_R\neq0}[\mathcal{R}_{\rm I}]=   {\rm Tr}_{\eta_E \neq 0}[\mathcal R_{E,R}]
 =\frac{e^{-\beta H_R}}{Z}=\Tr_L|0_M\rangle\langle 0_M|\,.
\end{equation}
Thus, on the right initial ray both the Euclidean spacetime state and $\mathcal{R}_B$ gives the same marginal.  More generally, for a ray $\Sigma_{\eta_0}$ one finds
${\rm Tr}_{\eta_R\neq\eta_0}[\mathcal{R}_{\rm I}]
=U(\eta_0)\rho_R U^\dagger(\eta_0)=\rho_R$,
where the last equality follows from $[\rho_R,H_R]=0$.

We remark that the previous argument relies in part on the results
of Section~\ref{sec:euclidean}. In fact, while we identify the reduced
spacetime state of $\mathcal{R}_B$ by matching its correlators with
those of the Minkowski vacuum, its explicit form follows from the
partial trace already evaluated in the Euclidean case.
Interestingly, one may attempt to evaluate the partial trace of
$\mathcal{R}_B$ directly, following a similar approach to that used
for $\mathcal{R}_{E,R}$. In fact, regarding the Lorentzian action as an
analytic continuation of the Euclidean one suggests a corresponding
continuation of its normal modes,  discussed in
Appendix~\ref{app:global-action-diagonalization}.
The essential idea is that while in the Euclidean construction we diagonalize the rotation generator $L$ in
Eq.~\eqref{eq:Lrotations}, the continued modes are instead associated
with the diagonalization of 
\begin{equation}
    L_\varphi=(i/a)n_\varphi^\mu\partial_\mu
=i(x\partial_t+e^{-i\varphi}t\partial_x)\,.
\end{equation}
For $0<\varphi<\pi$, the discrete eigenvalue structure  of $L_\pi=L$ is retained,
but $L_\varphi^\dagger\neq L_\varphi$, so the diagonalization
involves biorthogonal modes. In contrast, the strictly Lorentzian
generator $L_0=(i/a)B$ is Hermitian but has a continuous spectrum.

In the following subsections, we continue to identify reduced
spacetime states associated with other regions by matching their
correlators with those of $\mathcal{R}_B$, rather than by explicitly
evaluating partial traces through normal modes, which would require
additional care in the Lorentzian limit.
We emphasize that $\mathcal{R}_B$ remains fundamental: it is the single
global object from which spacetime states associated with arbitrary
subregions are defined.

\subsubsection{Two-ray reductions across arbitrary regions}\label{sec:generaltwrays}

\begin{figure}[t!]
    \centering
\includegraphics[width=\linewidth]{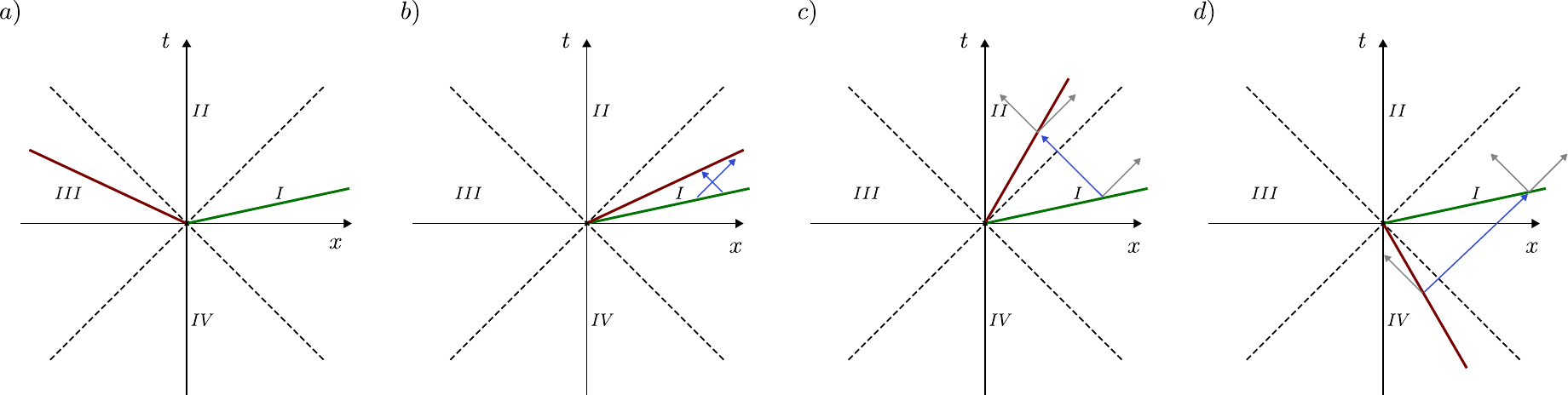}
    \caption{The four possible two-ray scenarios in which one ray lies in region I. We remark the orientation of causal propagation with light-rays (blue arrows).
Scenario a) corresponds to the standard Unruh configuration, identifying
the Minkowski vacuum with the TFD state. The rays are causally disconnected and standard QM applies. Scenario b) consists of two
causally connected Cauchy slices within region I. Scenario c) allows
causal propagation only in the I$\to$II direction, so that a Rindler
observer confined to region I cannot receive signals from region II.
Scenario d) has the opposite causal orientation, allowing propagation
from IV to I but not conversely.}
    \label{fig:tworays}
\end{figure}

It is now interesting to study the generalization of the results concerning the TFD state in Section \ref{sec:right-ray-reduction}. Therein, we recovered the TFD state from a two ray reduction, where the rays corresponded with $\eta_L=0, \eta_R=0$. Here we recover the same result with $\mathcal{R}_B$ but we also consider more general rays occupying different spacetime regions. 
The different possible scenarios are depicted in Figure \ref{fig:tworays}, with scenarios b), c) and d) going beyond standard quantum states. 
We summarize our results for different scenarios in Table \ref{tab:two-ray-summary}. Therein we emphasize how spectral and non-Hermiticity properties capture different information.

\begin{table}[t!]
\centering
\small
\setlength{\tabcolsep}{5pt}
\renewcommand{\arraystretch}{1.25}
\begin{tabular}{c c p{0.25\linewidth} p{0.30\linewidth} p{0.19\linewidth}}
\hline
Scenario & Rays & Causal relation & Spectral structure & Imagitivity \\
\hline
a) & I--III
& Causally disconnected
& Non-trivial spectrum. Related via time reversal to the TFD state 
& Vanishes
\\

b) & I--I
& Causally connected
& Isospectral to scenario a)
& Nonzero
\\

c) & I--II
& Propagation is possible only from I to II
& Rank-one projector 
& Nonzero only for the $p<0$ sector
\\

d) & I--IV
& Propagation is possible only from IV to I
& Rank-one projector 
& Nonzero only for the $p>0$ sector
\\
\hline
\end{tabular}
\caption{\textbf{Properties of two-ray reductions of the global spacetime state.}
The four geometries depicted in Figure \ref{fig:tworays} illustrate that
spectral and non-Hermitian properties capture complementary information.
Scenarios a) and b) are isospectral despite having different causal
structure, while scenarios c) and d) are rank-one projectors whose
mode-resolved imagitivity distinguishes the orientation of causal
propagation. }
\label{tab:two-ray-summary}
\end{table}

Consider first
 $\Sigma_0$ to be the union of the two slices
$\eta_R=\eta_L=0$. With the same regularization used above, the spacetime
Hilbert space factorizes as
\begin{equation}
 \mathcal H=\mathcal H_R\otimes\mathcal H_L\otimes
 \mathcal H_{\mathrm{comp}},
 \label{eq:full-Minkowski-factorization}
\end{equation}
where $\mathcal H_{\mathrm{comp}}$ contains the factors with
$\eta_R\neq0$, $\eta_L\neq0$ and the regions II, IV (one is implicitly including the light-cone as well, which is regulated by $\varphi$).   Theorem~\ref{th:map} identifies the field correlators with those
of the Minkowski vacuum, while on the left slice the boost momentum is
$-\Pi_L$. Hence, for arbitrary products of canonical fields $F_R$ and
$F_L$,
\begin{equation}
 \operatorname{Tr}_{RL}\!\left[
 {\rm Tr}_{\eta_R\neq0,\eta_L\neq0}[\mathcal{R}_B]
 (F_R\otimes F_L)\right]
 =
 \langle0_M\rvert F_R\otimes\Theta_L(F_L)\lvert0_M\rangle,
 \label{eq:full-Minkowski-correlators}
\end{equation}
where $\Theta_L$ is the same left reflection transpose introduced above.
Since this equality holds for a complete set of operators, it follows that
\begin{equation}
 {\rm Tr}_{\eta_R\neq0,\eta_L\neq0}[\mathcal{R}_B]
 =
 \left(\mathbbm{1}_R\otimes\Theta_L\right)
 \bigl(\lvert0_M\rangle\langle0_M\rvert\bigr)
 \label{eq:full-Minkowski-reduction}\,.
\end{equation}
Thus the two-ray Euclidean reduction can also be identified through
the correlators of the global Lorentzian spacetime state.
Considering Eq.\ \eqref{eq:partialtwotimes}, this also implies
\begin{equation}
    {\rm Tr}_{\eta_R\neq0,\eta_L\neq0}[\mathcal{R}_B]
  =
 \mathcal T_{0,\beta/2}.
\end{equation}
We see that the thermal spacetime state $\mathcal T_{0,\beta/2}$
emerges also from the reduced $\mathcal{R}_B$ which, a priori, only involved Lorentzian features.

Let us now notice that the extension to rays with $\eta_R$, $\eta_L$ arbitrary is straightforward. One simply uses that correlation functions now have a common non-trivial Heisenberg evolution that may be instead seen as a Schrodinger evolution $|0_M\rangle\to U(\eta_R)\otimes U(-\eta_L) |0_M\rangle$ for $U(\eta)=e^{-i\eta H_R}$ and $H_R$ the Rindler Hamiltonian. Now, since $\theta_L(H_R)=H_R$ we can immediately conclude that 
\begin{equation}\label{eq:Tscenarioaarb}
    \mathcal{T}_{\eta_R,\eta_L}=U(\eta_R)\otimes U(\eta_L) \mathcal{T}_{0,\beta/2}U^\dag(\eta_R)\otimes U^\dag(\eta_L)\,,
\end{equation}
and finally 
\begin{equation}
    \mathcal{T}_{\eta_R,\eta_L}= \frac{1}{Z}\,e^{-(\beta/2+i\Delta \eta) H_R}\otimes e^{-(\beta/2-i\Delta \eta ) H_R}\, \operatorname{SWAP}\,,
\end{equation}
for $\Delta \eta=\eta_R-\eta_L$. We see that the spectrum is the same as before thus leaving the entropies invariant. We also have $\mathcal{T}^\dag_{\eta_R,\eta_L}=\mathcal{T}_{\eta_R,\eta_L}$
so that corresponding imagitivity \cite{milekhin2025observable} remains null. This agrees with the fact that the complete regions I, III are causally disconnected. \\

 Consider now scenario b), namely two rays in region I. This already constitutes a non-trivial generalization since the two rays are now causally connected. 
 We take the initial ray $\eta_R=0$  and another arbitrary ray $\eta_R$ from region I. The form of spacetime states at two times, together with the initial condition $\rho_R$, immediately yields
\begin{equation}
\mathcal{T}^{\,\operatorname{I},\operatorname{I}}_{0,\eta_R}=(\rho_R \otimes \mathbbm{1}) U^\dag(\eta_R) \otimes U(\eta_R) \,\text{SWAP}=\frac{1}{Z}e^{i(\eta_R+i\beta)H_R}\otimes e^{-i\eta_R H_R}\,\text{SWAP}\,,
\end{equation}
where from now on we add indices to the reduced states indicating the regions under consideration. This form of the spacetime state is fully constrained by its correlators, which coincide with those computed with $\mathcal{R}_B$ on the two rays. 
Let us now notice that $\mathcal{T}^{\operatorname{I},\operatorname{I}}_{0,\eta_R}=(\mathbbm{1}\otimes U(\eta_R))\mathcal{T}^{\operatorname{I},\operatorname{I}}_{0,0}(\mathbbm{1}\otimes U^\dag(\eta_R))$ while 
\begin{equation}\label{eq:TIIfromTther}
    \begin{split}
\mathcal{T}^{\,\operatorname{I},\operatorname{I}}_{0,0}&=(\rho_R\otimes \mathbbm{1})\, \text{SWAP}=(\mathbbm{1}\otimes \rho_R^{-1/2}) (\rho_R^{1/2}\otimes \rho_R^{1/2})\, \text{SWAP}\,(\mathbbm{1}\otimes \rho_R^{1/2})\\&=(\mathbbm{1}\otimes \rho_R^{-1/2})\, \mathcal{T}_{0,\beta/2}\,(\mathbbm{1}\otimes \rho_R^{1/2})\,.
    \end{split}
\end{equation}
Notice that Eq.~\eqref{eq:Tscenarioaarb} provides an alternative way of
understanding this result. Indeed, region III can be analytically continued
into region I according to
$\eta_L=\eta_R+i\beta/2$. Thus, taking the first region-I
ray at $\eta_R=0$ and setting $\eta_L=i\beta/2$ in
Eq.~\eqref{eq:Tscenarioaarb} directly yields Eq.~\eqref{eq:TIIfromTther}.
In this sense, scenario b) may be regarded as an
analytic continuation of
scenario a), implemented explicitly at the level of spacetime states.

The previous considerations show that $\mathcal{T}^{\operatorname{I},\operatorname{I}}_{0,\eta_R}$ and  $\mathcal{T}_{0,\beta/2}$ are isospectral. However, the similarity between the two is not unitary.
In particular, 
the operator is no longer Hermitian and has formal imagitivity 
\begin{equation}
||\mathcal{T}^{\operatorname{I},\operatorname{I}}_{0,\eta_R}-(\mathcal{T}^{\operatorname{I},\operatorname{I}})^\dag_{0,\eta_R}||^2=2(d\,{\rm tr}[\rho^2_R]-1)\,, 
\end{equation}
where $d\equiv {\rm tr}[\mathbbm{1}]$ is the (divergent) Hilbert space dimension. The previous follows from the basic relations $\mathcal{T}^{\operatorname{I},\operatorname{I}\dag}_{0,\eta_R} \mathcal{T}^{\operatorname{I},\operatorname{I}}_{0,\eta_R}=\mathbbm{1}\otimes \rho_R^2$ and where we also used $(\mathcal{T}^{\operatorname{I},\operatorname{I} }_{0,\eta_R})^2=\rho_R \otimes \rho_R$. 
The non-Hermiticity is in agreement with the fact that two Cauchy surfaces on region I are causally connected, as discussed in the preliminary Section \ref{sec:introspacetimeqm} and explicit in the difference between Eqs.\ \eqref{eq:temporal} and \eqref{eq:temporalinverse}. Moreover, since $\mathcal{T}^{\,\operatorname{I},\operatorname{I}}_{0,0}=\prod_p \mathcal{T}^{\,\operatorname{I},\operatorname{I}}_p$ with $\mathcal{T}^{\,\operatorname{I},\operatorname{I}}_p=\frac{1}{Z_p}\sum_{n,m}e^{-\beta \omega_p n}|nm\rangle \langle mn|$, all momentum components have non-vanishing imagitivity. \\

Consider now scenario c). The easiest route to construct the corresponding
reduced state $\mathcal{R}_{RF}$ is to proceed, as in scenario b), by
analytically continuing the region-III ray, now into region II. Explicitly,
we write
$a\eta_L=a\chi_F+i\frac{\pi}{2}$,
$a\xi=a\zeta+i\frac{\pi}{2}$.
Intuitively, we are sending the ray $\eta_L=0$ to the ray $\chi_F=0$
by a $\pi/2$ rotation.
This allows us to write
\begin{equation}\label{eq:TRFmap}
\mathcal{T}^{\,\operatorname{I},\operatorname{II}}_{\eta_R=\chi_F=0}=(\mathbbm{1}\otimes \Theta_F)\big[(\mathbbm{1}\otimes G)\mathcal{T}_{0,\beta/2}(\mathbbm{1}\otimes G^{-1})\big]\,,
\end{equation}
where we introduced the map $\theta_F (\Pi_{II}) = -\Pi_{II}$ and the operator
\begin{equation}
    G=\exp\left[\frac{\pi}{2a}(H_R-P)\right]\,,
\end{equation}
where $H_R=\int \frac{dp}{2\pi}|p|b^\dag(p) b(p)$ is the usual Rindler Hamiltonian while
\begin{equation}
    P=\int \frac{dp}{2\pi}\,p\,b^\dag(p) b(p)\,,
\end{equation}
 is the standard spatial field momentum operator. Let us clarify Eq.\ \eqref{eq:TRFmap}. The transformation $G$ acts on ladder operators as $G^{-1}b(p)G=e^{\frac{\pi}{2a}(|p|-p)}b(p)$ so that its action on fields is given by 
\small
\begin{align}
G^{-1}\phi_{\rm III}(0,\zeta)G
&=
\int\!\frac{dp}{2\pi\sqrt{2|p|}}
\left[
e^{\frac{\pi}{2a}(|p|-p)}e^{ip\zeta}b(p)
+
e^{-\frac{\pi}{2a}(|p|-p)}e^{-ip\zeta}b^\dagger(p)
\right]\nonumber
\\&=
\phi_{\rm III}\left(\frac{i\pi}{2a},
\zeta+\frac{i\pi}{2a}\right)
=
\phi_{\rm II}(0,\zeta).
\label{eq:Ganalytic}
\end{align}
\normalsize
In this way, correlators including insertions in region II computed with
$\mathcal{T}^{\,\operatorname{I},\operatorname{II}}_{\eta_R=\chi_F=0}$ are obtained by analytically continuing the corresponding
region-III insertions in the correlators computed with
$\mathcal{T}_{0,\beta/2}$ according to Eq.\ \eqref{eq:Ganalytic}. By cyclicity of the trace, $G$ and $G^{-1}$ then act on $\mathcal{T}_{0,\beta/2}$ from the left and right, respectively, as in Eq.\ \eqref{eq:TRFmap}.
The map $\Theta_F$ is defined as in
Section~\ref{sec:right-ray-reduction} and is needed because
Eq.~\eqref{eq:SBmap} yields a minus sign for the momentum. Indeed,
under the continuation,
$\partial_{\eta_L}\phi_H=\partial_{\chi_F}\phi_H=-\Pi_{II}$.
Notice also that for the massless \(1+1\)-dimensional theory, the \(p>0\) and \(p<0\) modes correspond to right and left-moving sectors. The factor $|p|-p$ in the adjoint action of $G$ on ladder operators indicates that $G$ acts trivially on right-moving modes.

With Eq.\ \eqref{eq:TRFmap} at hand one can follow exactly the reasoning of Figure \ref{fig:timerevdiagram} to conclude that
\begin{equation}
\mathcal{T}^{\,\operatorname{I},\operatorname{II}}_{\eta_R=\chi_F=0}=|\sqrt{\rho}G^{-1}\rangle \rangle \langle \langle \sqrt{\rho} G|=\bigg[\,\prod_{p>0} |\operatorname{TFD}_p\rangle \langle \operatorname{TFD}_p|\bigg]\otimes  |\rho_-\rangle \rangle \langle \langle\mathbbm{1}|\,,
\end{equation}
where we used that the positive $p$ components of $G$ are trivial while the negative ones yield $G\equiv \prod_{p<0} e^{\frac{\beta}{2}|p|n_p}$. Here we have also introduced a modewise TFD state between the two rays $|\operatorname{TFD}_p\rangle= \sqrt{1-e^{-\beta|p|}}
 \sum_{n=0}^{\infty}
 e^{-\beta|p|n/2}
 |n\rangle_{R,p}|n\rangle_{F,-p}$ while $\rho_-=\prod_{p<0}(1-e^{-\beta |p|})e^{-\beta |p| n_p}$. The result has a striking interpretation:
the sector $p>0$, which cannot causally propagate from the \(R\) ray to the \(F\) ray, retains the same TFD-like structure it had in the \(R\)-\(L\) construction of standard QM (there is also no causal propagation from $F$ to $R$). The sector that does propagate from \(R\) into \(F\) is converted into a genuinely temporal, non-Hermitian transition operator, which however stays a projector.

As a matter of fact, we can capture the orientation of causal propagation since the factorization allows one to define a mode-resolved imagitivity \(\|\mathcal T_p-\mathcal T_p^\dagger\|\), for $\mathcal{T}_{\eta_R=\chi_F=0}=\prod_p \mathcal{T}_p$. For the \(R\)-\(F\) reduction it vanishes identically for the right-moving sector \(p>0\), while it is nonzero for the left-moving sector \(p<0\), precisely the sector that can propagate across the future horizon from \(R\) to \(F\). Thus, \(\|\mathcal T_p-\mathcal T_p^\dagger\|\) quantifies both causal structure and \emph{orientation}. 
In fact, the non-vanishing imagitivity of the \(p<0\) sector is the mode-resolved analogue of the result found in scenario b). Formally, for a regulated mode of dimension \(d_p\), one finds
$\|\mathcal T_p-\mathcal T_p^\dagger\|^2 =2\bigl(d_p\,{\rm tr}[\rho_p^2]-1\bigr)$,
where \(\rho_p\) is the corresponding thermal mode. Thus the imagitivity is controlled by the Hilbert-Schmidt distance of \(\rho_p\) from the normalized identity, $d_p\,{\rm tr}[\rho_p^2]-1 =d_p\,{\rm tr}\big[\big(\rho_p-\mathbbm 1/d_p\big)^2\big]$. For the bosonic thermal mode, retaining the first $d_p$
occupation levels, one finds
$\mathrm{tr}[\rho_p^2]=\tanh(\beta|p|/2)
\coth(d_p\beta|p|/2)$, which reduces to the usual
$\tanh(\beta|p|/2)$ for $d_p\to\infty$.
Interestingly, at fixed $d_p$, the acceleration controls
how clearly this causal relation is encoded in the
spacetime state. At very large acceleration, the Unruh
temperature is high, the mode approaches the maximally
mixed state, and the imagitivity vanishes, while in the
zero-acceleration limit the mode becomes pure and the
imagitivity is largest. Thus, the imagitivity is precisely quantifying how strongly the underlying causal connection between $R$ and $F$ is visible in the state.

The previous discussion corresponds to rays at $\eta_R=0$, $\chi_F=0$. For general rays in these regions one simply conjugates $\mathcal{T}^{\,\operatorname{I},\operatorname{II}}_{\eta_R=\chi_F=0}$ with $e^{-i \eta_R H_R}\otimes e^{+i\chi_F H_R}$, where we used that in region II the generator of \(\chi_F\)-translations is given by $-\frac{1}{2}\int d\zeta [\Pi^2+(\partial_\zeta \phi)^2]$ and thus has the same positive mode expansion as $H_R$ in region I with an overall sign, as it can be seen explicitly from the action. As a final peculiarity of the massless theory, tracing over the region-I
ray gives a thermal and Hermitian single-ray reduction in region II.\footnote{
More precisely, tracing over region I
$\rho_F=e^{-\beta H_R}/Z$. This state omits the IR zero mode, which carries the full noncommutativity part of correlators. For a massive field $[H_R,P]\neq 0$ and hence
$G e^{-\beta H_R}G^{-1}\neq e^{-\beta H_R}$, so that the reduced state is generically non-Hermitian. Instead
$\mathcal{T}^{\,\operatorname{I},\operatorname{II}}$ remains a rank-one projector.} 
\\

Finally, scenario d) can be treated in complete analogy with scenario c).
In this case region IV is obtained from region III through the analytic
continuation $a\eta_L=a\chi_P-i\pi/2$,
$a\xi=a\zeta+i\pi/2$. Accordingly, defining
$G_P=\exp[-\frac{\pi}{2a}(H_R+P)]$, one has
$G_P^{-1}b(p)G_P=
e^{-\frac{\pi}{2a}(|p|+p)}b(p)$ and therefore
$G_P^{-1}\phi_{\rm III}(0,\zeta)G_P
=\phi_{\rm III}(-i\pi/2a,\zeta+i\pi/2a)
=\phi_{\rm IV}(0,\zeta)$.
The corresponding reduced state is thus obtained from
$\mathcal{T}_{0,\beta/2}$ by the same similarity transformation as
before, namely
$\mathcal{T}^{\,\operatorname{I},\operatorname{IV}}_{\eta_R=\chi_P=0}
=(\mathbbm{1}\otimes\Theta_P)
\big[(\mathbbm{1}\otimes G_P)
\mathcal{T}_{0,\beta/2}
(\mathbbm{1}\otimes G_P^{-1})\big]$.
As in region II, the boost direction is spacelike in region IV, so that
$\partial_{\chi_P}\phi_H=-\Pi_{\operatorname{IV}}$ and the map $\Theta_P$ restores the
canonical momentum. For the massless theory this is the counterpart of
scenario c) with the two chiral sectors exchanged: $G_P$ acts trivially
on the $p<0$ modes and nontrivially on the $p>0$ modes. The mode-wise imagitivity discussion of scenario c), encoding the
orientation of causal propagation, is thus reversed, with the roles of
the two chiral sectors interchanged.\\

\textbf{Spectral and pseudo-entropic properties.}
Pseudo-entropies \cite{narayan2023notes, nunez2025timelike, milekhin2025observable,misumi2026real}, obtained by extending standard entropic functionals to operators that need not be positive or Hermitian, have recently attracted considerable interest. In particular, they play a central role in proposals for timelike entanglement in the context of the dS/CFT correspondence \cite{doi2023pseudoentropy, narayan2023sitter}. Within SQM, they provide information about whether a spacetime state represents a pure initial system undergoing unitary evolution or instead describes an open quantum history \cite{diaz2026unifying}. It is therefore natural to study the pseudo-entropy of the reduced spacetime states on two rays.

As summarized in Table~\ref{tab:two-ray-summary},
scenarios c) and d), involving rays across the future
and past horizons, are rank-one projectors with trivial
spectra $\{1,0\}$, yielding vanishing pseudo-entropies
even though genuine temporal features remain, such as
non-vanishing imagitivity.
Thus, the spectral point of view reveals a striking
distinction between reductions crossing a horizon and
those involving only the Rindler wedges.
Indeed, scenarios a) and b) retain a non-trivial thermal
spectrum, despite being fundamentally different from
the point of view of causality: the former involves
causally disconnected rays, while the latter involves
causally connected ones.
Notably, both scenarios are isospectral and
yield the same pseudo-entropies.
For this reason in what follows, we focus on scenario a).
As we shall see, the  real and imaginary parts of the von-Neumann pseudo-entropy of $\mathcal{T}_{0,\beta/2}$ encode, respectively, the entanglement entropy and the negativity of the Minkowski vacuum across the two Rindler wedges.

In order to properly define entropic quantities we consider regulated  momenta, corresponding for example of putting the theory in a box.
We can then write $\rho_R=\otimes_p \rho_p$ for $\rho_p=\sum_{n_p}q_{n_p}(p) |n_p\rangle \langle n_p|$ with $q_n(p)=e^{-\beta |p| n}/Z_p$, $\sum_n q_n(p)=1$. Similarly,  $\mathcal{T}_{0,\beta/2}=\otimes_p \mathcal{T}_p$ with 
\begin{equation}
\mathcal{T}_p=\sum_{m_p,n_p}\sqrt{q_{m_p}q_{n_p}}|m_p,n_p\rangle \langle n_p,m_p|\,.
\end{equation}
Each $\mathcal{T}_p$ has then eigenvectors in the set $|n_p,n_p\rangle$, $\frac{1}{\sqrt{2}}(|m_p,n_p\rangle\pm |n_p,m_p\rangle)$ with corresponding eigenvalues $\lambda_p \in \{q_n(p),\pm \sqrt{q_n(p) q_m(p)}\}$. As a consequence, the full operator $\mathcal{T}_{0,\beta/2}$ has eigenvalues of the form
\begin{equation}
\lambda(A,\sigma_{\textbf{p}})=\prod_{p\in A}q_{n_p}(p) \prod_{p \notin A}\sigma_p \sqrt{q_{n_p}q_{m_p}}
\end{equation}
where $A$ denotes the subset of momenta for which the two
occupation numbers coincide, while for $p\notin A$ we take
$m_p<n_p$ and $\sigma_p=\pm1$.
We see that all the eigenvalues are real, but some are negative. 
It is also useful to write the same eigenvalues in a more compact form. Let $\boldsymbol{n}=\{n_p\}_p$ denote a complete set of occupation numbers. The state $|\boldsymbol{n}\rangle=\otimes_p|n_p\rangle$ is an eigenstate of $\rho_R$ with eigenvalue
$
    w_{\boldsymbol{n}}
    =
    \prod_p q_{n_p}(p)$. 
We can enumerate these complete occupation-number configurations with a single index $\alpha \equiv \boldsymbol{n}$ and write their corresponding eigenvalues as $w_\alpha$. In this notation, the eigenvalues of $\mathcal{T}_{0,\beta/2}$ are simply
$
    w_\alpha$, $
    \pm\sqrt{w_\alpha w_\gamma}$ for
    $
    \alpha<\gamma$.
This is equivalent to the previous expression: the product over momenta gives $\sqrt{w_\alpha w_\gamma}$, while the product of the signs $\sigma_p$ gives the overall positive or negative sign. The eigenvalues $w_\alpha$ are unpaired, whereas every eigenvalue involving two different configurations appears in a pair with opposite signs.

\begin{figure}[t!]
    \centering
    \includegraphics[width=\linewidth]{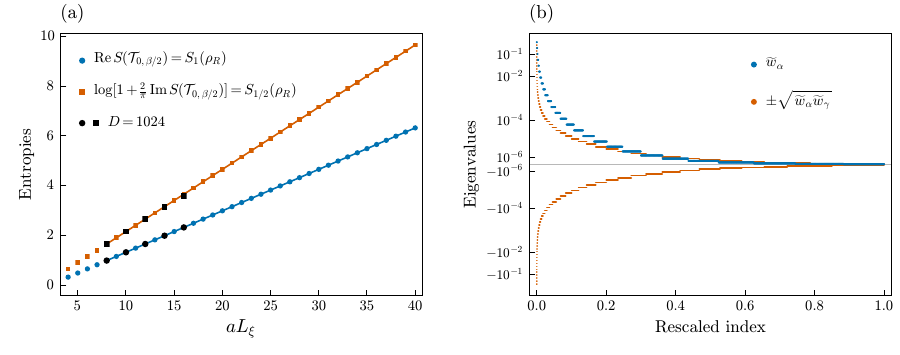}
    \caption{\textbf{Entropic and spectral properties of the reduced spacetime state
$\mathcal{T}_{0,\beta/2}$.}
In panel (a), we depict the two entropies obtained from the real and
imaginary parts of the pseudo-entropy as functions of the dimensionless
spatial length $aL_\xi=\log(L/\epsilon)$, taking values
$aL_\xi=4,5,\ldots,40$. The solid lines are linear fits for
$aL_\xi\geq 8$, yielding slopes $0.166667$ and $0.250000$, in agreement
with the exact $c=1$ CFT predictions $1/6$ and $1/4$, respectively.
The black circles and squares denote the same two entropies at
$aL_\xi=8,10,12,14,16$, computed directly from the complete set of
$D^2=2^{20}$ eigenvalues of the truncated spacetime operator.
Here $D=1024$ is the number of retained weights $w_\alpha$,
corresponding to the most probable occupation-number configurations
(see Appendix E for details).
In panel (b), we depict the $D^2$ eigenvalues of the truncated
spacetime state for $aL_\xi=16$ and $D=1024$. The blue points are
the $D$ unpaired eigenvalues $\widetilde{w}_\alpha$, while the orange
points are the $D(D-1)/2$ positive-negative pairs
$\pm\sqrt{\widetilde{w}_\alpha\widetilde{w}_\gamma}$, where
$\widetilde{w}_\alpha$ are the renormalized retained weights.
The unpaired eigenvalues and the paired magnitudes are ordered
separately from largest to smallest, and the position within each
set is independently rescaled to the interval $[0,1]$.
The vertical axis uses a symmetric logarithmic scale.}
    \label{fig:entropies}
\end{figure}

Let us now consider the pseudoentropy of $\mathcal{T}_{0,\beta/2}$. First, we separate positive and negative contributions from the eigenvalues as $\lambda_\alpha^{\pm}$. Then, 
\begin{equation}\label{eq:entropypm}
    S(\mathcal{T}_{0,\beta/2})=-\sum_\nu \lambda_\nu \log(\lambda_\nu)=-\sum_{\alpha} \lambda^+_\alpha \log(\lambda^+_\alpha)-\sum_{\alpha} (-|\lambda^-_\alpha|) \log(-|\lambda^-_\alpha|)\,.
\end{equation}
Using the principal branch of the logarithm $\log(-x)=\log(|x|)+i\pi $ for all $x>0$, we can write
\begin{equation}
    S(\mathcal{T}_{0,\beta/2})=-\sum_{\alpha} \lambda^+_\alpha \log(\lambda^+_\alpha)+\sum_{\alpha} |\lambda^-_\alpha|\log(|\lambda^-_\alpha|)-i\pi \sum_\alpha \lambda_\alpha^{-}\,.
\end{equation}
Interestingly, since $\mathcal{T}_{0,\beta/2}$ is a partial
transpose of the Minkowski vacuum density matrix, we recognize
in the real part of the previous expression the so-called odd
entanglement entropy \cite{tamaoka2019entanglement},
$S_o(\rho_{AB})\equiv\mathrm{Re}\,S(\rho_{AB}^{T_B})$.

We see that the negative eigenvalues are directly responsible for the imaginary part. Let us now compute the pseudo-entropy explicitly. 
First, we define for each fixed momentum $P_p=\sum_\alpha \lambda^+_\alpha(p)$, $N_p=-\sum_\alpha \lambda^-_\alpha(p)$. Then $||\mathcal{T}_p||_1=P_p+N_p$, while $P_p-N_p=1$. 
Consider now the sum of all negative eigenvalues of the total operator. Let $S$ denote the subset of momenta contributing negative
eigenvalues to the product in Eq.~(4.67). Since the latter
is negative if and only if $|S|$ is odd, the sum of the
absolute values of all negative eigenvalues of the total
operator is given by
\begin{equation}
\begin{split}
        W_-&=-\sum_\alpha \lambda^-_\alpha=\sum_{S/|S|\, \text{odd}}\prod_{p\in S}N_p \prod_{p \notin S} P_p=\frac{1}{2}\left[\prod_p(P_p+N_p)-\prod_p (P_p-N_p)\right]\\&=\frac{1}{2}\left(\prod_p ||\mathcal{T}_p||_1-1\right)=\frac{1}{2}\left( ||\mathcal{T}_{0,\beta/2}||_1-1\right)\,.
\end{split}
\end{equation}
On the other hand, we have seen that $\mathcal{T}_{0,\beta/2}$ is a left partial transpose of Minkowski vacuum. Since the $p\to -p$ transformation doesn't affect eigenvalues we have
\begin{equation}
    W_-=\mathcal{N}_{L,R}(|0_M\rangle)
\end{equation}
for $\mathcal{N}_{A,B}(\rho)=\frac{1}{2}(||\rho^{t_B}||_1-1)$ the entanglement negativity. Namely, the imaginary part of the pseudo entropy is $\pi$ times the entanglement negativity between regions $L,R$. 
Instead, for the real part Eq.\ \eqref{eq:entropypm} implies that eigenvalues containing terms $\sqrt{q_{m_p}(p) q_{n_p}(p)}$  don't contribute (the real contribution of each $\pm \sqrt{q_{m_p}(p) q_{n_p}(p)}$ pair cancel)  so one simply obtains
\begin{equation}\label{eq:pseudoentropymainres}
    S(\mathcal{T}_{0,\beta/2})=S(\rho_R)+i\pi \mathcal{N}_{L,R}(|0_M\rangle)\,.
\end{equation}
In summary, the real part of the von-Neumann pseudo-entropy is the left-right entanglement entropy of the Minkowski vacuum. Instead, the imaginary part is proportional to the corresponding entanglement negativity.

We see that both the entanglement entropy and negativity are
recovered as two spectral functionals of a single  spacetime state. We verify this numerically, by putting the theory in a ``box'' of length $L_\xi$ so that the momentum becomes discrete. We also put a numerical cutoff on $e^{-\beta |p|}$. Under this setting, in Figure \ref{fig:entropies} we depict the two entropies
obtained from the real and imaginary parts of the
pseudo-entropy of $\mathcal T_{0,\beta/2}$ as functions
of $L_\xi$.  The scaling matches the standard CFT continuum results $S_1(\rho_R)=\frac{1}{6}\log(L/\epsilon)+\text{constant}$, $S_{1/2}(\rho_R)=\frac{1}{4}\log(L/\epsilon)+\text{constant}$ corresponding to a central charge $c=1$ \cite{calabrese2004entanglement}. Here the Rényi-$1/2$ entropy of the reduced state is  equal to the logarithmic entanglement negativity $S_{1/2}(\rho_R)=\log[||\,|0_M\rangle \langle 0_M|^{T_L}||_1]$ and related to the imaginary part of the pseudo-entropy by  $S_{1/2}(\rho_R)=\log\big[1+\frac{2}\pi \text{Im}[S(\mathcal{T}_{0,\beta/2})]\big]$. In the figure we also depict the spectrum of $\mathcal{T}_{0,\beta/2}$ under proper truncations. For further details on our numerical methods see  Appendix \ref{app:numerical-spectrum}.

\subsubsection{Many-rays and the Rindler wedge spacetime state}
\label{sec:rindler-multiray}

\begin{figure}[t!]
    \centering
\includegraphics[width=\linewidth]{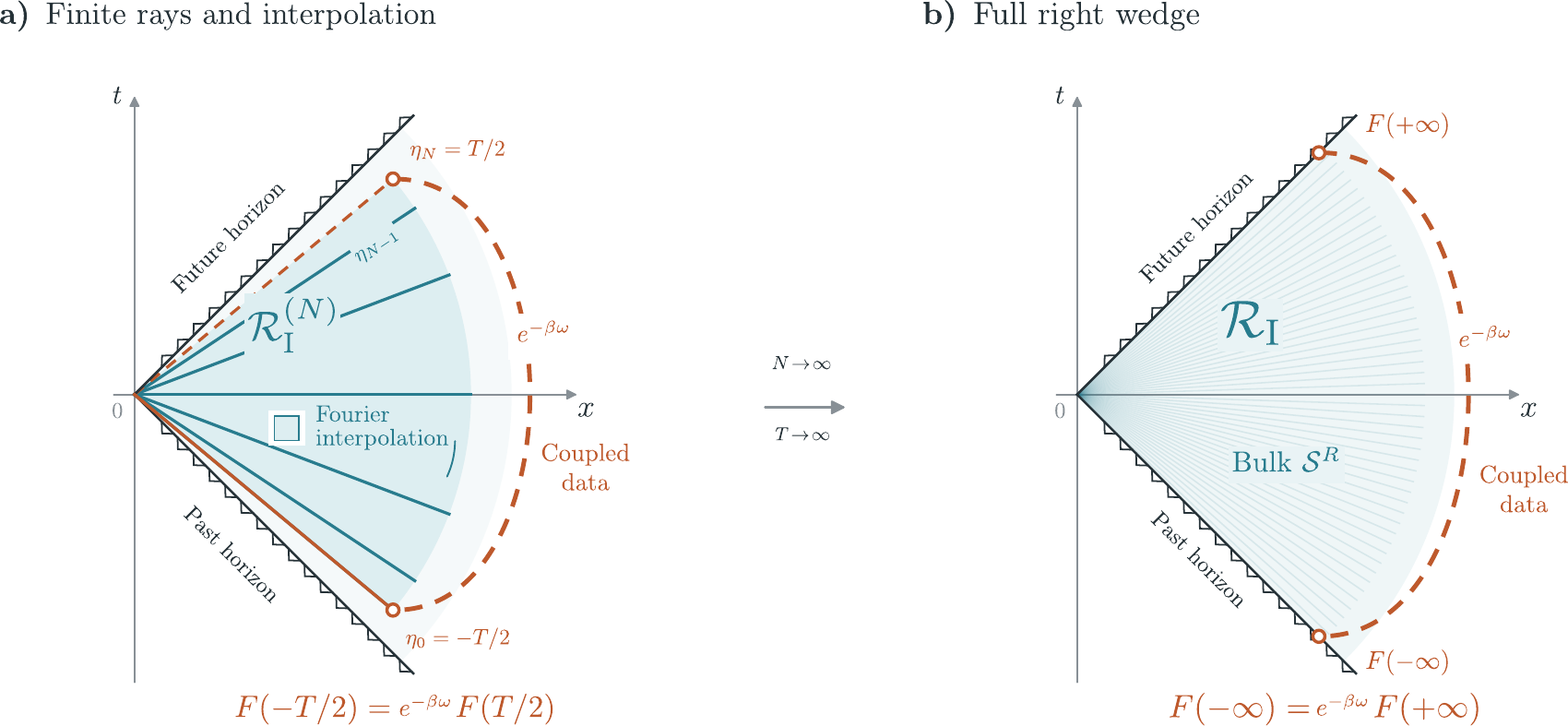}
\caption{
Reduction of the global spacetime state to the right Rindler wedge.
Panel a) shows the finite-$N$ construction, where the
correlators on a discrete set of Rindler rays determine
a reduced spacetime state $\mathcal R_{\rm I}^{(N)}$.
Fourier interpolation fills the region between rays,
while a coupling between the temporal boundaries,
inherited from the global state, encodes thermality.
Panel b) illustrates the continuum limit $N\to\infty$,
followed by the formal $T\to\infty$ limit.
The full right-wedge spacetime state retains the bulk
Rindler quantum action while encoding thermality
through horizon coupling.
}
    \label{fig:rindler-multiray}
\end{figure}

We have seen that the reduction of $\mathcal R_B$ to one ray in region I gives the thermal state $\rho_R=e^{-\beta H_R}/Z_R$, while two rays recover the corresponding temporal correlations. We now consider an arbitrary number of rays to reconstruct the spacetime state in the complete wedge. As we shall see, the bulk quantum action remains the same as before, but the reduction of the global state induces a coupled boundary  data needed to specify its correlators, thus overcoming the horizon obstruction (see Figure \ref{fig:rindler-multiray}).

For later comparison 
we first recall that the Rindler quantum action can
be written directly in terms of the ladder operators
localized at each $\eta$. In fact, given
\[
b(\eta,p)=\int d\xi\,e^{-ip\xi}
\left[\sqrt{\frac{\omega}{2}}\phi(\eta,\xi)
+\frac{i}{\sqrt{2\omega}}\Pi(\eta,\xi)\right],
\]
which is the Lorentzian counterpart of the Fourier transform of Eq.\ \eqref{eq:binv}, 
the action $\mathcal S^R$ takes the bulk form
\begin{equation}\label{eq:SRbulk}
\mathcal S^R
=\int d\eta\int\frac{dp}{2\pi}\,
b^\dagger(\eta,p)(i\partial_\eta-\omega)b(\eta,p),
\end{equation}
up to normal ordering and temporal boundary terms, and with $\omega\equiv |p|$.

Consider now $N$ equally spaced rays $\eta_j=j\epsilon$ within region I, with $j=0,\ldots,N-1$ and $T=N\epsilon$. As in Section~\ref{sec:introspacetimeqm}, the corresponding Hilbert space is $h^{\otimes N}$. Since the correlators of $\mathcal R_B$ restricted to these rays are those of the Minkowski vacuum, their reduced spacetime state is the $N$-time state of the Rindler theory, prepared in $\rho_R$, namely 
\begin{equation}\label{eq:ri-N-state}
 \mathcal R_{\rm I}^{(N)}=\frac{1}{Z_R}
 \big(e^{-(\beta-iT) H_R}\otimes\mathbbm{1}^{\otimes N-1}\big)
 e^{i\mathcal{S}}
 \equiv\frac{1}{Z_R}e^{i\mathcal S_\beta}\,,
\end{equation}
where $\mathcal S$ is the $N$-time quantum action of Section~\ref{sec:introspacetimeqm}, with $H=H_R$, and $\mathcal S_\beta$ is introduced through the logarithm of the first expression. 
Here the superscript $N$ distinguishes this finite-ray
reduction from the complete $\mathcal R_{\rm I}$.
The factor $e^{iTH_R}$ compensates the evolution
along the link closing the temporal cycle, as in
Eq.~\eqref{eq:spacetimestN}.
In particular, for $N=2$ we recover the two-time
spacetime state of Eq.~\eqref{eq:T0t},
$
\mathcal R_{\rm I}^{(2)}
=(\rho_R\otimes\mathbbm{1})
(U^\dagger\otimes U)\operatorname{SWAP}_{01}\,,
$ at $t=\epsilon$, 
while for $N=3$ we have
\begin{equation}
\mathcal R_{\rm I}^{(3)}=\frac{1}{Z_R}
\big(e^{-\beta H_R}\otimes
\mathbbm{1}\otimes\mathbbm{1}\big)
\big[(U^\dagger)^2\otimes U\otimes U\big]
\operatorname{SWAP}_{01}\operatorname{SWAP}_{12}\,,
\end{equation}
with $U\equiv U(\epsilon)=e^{-i\epsilon H_R}$.
We recall that these operators reproduce the correlators
of $\mathcal R_B$ restricted to the corresponding rays,
and hence describe their reduced spacetime states.

We now show how the initial thermal condition can be incorporated directly in $\mathcal S_\beta$. We emphasize that $T$ is an arbitrary Lorentzian time interval, to be discussed later and which should not be confused with the inverse Unruh temperature $\beta=2\pi/a$.
To determine $\mathcal S_\beta$ we use the Rindler ladder
operators $b_j(p)$ associated with the individual rays,
satisfying
$[b_j(p),b_l^\dagger(p')]=\delta_{jl}2\pi\delta(p-p')$.
Recall that $H_R=\int\frac{dp}{2\pi}|p|b^\dagger(p)b(p)$.
Since the theory is free, the calculation factorizes in
momentum. We therefore work at fixed $p$, write
$\omega=|p|$, and omit the momentum argument for simplicity.

To find $\mathcal{S}_\beta$ let us first recall a useful property of number-preserving
Gaussian operators. Given an $N\times N$ matrix $X$, we define
\begin{equation}
\Gamma(X)=\exp\left[\sum_{j,l}b_j^\dagger
 (\log X)_{jl}b_l\right].
\end{equation}
These operators satisfy
$\Gamma(X)\Gamma(Y)=\Gamma(XY)$.
Thus, products of quadratic exponentials can be evaluated
through ordinary matrix multiplication in the corresponding
single-particle space.
To apply this property, consider the cyclic shift matrix
$C$, with $C_{j+1,j}=1$ for $j=0,\ldots,N-2$ and
$C_{0,N-1}=1$. This is the single-particle representation
of the geometrical translations $e^{i\epsilon\mathcal P}$
introduced in Section~\ref{sec:introspacetimeqm}.
The Rindler Hamiltonian contributes a factor
$e^{-i\omega\epsilon}$ at each step, while the initial
condition in Eq.~\eqref{eq:ri-N-state} contributes
$e^{-(\beta-iT)\omega}$ on the first ray.
We can then write
$e^{i\mathcal S_\beta}=\Gamma(B)$, where
\begin{equation}
 B=\operatorname{diag}
 (e^{-(\beta-iT)\omega},1,\ldots,1)
 e^{-i\omega\epsilon}C=\begin{pmatrix}
0&0&\cdots&0&e^{-\beta\omega+i\omega(T-\epsilon)}\\
e^{-i\omega\epsilon}&0&\cdots&0&0\\
0&e^{-i\omega\epsilon}&\ddots&\vdots&\vdots\\
\vdots&\ddots&\ddots&0&0\\
0&\cdots&0&e^{-i\omega\epsilon}&0
\end{pmatrix}\,.
\end{equation}
Notice that this is just a weighted cyclic shift with entries $B_{j+1,j}=e^{-i\omega\epsilon}$
and $B_{0,N-1}=e^{-\beta\omega+i\omega(T-\epsilon)}$.
We see that thermal preparation only modifies the closing
link, while the evolution between consecutive rays remains
unchanged.

The diagonalization of $B$ is now straightforward.
Introducing
$V_{jj}=e^{-i\omega\eta_j}$ and
$E_\beta=\operatorname{diag}(e^{-\beta\omega},1,\ldots,1)$,
we may equivalently write $B=VE_\beta C V^{-1}$.
On the other hand, defining
$M_{jj}=e^{\beta\omega j/N}$, direct matrix multiplication
gives
\begin{equation}
 E_\beta C=e^{-\beta\omega/N}MCM^{-1},
 \qquad
 B=e^{-\beta\omega/N}(VM)C(VM)^{-1}.
\end{equation}
Thus $B$ is similar to the ordinary cyclic shift, up to
an overall factor. Since $C$ is diagonalized by a discrete
Fourier transform, with eigenvalues
$e^{i\epsilon\omega_k}$ for $\omega_k=2\pi k/T$,
we immediately obtain the eigenvalues of $B$,
$e^{-\beta\omega/N+i\epsilon\omega_k}$,
where $k$ takes $N$ distinct Fourier values.
The corresponding normal modes follow from the same
Fourier transform, modified by the diagonal matrix $VM$.
Explicitly, we obtain
\begin{equation}\label{eq:ri-N-normal-modes}
\begin{split}
 c_k(p)&=\frac{1}{\sqrt N}\sum_j
 e^{[i(\omega_k+\omega)-\beta\omega/T]\eta_j}b_j(p)\,,\\
 \bar c_k^\dagger(p)&=\frac{1}{\sqrt N}\sum_j
 e^{[-i(\omega_k+\omega)+\beta\omega/T]\eta_j}
 b_j^\dagger(p)\,.
\end{split}
\end{equation}
These operators satisfy
$[c_k(p),\bar c_l^\dagger(p')]=
\delta_{kl}2\pi\delta(p-p')$.
Notice that the transformation is not unitary when
$\beta\neq0$, so the barred modes are the biorthogonal
partners of $c_k$, rather than their Hermitian conjugates.
Finally, taking the logarithm of the eigenvalues of $B$
and restoring the momentum integral gives
\begin{equation}\label{eq:ri-N-normal-action}
 \mathcal S_\beta=\int\frac{dp}{2\pi}\sum_k
\left(\epsilon\omega_k+\frac{i\beta\omega}{N}\right)
 \bar c_k^\dagger(p)c_k(p)\,.
\end{equation}
We have thus obtained an explicit normal form for the
quantum action incorporating the thermal initial condition. In summary,
\begin{equation}
 \mathcal R_{\rm I}^{(N)}=\frac{1}{Z_R}\exp\left[i\int\frac{dp}{2\pi}\sum_k
\left(\epsilon\omega_k+\frac{i\beta\omega}{N}\right)
 \bar c_k^\dagger(p)c_k(p)\right]\,.
\end{equation}

Before taking any continuum limit, let us verify that
$\mathcal R_{\rm I}^{(N)}$ reproduces the expected
correlators. On the one hand we have, 
$\langle b_j(p)b_l^\dagger(p')\rangle
=2\pi\delta(p-p')[(\mathbbm{1}-B)^{-1}]_{jl}$,
where the expectation value is taken with respect to
$\mathcal R_{\rm I}^{(N)}$, and we just used a standard gaussian trace identity.
On the other hand, since $B^N=e^{-\beta\omega}\mathbbm{1}$, we can write
$
(\mathbbm{1}-B)^{-1}
=\frac{\mathbbm{1}+B+\cdots+B^{N-1}}{1-e^{-\beta\omega}}$. 
Thus, for $j>l$, we obtain
\begin{equation}\label{eq:ri-N-correlators}
\langle b_j(p)b_l^\dagger(p')\rangle_N
=\frac{2\pi\delta(p-p')}
{1-e^{-\beta\omega}}\,
e^{-i\omega(\eta_j-\eta_l)}\,.
\end{equation}
This is precisely the correlator
${\rm tr}\big[\rho_R b_H(\eta_j,p)b_H^\dagger(\eta_l,p')\big]$, with initial thermal conditions but unitary Rindler evolution.
The opposite temporal ordering is recovered similarly,
with an additional factor $e^{-\beta\omega}$ arising
from the closing link. In particular, at equal times
we find
precisely the thermal occupation number
of the Unruh effect.  These results hold exactly
for every $N$ and, while we obtained it here from properties $B$,  can be connected to a Matsubara like expansion by expanding the modes in terms of their Fourier counterparts of Eq.\ \eqref{eq:ri-N-normal-modes}. This alternative derivation yields a discrete counterpart of Eqs.\ \eqref{eq:vacuumexp} (see also Appendix \ref{app:regularization}).

The normal form also allows us to introduce a continuous representation of the action \emph{without taking a limit}. Consider the finite Fourier interpolations
\begin{equation}\label{eq:ri-interpolation}
\begin{split}
 b_\beta(\eta,p)&=\frac{e^{(-i\omega+\beta\omega/T)\eta}}{\sqrt T}
 \sum_k e^{-i\omega_k\eta}c_k(p)\,,\\
 \bar b_\beta^\dagger(\eta,p)&=\frac{e^{(i\omega-\beta\omega/T)\eta}}{\sqrt T}
 \sum_k e^{i\omega_k\eta}\bar c_k^\dagger(p)\,.
\end{split}
\end{equation}
Their dependence on $N$ is left implicit. At each original ray they reduce to $b_\beta(\eta_j,p)=b_j(p)/\sqrt\epsilon$ and $\bar b_\beta^\dagger(\eta_j,p)=b_j^\dagger(p)/\sqrt\epsilon$. Using Fourier orthogonality, Eq.~\eqref{eq:ri-N-normal-action} becomes
\begin{equation}\label{eq:ri-interpolated-action}
 \mathcal S_\beta=\epsilon\int_0^T d\eta\int\frac{dp}{2\pi}\,
 \bar b_\beta^\dagger(\eta,p)
 (i\partial_\eta-\omega)b_\beta(\eta,p)\,.
\end{equation}
This identity holds exactly at finite $N$: the integral
is the exact Fourier quadrature of the discrete normal
form. Notice that the bulk differential expression
$i\partial_\eta-\omega$ is precisely that of
$\mathcal S^R$ in Eq.~\eqref{eq:SRbulk}.
The difference lies only in the Fourier interpolation at finite $N$. In fact,
while $b_\beta$ and $\bar b_\beta^\dagger$ are
Hermitian adjoints at the original rays, they
are biorthogonal partners away from them.
Importantly, the thermal information is encoded
in the resulting boundary conditions. Indeed,
the Fourier sums in Eq.~\eqref{eq:ri-interpolation}
are periodic, implying
\begin{equation}\label{eq:ri-induced-boundary}
 b_\beta(0,p)=e^{i\omega T-\beta\omega}b_\beta(T,p)\,,\qquad
 \bar b_\beta^\dagger(T,p)=e^{i\omega T-\beta\omega}\bar b_\beta^\dagger(0,p)\,.
\end{equation}
These considerations show that the essential mechanism
we describe in continuum time below is already present at finite $N$.

Let us now take the continuum limit at fixed $T$.
An important comment concerns the operator
$L_p=i\partial_\eta-\omega$. In this limit,
it acts on functions $f$ satisfying
$f(0)=e^{i\omega T-\beta\omega}f(T)$.
Its adjoint has the same differential expression
but the conjugate boundary condition
$g(T)=e^{-i\omega T-\beta\omega}g(0)$. 
The origin of these boundary conditions can be understood
directly from the discrete quantum action. Indeed, for a
single-particle wavefunction $f\in\mathbb C^N$, defining
$b^\dagger(f)=\sum_j f_j b_j^\dagger$ at fixed $p$, we have
$[\mathcal S_\beta,b^\dagger(f)]
=b^\dagger((-i\log B)f)$.
Thus, the action on the single-particle sector is governed
by $-i\log B$, whose continuum limit, after rescaling by
$1/\epsilon$, gives $L_p$ with the domain already encoded
in the boundary conditions of the interpolants
in Eq.~\eqref{eq:ri-induced-boundary}. 
One can easily derive the corresponding Green function 
\begin{equation}\label{eq:ri-green}
 \mathcal G_p(\eta,\eta')
 =iL_p^{-1}(\eta,\eta')
 =e^{-i\omega(\eta-\eta')}
 \left[\Theta(\eta-\eta')+
 \frac{1}{e^{\beta\omega}-1}\right]\,.
\end{equation}
In fact one can verify that $L_p\mathcal G_p=i\delta(\eta-\eta')$,
while
$\mathcal G_p(0,\eta')=
e^{i\omega T-\beta\omega}\mathcal G_p(T,\eta')$.
The same expression is obtained directly as the
continuum limit of Eq.~\eqref{eq:ri-N-correlators}.
Importantly, the thermal factor is fixed precisely by the boundary condition.

We may also recover the Green function result in the formal
continuous SQM construction of
Section~\ref{sec:quantization}, where the parameter
$\tau$ plays the role of the temporal spacing.
In fact, the continuum limit of the interpolations
in Eq.~\eqref{eq:ri-interpolation} gives a complete
biorthogonal expansion. The corresponding right
and left eigenfunctions of $L_p$ and $L_p^\dagger$
are
\begin{equation*}
 f_k(\eta)=\frac{1}{\sqrt T}
 e^{[-i(\omega+\omega_k)+\beta\omega/T]\eta}\,, \qquad
 g_k(\eta)=\frac{1}{\sqrt T}
 e^{[-i(\omega+\omega_k)-\beta\omega/T]\eta},
\end{equation*}
where now $k\in\mathbb Z$. They satisfy
$L_pf_k=(\omega_k+i\beta\omega/T)f_k$,
$L_p^\dagger g_k=(\omega_k-i\beta\omega/T)g_k$,
and $\int_0^T d\eta\,g_k^*(\eta)f_l(\eta)
=\delta_{kl}$. 
Thus, considering $k\in \mathbb Z$ in \eqref{eq:ri-interpolation} and,
following Section~\ref{sec:quantization},
we remove the overall factor $\epsilon$ in
Eq.~\eqref{eq:ri-interpolated-action} and replace
it with $\tau$, obtaining
\begin{equation}\label{eq:ri-continuum-action}
\begin{split}
 \mathcal S_{\beta,\tau}
 =\tau\int\frac{dp}{2\pi}
 \sum_{k\in\mathbb Z}
 \left(\omega_k+\frac{i\beta\omega}{T}\right)
 \bar c_k^\dagger(p)c_k(p)
 =\tau\int_0^T d\eta
 \int\frac{dp}{2\pi}\,
  b_\beta^\dagger(\eta,p)
 (i\partial_\eta-\omega)b_\beta(\eta,p).
\end{split}
\end{equation}
We see that the corresponding spacetime state retains the same
Gaussian normal form and biorthogonal modes
obtained at finite $N$. As usual, the continuous
construction is understood with the appropriate
regularization and the small-$\tau$ limit in its
correlators. In particular, it reproduces
Eq.~\eqref{eq:ri-green} through
\begin{equation}
\lim_{\tau\to0}\tau
\langle b_\beta(\eta,p)
 b_\beta^\dagger(\eta',p')\rangle_\tau
=2\pi\delta(p-p')\mathcal G_p(\eta,\eta')\,.
\end{equation}

 So far the rays cover only
$0\leq\eta<T$, rather than the complete region I.
However, since $\rho_R$ is stationary,
$[\rho_R,H_R]=0$, the construction is unchanged
if we start from an arbitrary ray
$\eta_j=\eta_0+j\epsilon$. We may therefore choose
the symmetric interval $[-T/2,T/2]$ and write
\begin{equation}\label{eq:ri-finite-state}
\mathcal R_{\rm I}^{(T)}
=\frac{1}{Z_{\tau,T}}
\exp\left[
i\tau\int_{-T/2}^{T/2}d\eta
\int\frac{dp}{2\pi}\,
 b_\beta^\dagger(\eta,p)
(i\partial_\eta-|p|)
b_\beta(\eta,p)
\right]\,,
\end{equation}
with the corresponding shifted endpoint conditions.
The complete wedge is then recovered by taking
$T\to\infty$.
At first sight, this limit introduces a subtlety.
The frequencies $\omega_k=2\pi k/T$ become continuous,
while the imaginary part $i\beta\omega/T$ of the
eigenvalues of $L_p$ vanishes. It might therefore
seem that the thermal information is lost.
However, recall that the domain of $L_p$ also
contains this information. Indeed, writing
$f(\eta)=e^{-i\omega\eta}F(\eta)$, we have
$L_pf=i e^{-i\omega\eta}\partial_\eta F$,
and the boundary condition becomes simply
$F(-T/2)=e^{-\beta\omega}F(T/2)$.
This suggests that, in the full-line limit, we may
 retain the asymptotic condition
\begin{equation}
 F(-\infty)=e^{-\beta\omega}F(+\infty),
\end{equation}
for functions with well-defined asymptotic amplitudes.
With this prescription, 
\begin{equation}\label{eq:ri-full-state}
\mathcal R_{\rm I}
\sim \frac{1}{Z_{\tau,\infty}}
\exp\left[
i\tau\int_{-\infty}^{\infty}d\eta
\int\frac{dp}{2\pi}\,
 b_\beta^\dagger(\eta,p)
(i\partial_\eta-|p|)
b_\beta(\eta,p)
\right]\,.
\end{equation}
This expression, together with the
asymptotic condition specifying the inverse of $L_p$, yield the correct Green function in all region I, in the sense of Eq.\ \eqref{eq:ri-green}. 
In fact, consider the Green
function of $L_p$. Away from $\eta=\eta'$,
it must be proportional to
$e^{-i\omega(\eta-\eta')}$, with coefficients
$A+1$ and $A$ for $\eta>\eta'$ and
$\eta<\eta'$, respectively (as required by the delta). The asymptotic
condition then gives $A=e^{-\beta\omega}(A+1)$. Thus 
 the thermal information survives
the infinite-time limit through the domain of
the differential operator, exactly as in the finite $T$ case.

In summary, starting from the global spacetime state
$\mathcal R_B$, we have shown that its correlators on
arbitrary rays in region I determine the reduced spacetime
states $\mathcal R_{\rm I}^{(N)}$ for any $N$.
Taking the continuum limit then yields
spacetime states on arbitrary finite Rindler-time intervals,
while the limit $T\to\infty$ can be formally understood
through a coupled asymptotic boundary condition, relating
data associated with the past and future Rindler horizons.
In this sense, while the Euclidean construction identifies
times through periodicity, the Lorentzian construction
relates asymptotic data associated with these two horizons
through a Boltzmann factor.
As a result, the full right-wedge spacetime state has a
QA with precisely the bulk form of $\mathcal S^R$,
but with the coupled boundary information needed
to overcome the horizon obstruction, as depicted in Figure \ref{fig:rindler-multiray}.

Let us add some comments on the pseudo-entropies of these spacetime states. On the one hand, one can easily find expressions that generalize Eq.\ \eqref{eq:pseudoentropymainres}, corresponding to arbitrary values of $N$. For example, at $N=3$ the second R\'enyi pseudo-entropy reads $
S_2(\mathcal R_{\rm I}^{(3)})
=-\log {\rm Tr}\big[(\mathcal R_{\rm I}^{(3)})^2\big]
=-\log {\rm tr}(\rho_R^2)
=S_2(\rho_R)$. 
On the other hand, as already noticed in \cite{diaz2026unifying}, when a spacetime state is defined on complete Cauchy surfaces, such that it is fully determined by the initial state and unitary evolution, its eigenvalues are independent of the history length $T$. This is a direct consequence of basic properties of the cyclic time translation operator.
This means that, by studying pseudo-entropies in subregions of the wedge that include full rays, we may only find interesting scalings with respect to spatial lengths (as in Figure \ref{fig:entropies}), but no scaling with temporal separations.

\subsection{Spacetime state along an accelerated worldline}\label{sec:worldline}

The entropic considerations on the last part of the previous subsection motivates us to consider further reductions of spacetime states, now not encompassing complete Cauchy surfaces. 
The physics of Rindler observers suggest a particularly interesting example: the spacetime state of the worldline of an accelerated observer.

For an observer following the trajectory
$\xi=\xi_0$, we introduce a real spatial profile $f$,
normalized as $\int d\xi\,f(\xi)^2=1$, and define
\begin{equation}\label{eq:trajectory-mode}
 Q_j=\int d\xi\,f(\xi-\xi_0)\phi(\eta_j,\xi),
 \qquad
 P_j=\int d\xi\,f(\xi-\xi_0)\Pi(\eta_j,\xi).
\end{equation}
These operators satisfy $[Q_j,P_k]=i\delta_{jk}$. We emphasize that the smearing acts only on the spatial
coordinates, preserving the independent canonical algebras
associated with different time labels. 
The profile specifies a finite spatial resolution
around the trajectory. Completing $f$ to an
orthonormal basis, the corresponding spacetime state
is obtained by tracing out the remaining spatial
degrees of freedom on every ray, namely 
$\mathcal R_f^{(N)}
 \equiv\operatorname{Tr}_{E_0\cdots E_{N-1}}
 \mathcal R_{\rm I}^{(N)}$. This is more than a formal equation as we will use the form of $ \mathcal R_{\rm I}^{(N)}$ to write a close expression for  $\mathcal R_f^{(N)}$.

Consider first  an in-out reduction, with two
rays at $\eta_0=-\Delta\eta/2$ and
$\eta_1=\Delta\eta/2$. 
Since $\mathcal R_{\rm I}^{(2)}$ is Gaussian,
its spatial reduction is completely determined
by the covariance matrix
\begin{equation}\label{eq:trajectory-covariance-def}
 (V_f^{(2)})_{ab}
 =\frac12\operatorname{Tr}\left[
 \mathcal R_f^{(2)}\{Z_a,Z_b\}\right],
 \qquad Z=(Q_0,Q_1,P_0,P_1)^T.
\end{equation}
Importantly, this covariance follows directly from
the matrix $B$ obtained in the previous subsection and the corresponding Green function 
 $\mathcal G_p=(\mathbbm{1}-B)^{-1}$.
In fact, 
\begin{equation}\label{eq:trajectory-covariance}
 V_f^{(2)}
 =\frac12\int\frac{dp}{2\pi}
 |\widehat f(p)|^2
 \begin{pmatrix}
 \omega^{-1}(\mathcal G_p+\mathcal G_p^T-\mathbbm{1})
 &i(\mathcal G_p-\mathcal G_p^T)\\
 -i(\mathcal G_p-\mathcal G_p^T)
 &\omega(\mathcal G_p+\mathcal G_p^T-\mathbbm{1})
 \end{pmatrix},
\end{equation}
where $\omega=|p|$ and
$\widehat f(p)=\int d\xi\,e^{-ip\xi}f(\xi)$. 
This expression is easily obtained by using the smeared
definitions of $Z_a$, Fourier transforming the fields in
the spatial variable, and then using that
$\mathcal R_{\rm I}^{(N)}$ factorizes in momentum. The dependence on the Green function
$\mathcal G_p$ then appears naturally by expanding
the Fourier-transformed fields in terms of ladder
operators.

The extension to several rays across the trajectory
is immediate. We retain $N$ equally spaced rays
within the same interval,
\begin{equation}\label{eq:trajectory-times}
 \eta_j=-\frac{\Delta\eta}{2}+j\epsilon,
 \qquad
 \epsilon=\frac{\Delta\eta}{N-1},
 \qquad j=0,\ldots,N-1.
\end{equation}
The corresponding matrix $B$ is precisely the
$N\times N$ matrix derived in the previous
subsection, with $T=N\epsilon$.
As such, Eq.~\eqref{eq:trajectory-covariance}
holds unchanged for $V_f^{(N)}$, with
$\mathcal G_p=(\mathbbm{1}-B)^{-1}$ now an
$N\times N$ matrix and the canonical variables
ordered as
$Z=(Q_0,\ldots,Q_{N-1},
P_0,\ldots,P_{N-1})^T$.

The previous considerations fully specify $\mathcal R_f^{(N)}$ for a given choice of the smearing.
In fact, since the first moments vanish, we can write the reduced spacetime
state directly in terms of the smeared fields and momenta as\begin{equation}\label{eq:trajectory-state-from-covariance}
 \mathcal R_f^{(N)}
 =\frac{\exp[-\tfrac12 Z^T K_f^{(N)} Z]}
        {\operatorname{Tr}\exp[-\tfrac12 Z^T K_f^{(N)} Z]},
 \qquad
 K_f^{(N)}
 =2i\Omega\,\operatorname{arccoth}\!\left(2V_f^{(N)}i\Omega\right),
\end{equation}
where $Z=(Q_0,\ldots,Q_{N-1},P_0,\ldots,P_{N-1})^T$ and
$\Omega=\left(\begin{smallmatrix}
0&\mathbbm{1}_N\\-\mathbbm{1}_N&0
\end{smallmatrix}\right)$, so that $[Z_a,Z_b]=i\Omega_{ab}$.

In what follows, we will focus on Gaussian packets, to model localization along the trajectory. We thus take $f(\xi)=(\pi\sigma^2)^{-1/4}\exp[-\xi^2/(2\sigma^2)]$, corresponding, for small $\sigma$, 
to the observer with proper acceleration $a$.
We will now study the properties of $\mathcal R_f^{(N)}$ through numerical entropic considerations. 
Having determined the covariance matrix, this is a straightforward task, in fact, we can
directly evaluate the pseudo-Renyi entropies of the
localized spacetime state. In particular, for the
second pseudo-Renyi entropy we obtain
\begin{equation}\label{eq:trajectory-S2}
 S_2(\mathcal R_f^{(N)})
 =-\operatorname{Log}\operatorname{Tr}
 [(\mathcal R_f^{(N)})^2]
 =\frac12\operatorname{Log}\left[\det(2V_f^{(N)})\right]\,,
\end{equation}
where the last equality is understood modulo $i\pi$.
Its real part is therefore simply
$\operatorname{Re}[S_2(\mathcal R_f^{(N)})]
=N\log 2+\frac12\log|\det V_f^{(N)}|$,
independently of the choice of branch.
In what follows, we focus on this branch-independent quantity,
which, as we shall see, already exhibits a nontrivial scaling
with the duration of the trajectory.

\subsubsection{Emergent temporal area law}

Having formally defined the reductions of $\mathcal{R}_B$ along points in a worldline we now study the associated entropic properties in two different scenarios. \\

\begin{figure*}[t!]
  \centering
  \includegraphics[width=\linewidth]{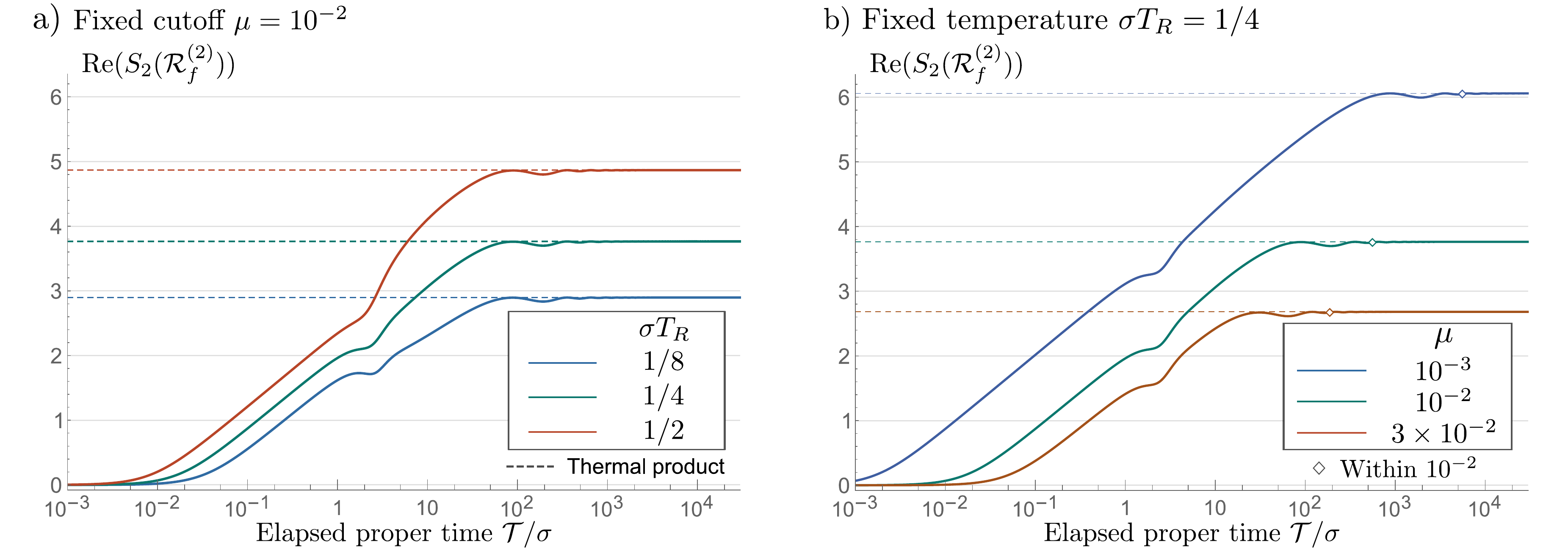}
  \caption{\textbf{Entropy of the in-out reduction as a function of proper time.}
  Solid curves give $\operatorname{Re}S_2(\mathcal R_f^{(2)})$ 
  against elapsed proper time $t=\mathcal T/\sigma$ on a logarithmic
  scale. Each dashed line gives $2S_2(\rho_{R,f})$ for the same
  packet, temperature and cutoff as its curve.
  (a)~Temperatures $\sigma T_R=1/8,1/4,1/2$ at
  $\mu=\sigma p_{\rm IR}=10^{-2}$.
  (b)~Cutoffs $\mu=10^{-3},10^{-2},3\times10^{-2}$ at
  $\sigma T_R=1/4$. Open diamonds mark the point from which the distance between entropies are within
  $0.01$ tolerance.}
  \label{fig:worldline-numeric-inout}
\end{figure*}

\textbf{In-out spacetime state.}
We first consider the in-out reduction mentioned above, with two rays
at $\eta_0=-\Delta\eta/2$ and $\eta_1=\Delta\eta/2$. The elapsed
\emph{proper time} along the trajectory $\xi=\xi_0$ is
$\mathcal T=e^{a\xi_0}\Delta\eta$. We take $\xi_0=0$, so that
$\mathcal T=\Delta\eta$. This spacetime state retains only the
smeared mode at the initial and final points of the observer's
worldline.

The Fourier transform of $f$ is itself a Gaussian with nonzero
weight at $p=0$, where the field variance is infrared divergent.
We therefore introduce a momentum cutoff $|p|\geq p_{\rm IR}$ and
work with the dimensionless variables $\mu=\sigma p_{\rm IR}$,
$\sigma T_R$, and $t=\mathcal T/\sigma$, where $T_R=a/(2\pi)$
is the Unruh temperature. For numerical integration we also fix an ultraviolet cutoff $U$ so that the integrals are performed within $\mu< \sigma |p|< U$ (with $\hat{f}(p)$ properly renormalized).

As shown in Figure~\ref{fig:worldline-numeric-inout}, once we retain
only one spatial mode on each ray, the pseudo-entropy acquires a
nontrivial dependence on the elapsed time. At long times, however,
it approaches $2S_2(\rho_{R,f})$, witnessing factorization. This behavior can be understood
directly from the covariance matrix. At fixed $p_{\rm IR}>0$, the
correlations between the two rays are Fourier transforms of
integrable momentum profiles and hence vanish as
$\mathcal T\to\infty$. Since the spacetime state is Gaussian and
both one-ray marginals are equal, it follows that
\begin{equation}\label{eq:trajectorytosep}
    \mathcal R_f^{(2)}
    \xrightarrow{\mathcal T\to\infty}
    \rho_{R,f}\otimes\rho_{R,f}\,,
\end{equation}
where $\rho_{R,f}$ is the thermal Rindler state $\rho_R$ reduced to
the single mode selected by $f$, obtained by tracing out all
orthogonal modes on the same ray. Notice that this also implies a vanishing imaginary part of the entropy in the large $\mathcal{T}$ limit, as well as vanishing mutual information from any reasonable definition of the latter. In summary, retaining only an initial and final event along the worldline, and considering the in-out limit, all the temporal features of the spacetime state are erased and a standard product state is obtained instead.

Let us comment that there is an infrared subtlety specific to the massless scalar in
$1+1$ dimensions. The field $\phi$ has a logarithmic two-point
function which does not decay with distance, and the factorization of Eq.\ \eqref{eq:trajectorytosep} doesn't hold in the strict operator sense. In order to observe factorization for our
Gaussian packet, the cutoff must therefore be kept finite in
Eq.~\eqref{eq:trajectorytosep}. This is reflected in
Figure~\ref{fig:worldline-numeric-inout}(b), where smaller cutoffs
require longer times to reach the same tolerance. The factorization
also holds without an infrared cutoff for smooth packets with
$\widehat f(0)=0$, which are insensitive to the zero mode.
For a massive free scalar, the corresponding smeared correlations
decay at large separations without this infrared restriction.

Finally, this loss of temporal correlations can also occur for an
inertial observer. In Minkowski coordinates the two endpoints are
$(t,x)_\pm=\frac{1}{a}\left(\pm\sinh(a\mathcal T/2),\cosh(a\mathcal T/2)\right)$. 
They thus lie at the same Minkowski position, and an inertial
observer at rest there passes through both events. 
The corresponding reduced spacetime state, thus exhibits similar features (with some differences induced by the non-equivalent spatial smearing). This observation calls for caution in drawing operational conclusions, such as those concerning particle detection, directly from the reduced spacetime state. Such conclusions require studying the interplay between these spacetime states and specific detector models \cite{unruh1976notes,dewitt1979quantum}.

\begin{figure*}[h!]
  \centering
  \includegraphics[width=\linewidth]{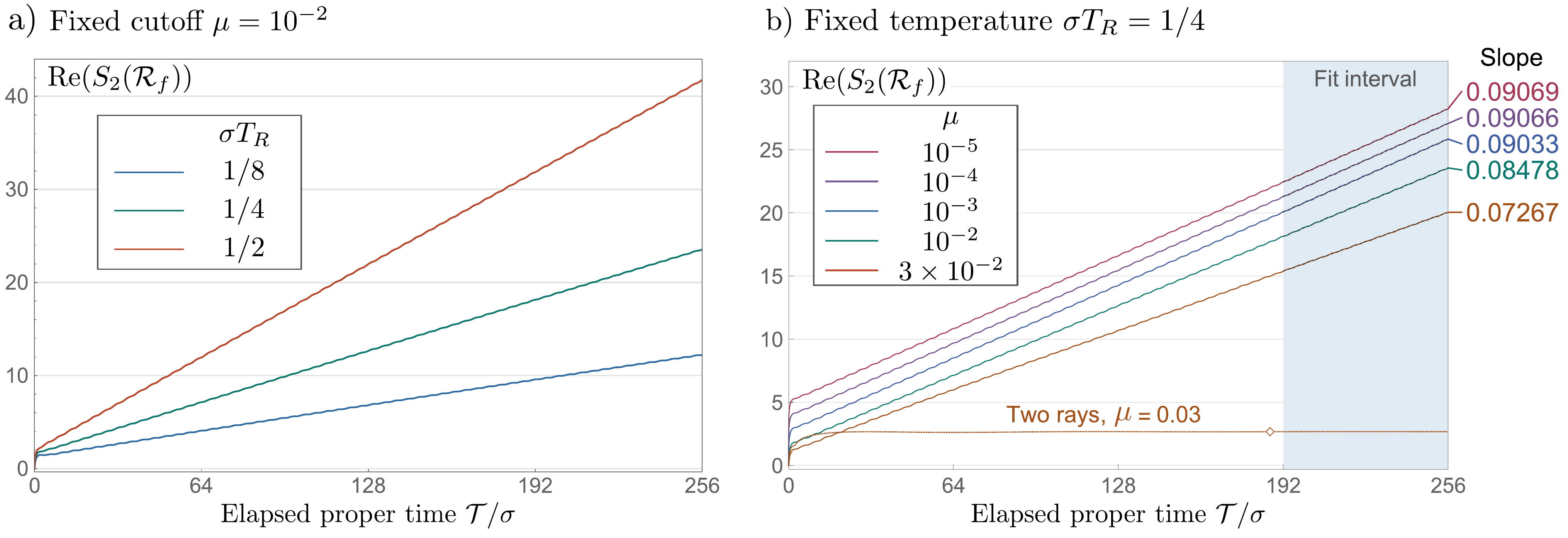}
  \caption{\textbf{Entropy of the full trajectory as a function of proper time.}
  Solid curves give the even-$N$ extrapolation of
  $\operatorname{Re}S_2(\mathcal R_f^{(N)})$ at fixed elapsed
  time $\mathcal T/\sigma$.
  (a)~Fixed cutoff $\mu=10^{-2}$ and different temperatures.
  (b)~Fixed temperature $\sigma T_R=1/4$ and different cutoffs. In this panel the dashed segments are linear fits
on the shaded interval $192\leq t\leq256$, with slope values
  indicated at right. The dotted curve reproduces the two-ray entropy at
  $\mu=3\times10^{-2}$, with the diamond marking the same
  tolerance crossing as in Figure \ref{fig:worldline-numeric-inout} (b). We remark that the slope values converge as the cutoff is reduced. }
  \label{fig:worldline-numeric-resolved}
\end{figure*}

\textbf{Trajectory spacetime state.} 
We have seen that, at large proper times, $\mathcal R_f^{(2)}$ loses its
temporal features, and information about the observer's history is
essentially erased. We saw this in the behavior of the second R\'enyi
entropy. We now consider a different scenario. At each fixed
$\mathcal{T}$, we take the large-$N$ limit (taking $N$ even for concreteness), effectively retaining the
spacetime state of the full trajectory of duration $\mathcal{T}$.
We then study how the pseudo-entropy scales with $\mathcal{T}$.

As shown in Figure~\ref{fig:worldline-numeric-resolved}, we now find
a nontrivial dependence on proper time even at large $\mathcal{T}$.
We observe numerically that the real part of the entropy is extensive in $\mathcal{T}$,
with the slope of the linear growth converging as we lower the infrared
cutoff. The slope also depends on the temperature, or equivalently on
the acceleration.

\begin{figure}[t!]
    \centering
    \includegraphics[width=\linewidth]{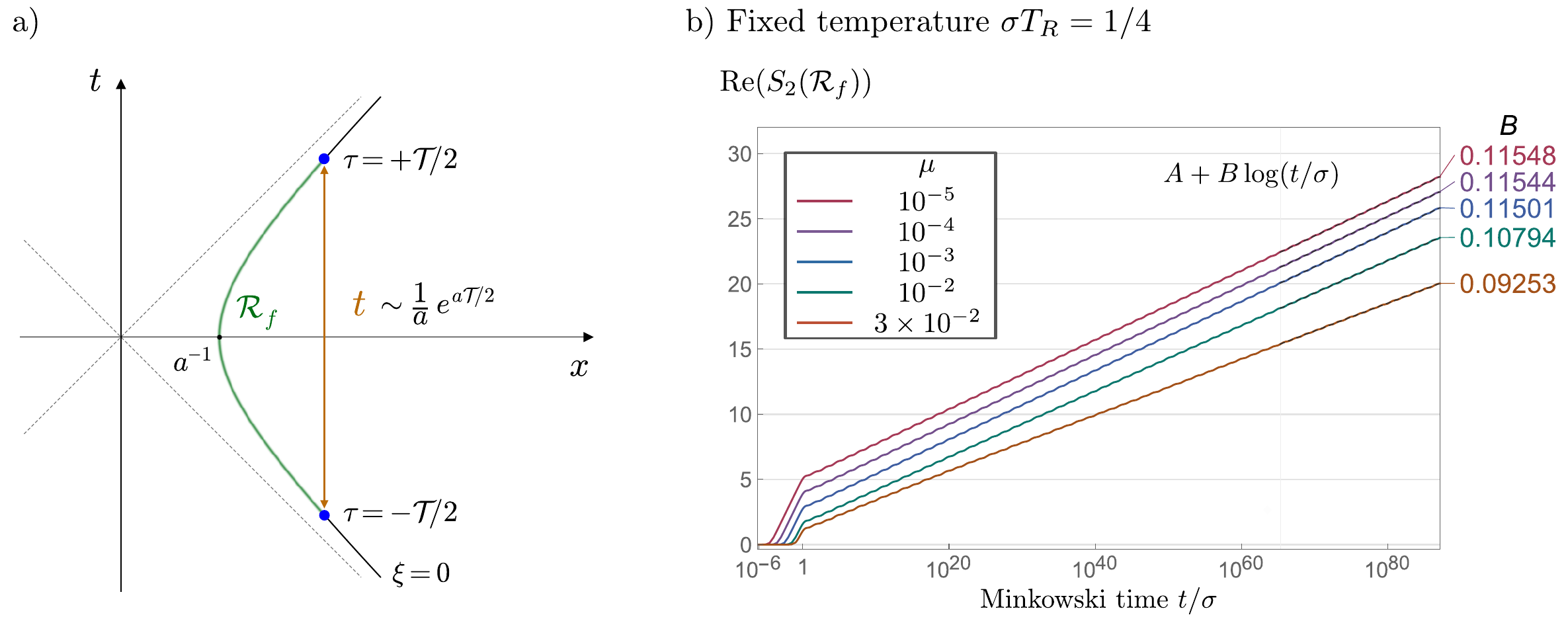}
    \caption{\textbf{Entropy of the full trajectory as a function of inertial time.}
  (a)~Depiction of the trajectory and of inertial time $t$. For large $\mathcal{T}$ the relation between proper time and $t$ is exponential.  We remark that the in-out spacetime state $\mathcal{R}_f^{(2)}$ contained correlations only at the two events marked in blue dots. Instead, $\mathcal{R}_f$ is defined on the full trajectory. 
  (b)~Pseudo-entropy of $\mathcal{R}_f$ at fixed temperature $\sigma T_R=1/4$ and different cutoffs. In a log scale for time $t$ we observe a logarithmic scaling. The log-coefficient is depicted on the right after a proper fit.  }
    \label{fig:trajlog}
\end{figure}

While the entropy is extensive in the \emph{proper time} of the accelerated
observer, it grows \emph{logarithmically} with the elapsed time $t$ in the
inertial frame in which the two endpoints have the same spatial coordinate
$x$. A single clock at rest at that position meets the observer at both
endpoints and measures $t\simeq a^{-1}e^{a\mathcal{T}/2}$ for large
$\mathcal{T}$. The pseudo-entropy thus exhibits an emergent temporal
area law as a function of $t$, as illustrated in Figure \ref{fig:trajlog}.
We also emphasize the physical importance of retaining the intermediate
rays. At separations for which the entropy of the two endpoint packets
has already saturated, the entropy of the resolved history continues
to grow.

Interestingly, for the smallest infrared cutoff we obtain a logarithmic 
coefficient $B\simeq 0.1155$, close to $c/8=0.125$ for the free scalar field. 
A preliminary analytical analysis suggests that the latter value is 
recovered in the limit of narrow spatial profiles ($\sigma T_R\ll 1$), 
after removing the infrared cutoff at the level of the growth rate. 
Whether this coefficient is more generally related to the central charge 
of the underlying CFT remains future work (the statistics of the theory may play an important role; in particular fermionic spacetime states justify a separate discussion \cite{diaz2025spacetime}). Preliminary results also suggest a similar scaling for the
imaginary part of the entropy, with a coefficient of the same
order of magnitude, when continuously following the phase of
the determinant in Eq.~\eqref{eq:trajectory-S2}. We leave a
more detailed investigation of this behavior and the associated
choice of branch for future work.

In summary, the entropic properties of spacetime states highlight the
difference between an in-out description and a history-based
description. Only the latter retains nontrivial temporal features at
large proper times. In this scenario, we find numerically that extensive
and area-law temporal entanglement coexist, reflecting the different
ways in which the accelerated and inertial observers measure the time
between the same two events. We leave a full analytical characterization
of this scaling for future work.

\section{Conclusions}\label{sec:conclusions}

In this work we have explored the Unruh effect from the perspective of 
spacetime states. The main lesson is that the entanglement structure 
traditionally associated with the Unruh effect is only one aspect of 
a richer structure of quantum correlations in spacetime.

Two ingredients were essential to uncover this structure. The first 
is the SQM framework, which admits a rather direct 
extension to non-inertial observers via QA operators. The latter provide closed-form expressions for spacetime states, at least in the absence of a horizon. The second ingredient concerns a 
geometrical property specific to Rindler observers: the vector 
$n^\mu=a(x,t)^\mu$ defining their time direction is precisely the vector 
field generating Lorentz boosts. While the coordinates of a Rindler 
observer cover only a wedge of Minkowski spacetime, the boost flow is 
well defined in all spacetime, even in regions where it is spacelike. 
This allowed us to extend the construction of a spacetime state beyond the Rindler horizon. The combination of the two ingredients thus allowed us to define and compute general partial traces using standard gaussian or numerical techniques, exploring the scenarios depicted in Figure \ref{fig:reductionsscheme}.

The two-ray reductions illustrate the complementary roles of spectral properties and non-Hermiticity in the study of quantum correlations in spacetime.
In particular, the analytic continuation relating the spacetime
states of causally disconnected and causally connected rays
can preserve their spectrum while changing their Hermiticity.
On the other hand, we have seen that reductions to complete Rindler rays, including the construction leading to the spacetime state of the full region I, preserve information about standard entanglement properties in space but exhibit no non-trivial dependence of their pseudo-entropies on the temporal separation of the rays.
By contrast, retaining the full worldline of an accelerated observer leads to an entropy extensive in proper time, which we showed numerically. 
We leave open the problem of  obtaining an 
analytical characterization of such results. It is also important to investigate whether 
similar scalings arise for other fields. The study of fermionic CFTs 
would be particularly interesting in order to understand whether the 
coefficient of the temporal area law is related to the central charge 
of the theory. We recall that fermionic spacetime states, developed for inertial observers in \cite{diaz2025spacetime}, present some subtleties regarding the use of a generic $n^\mu$ \cite{diaz2023spacetime}.

A related question concerns the connection between the pseudo-entropies 
of spacetime states associated with trajectories and the timelike 
entanglement entropy. As shown in Ref.~\cite{milekhin2025observable}
(see also Ref.~\cite{diaz2026unifying} for comments on the same results from the   SQM viewpoint), in $(1+1)$-dimensional CFTs 
suitable two-time reductions provide a microscopic description of the 
analytical continuation of spatial entanglement entropies to timelike 
intervals, since both constructions involve correlators of timelike-separated 
twist operators. An interesting question in this context is which aspects of temporal 
entanglement are determined by the endpoints of a trajectory and which 
depend on the trajectory itself. In particular, it is conceivable that certain universal contributions to temporal entanglement depend only on the former, while the pseudo-entropy of a spacetime state retaining the full trajectory contains additional information about the observer's history. 
These considerations could also be explored in the context of quantum 
detector models, such as Unruh-DeWitt detectors \cite{unruh1976notes,dewitt1979quantum}, whose response depends 
on field correlations along their trajectories. It would be interesting 
to investigate the relation between the entropic properties of the 
corresponding spacetime states and the response of such detectors.

Another interesting connection with the literature on pseudo-entropies 
arises from our two-ray reductions across the past and future Rindler 
horizons. In these cases, the reduced spacetime states are precisely of 
the form $|\Psi\rangle\langle\Phi|$, with $\langle\Phi|\Psi\rangle=1$, 
namely the transition matrices originally considered in Ref.~\cite{nakata2021new} 
to introduce the notion of pseudo-entropy. Interestingly, here such 
operators arise naturally from spacetime reductions rather than from 
a choice of pre and post selected states. Since their reduction to the right ray recovers the usual Unruh thermal state, these operators can also be regarded as non-Hermitian analogues of its standard thermofield double purification. The emergence of these 
operators in the presence of a horizon and the properties of their 
further reductions deserve further investigation. One could also explore the connection between our two-ray
reductions of $\mathcal{R}_B$ and the global mode decomposition
employed  in \cite{higuchi2017entanglement}
to study vacuum correlations beyond the usual left and right
Rindler wedges.

At the same time, the quantum informational properties of spacetime states remain largely unexplored. In particular, while for ordinary density matrices the singular values and eigenvalues coincide, this is no longer true in general for spacetime states. Measures based on the singular value decomposition may thus provide information complementary to that obtained from pseudo-entropies (imagitivity is an example containing both \cite{milekhin2025observable}). In this respect, it would be particularly interesting to study generalizations of mutual information and their relevance to the emergence of space and time.
A deeper understanding of these quantum informational
aspects may, in turn, allow us to further explore the
type of questions addressed in this work concerning the
role of quantum correlations across space and time in
the Unruh effect and in other physical settings.

Finally, a natural perspective is to extend the present formalism 
to curved spacetimes and consider its implications for Hawking 
radiation \cite{hawking1975particle}. In particular, the distinction between an in-out description 
and one retaining the complete history motivates us to ask whether 
spacetime states describing the history of black hole formation and 
evaporation can retain aspects of the quantum correlations that are 
no longer manifest in the density matrix of the late-time radiation \cite{hawking1976breakdown}.
In addition, the fact that the formalism does not require the vector 
$n^\mu$ to remain timelike across a horizon, as illustrated by the 
global spacetime state $\mathcal{R}_B$, is particularly suggestive 
in the context of de Sitter spacetime, where analogous cosmological 
horizons arise \cite{gibbons1977cosmological}. The formalism may thus provide a new perspective on 
scenarios where spacetime geometry challenges the conventional 
Hamiltonian formulation of quantum mechanics.

\acknowledgments
We are particularly grateful to Facundo Lorenzo Cruz for stimulating
discussions that helped shape this project in its early stages.
We also thank R.~Rossignoli and Paolo Braccia for discussions on
the quantum informational aspects of SQM and on holography,
respectively. We are also grateful to Jonatan Chaves for
insightful discussions on the Unruh effect.
This work was supported by the Center for Nonlinear Studies at Los Alamos National Laboratory (LANL) and by the Laboratory Directed Research and Development (LDRD) program of LANL under project number 20260043DR. L. Manzo acknowledges support from Departamento de Física of UNLP (``Programa de Retención de Recursos Humanos'').\\

\textbf{Use of LLM tools.}
The scientific ideas and conceptual developments presented in this work originate from the authors. Large language models (LLMs) were used to assist with some analytical derivations and technical aspects of the work, particularly with the implementation and verification of numerical calculations.

\newpage
\clearpage

\appendix

\section{Diffeomorphisms as active transformations}\label{app:diffeom}

\subsection{Explicit unitary representation}

Here we exploit the SQM scheme to provide an active point of view of
diffeomorphisms by explicitly constructing the generators of these
transformations in Hilbert space. For simplicity, let us focus on the
canonical operators $\phi$ and $\Pi$ (see also the remarks at the end of
this section on $\pi$).

Let us first recall that a vector field $\xi=\xi^\mu(x)\partial_\mu$
on $M$ generates a one-parameter family of diffeomorphisms through its
flow $\Phi^\xi_\lambda$, defined by
$\frac{d}{d\lambda}\Phi^{\xi,\mu}_\lambda(x)=\xi^\mu(\Phi^\xi_\lambda(x))$,
$\Phi^\xi_0(x)=x$. The corresponding
action on coordinates is, to first order in $\lambda$,
$x^\mu\to x^\mu+\lambda\xi^\mu(x)$. In fact, we have already obtained
the generator of this transformation on the spacetime fields in
Eq.\ \eqref{eq:timetransltau}. Defining
\begin{equation}
    L_\xi=-\int d^Dx\,\Pi(x)\,\xi^\mu(x)\partial_\mu\phi(x)\,,
\end{equation}
where a symmetric ordering is understood, the spacetime algebra
\eqref{eq:stalgebraiwthoutg} immediately yields
$-i[L_\xi,\phi(x)]=\xi^\mu(x)\partial_\mu\phi(x)$ and
$-i[L_\xi,\Pi(x)]=\partial_\mu(\xi^\mu(x)\Pi(x))$. Notice that the integration by parts required in the second
commutator yields precisely the infinitesimal transformation
of a scalar density of weight one, as expected since
$\Pi=\sqrt{g}\pi$. We comment on the active transformation
of $\pi$ itself at the end of this subsection.
Finite transformations are obtained by standard exponentiation, i.e.\
$U_\xi^\dagger\phi(x)U_\xi=\phi(\Phi^\xi_1(x))$ for
$U_\xi=e^{iL_\xi}$. In particular, translations and Lorentz transformations
are recovered for $\xi^\mu(x)=T^\mu$ and $\xi^\mu(x)=\omega^\mu{}_\nu x^\nu$,
respectively, with $T^\mu$ and $\omega_{\mu\nu}=-\omega_{\nu\mu}$ constant.

Let us also notice that the map $\xi\mapsto iL_\xi$ provides a
representation of the Lie algebra of vector fields on $M$. Indeed,
recalling that the Lie bracket of two vector fields is given by
\begin{equation}
    [\xi,\zeta]^\mu
    =\xi^\nu\partial_\nu\zeta^\mu
    -\zeta^\nu\partial_\nu\xi^\mu\,,
\end{equation}
a direct use of the spacetime algebra yields
\begin{equation}
    [L_\xi,L_\zeta]=-iL_{[\xi,\zeta]}\,.
\end{equation}
To see this, it suffices to apply the previous commutation relations
of $L_\xi$ with $\phi(x)$ and $\Pi(x)$ to the expression for
$L_\zeta$ and integrate by parts the term arising from
$[L_\xi,\Pi(x)]$. The terms involving second derivatives of $\phi$
then cancel, leaving precisely the Lie bracket of the two vector
fields.

On the other hand, we notice that while any vector field generates a
one-parameter family of diffeomorphisms whenever its flow
is well defined, the converse is not generally true.
In particular, given a finite diffeomorphism $F$, we may
not be able to find a vector field $\zeta$ such that
$F=\Phi^\zeta_1$. This difficulty can be circumvented
by allowing the generator to depend on the parameter
$\lambda$.
Consider then a smooth family of diffeomorphisms $F_\lambda$
connecting the identity $F_0(x)=x$ to a given transformation $F_1(x)=F(x)$.
We can then proceed in exactly the same way by allowing the vector field
$\xi$ to depend on $\lambda$. Namely, we define
\begin{equation}\label{eq:ap-CRF-flow}
    \frac{d}{d\lambda}F_\lambda(x)=\xi_\lambda(F_\lambda(x))\,,
    \qquad
    \frac{d}{d\lambda}U_\lambda=iU_\lambda L_{\xi_\lambda}\,,
    \qquad U_0=1\,.
\end{equation}
Indeed, for any operator $O$ we have
$\frac{d}{d\lambda}(U_\lambda^\dagger O U_\lambda)
=-i[L_{\xi_\lambda},U_\lambda^\dagger O U_\lambda]$.
Let us now denote by $J_\lambda(x)=|\det(\partial F_\lambda/\partial x)|$
the Jacobian of the transformation. Using the previous commutators and
$\partial_\lambda J_\lambda(x)=
J_\lambda(x)(\partial_\mu\xi_\lambda^\mu)(F_\lambda(x))$, one readily verifies
that
$U_\lambda^\dagger\phi(x)U_\lambda=\phi(F_\lambda(x))$ and
$U_\lambda^\dagger\Pi(x)U_\lambda=J_\lambda(x)\Pi(F_\lambda(x))$.

As a relevant physical example, consider Minkowski spacetime described
by a non-inertial observer. As we explain in Appendix~\ref{app:diffobservers},
we can attach a momentarily comoving reference frame (CRF) to each
point of the worldline of the observer. Since the origin of a coordinate
system is preserved under Lorentz transformations, a translation is also
required. In this way, within the domain of the observer's chart, we can
recover the Minkowski coordinates $x$ from the non-inertial coordinates
$x'$ by a point-dependent Lorentz transformation and translation.
The same holds for the inverse transformation, which we write as
$x'^\mu=F^\mu(x)=\Lambda^\mu{}_\nu(x)x^\nu+T^\mu(x)$.

We can now provide an explicit quantum implementation of this change of
reference frame. Notice that $\Lambda(x)$ and $T(x)$ specify the finite
transformation $F$. Once a family $F_\lambda$ as above is chosen, the
vector fields entering the generators are given by
$\xi_\lambda=(\partial_\lambda F_\lambda)\circ F_\lambda^{-1}$.
Thus, solving Eq.\ \eqref{eq:ap-CRF-flow} and setting $U_{\text{CRF}}=U_1$,
we obtain
\begin{equation}
\begin{split}
    U^\dagger_{\text{CRF}}\,\phi(x)\,U_{\text{CRF}}
    &=\phi(\Lambda(x)x+T(x))\,,\\
    U^\dagger_{\text{CRF}}\,\Pi(x)\,U_{\text{CRF}}
    &=\frac{1}{\sqrt{g'}}\,\Pi(\Lambda(x)x+T(x))\,,
\end{split}
\end{equation}
where $g'\equiv g'(x'(x))$ and we used that
$|\det(\partial x'/\partial x)|=1/\sqrt{g'}$ since the original
coordinates $x$ are Minkowski coordinates. Now, if we define the fields
as described by the non-inertial observer through
\begin{equation}
    \phi'(x')=U_{\text{CRF}}\,\phi(x')\,U^\dagger_{\text{CRF}}\,,
    \qquad
    \Pi'(x')=U_{\text{CRF}}\,\Pi(x')\,U^\dagger_{\text{CRF}}\,,
\end{equation}
we recover, upon evaluating at $x'=x'(x)$, the proper transformation
rules $\phi'(x'(x))=\phi(x)$ and $\Pi'(x'(x))=\sqrt{g'}\,\Pi(x)$.

Notably, the previous construction relies only on the spacetime algebra
and is independent of the Hamiltonian governing the dynamics (see e.g.\
the discussions in the context of parameterized field theories
\cite{isham1985representations, kiefer2012quantum, hoehn2023matter}).
Formally, this gives a unitary implementation of the diffeomorphisms
in $\mathrm{Diff}(M)$ smoothly connected to the identity. We leave aside
the question of unitary implementability in a given representation of
the spacetime algebra in the continuum.

There is, however, a subtlety regarding the active transformation of
$\pi$. While $\pi$ is defined in terms of $\Pi$, the relation between
the two involves the metric. Transforming $\Pi$ actively leaves the
metric unchanged. Hence, to recover Eq.\ \eqref{eq:diffeomor} one
needs to simultaneously change $g$ passively. A possible way
of addressing this point is
to follow the approach developed in Ref.~\cite{diaz2023spacetime}, where
the foliation vectors are quantized as well and can be transformed
actively.\footnote{We recall that therein the authors considered a quantum
foliation as a tool for treating active Lorentz transformations as
explicit symmetries of the quantum action. This corresponds to a QFT
realization of quantum reference frames.}
In order to quantize $n$ and the matter fields separately, one would
first employ $\Pi$ and then define $\pi$ as an operator which acts
non-trivially in the foliation sector whenever $g$ depends on the
foliation. In this work we adopt the simpler passive point of view
of Eq.\ \eqref{eq:diffeomor}, keeping $n$ classical.

\subsection{Diffeomorphisms induced by non-inertial observers}\label{app:diffobservers}

Here we show how to construct any change of coordinates induced by a non-inertial observer from boosts and translations. Consider the worldline of a general observer $
  \gamma : \tau \mapsto x^\mu_{\mathrm{obs}}(\tau).
$ Along $\gamma$ one can construct an orthonormal tetrad
$n^\mu_{\;A}(\tau)$, $A=0,1,2,3$, with $n^\mu(\tau) = u^\mu(\tau)$ for $u^\mu(\tau)$ the four-velocity of the observer. The vectors
$n_{\;i}^\mu(\tau)$, $i=1,2,3$, span the local spatial directions as seen
by the observer. At each $\tau$ one can define a spatial hypersurface orthogonal to $u^\mu$.
Then, we can use the spatial triad to assign spatial
        coordinates to nearby points (e.g. via Fermi normal coordinates).

A chart can then be defined as follows: Consider an arbitrary  point $p$ in spacetime. We can always find $\tau$ such that the coordinates of the observer assigned to $p$ are $x'(\textbf{X})=(0,\textbf{X})$. To an inertial observer at rest with respect to the original frame but attached to $x^\mu_{\mathrm{obs}}(\tau)$, the point $p$ has coordinates $\Lambda^\mu_{\;\nu}(\tau)x'^\nu(\textbf{X)}$ instead. This is a Lorentz transformation from the comoving reference frame with the non-inertial observer at that point, moving at speed $|\textbf{v}(\tau)|=\sqrt{-u^iu_i}/u^0$. Finally, to our original frame, at rest and centered in the origin $x=\Lambda^\mu_{\;\nu}(\tau)x'^\nu(\textbf{X})+x^\mu_{\mathrm{obs}}(\tau)$. We see that we can always recover Minkowski coordinates from the chart defined by coordinates $\tau, \textbf{X}$, namely $x=x(\tau,\textbf{X})$. Using the previous we can also write \begin{equation}\label{eqap:lorentztrans} x(\tau,\textbf{X})=\Lambda^\mu_{\;\nu}(\tau)\,(\tau,\textbf{X})^\nu+x^\mu_{\mathrm{obs}}(\tau)-\Lambda^\mu_{\;\nu}(\tau,0)^\nu\equiv \Lambda^\mu_{\;\nu}(\tau)\,(\tau,\textbf{X})^\nu+T^\mu(\tau,\textbf{X})\,,
        \end{equation}
        with $T^\mu(\tau,\textbf{X})=x^\mu_{\mathrm{obs}}(\tau)-\Lambda^\mu_{\;\nu}(\tau,0)^\nu$. Namely, we can always think of the change of coordinates as being induced by a Lorentz transformation depending on $\tau$, acting on $(\tau,\textbf{X})^\mu$, and a translation depending on $\tau$ and $\textbf{X}$.

As a concrete example, consider the $(1+1)$-dimensional Minkowski wedge $x > |t|$ and a Rindler observer. A standard parametrization of the worldline is $\gamma(\tau)=(\frac{1}{a}\sinh(a\tau),\frac{1}{a}\cosh(a\tau))$  for $a$ the proper acceleration. A comoving reference frame at a given $\tau$, moving with velocity $u^\mu(\tau)=(\cosh(a\tau),\sinh(a\tau))^\mu$ with respect to our Minkowski frame can be used to assigns coordinates $(0,X)$ to a point lying on its hypersurface. Then Rindler coordinates can be obtained from \begin{equation}x(\tau,X)=\begin{pmatrix}
    \cosh(a\tau) & \sinh(a\tau) \\[4pt]
    \sinh(a\tau) & \cosh(a\tau)
  \end{pmatrix}\begin{pmatrix}
      0\\
      X
  \end{pmatrix}+x_{\text{obs}}(\tau)=\begin{pmatrix}
      \left(\frac{1}{a}+X\right)\sinh(a\tau)\\
      \left(\frac{1}{a}+X\right)\cosh(a\tau)
\end{pmatrix}\,.\end{equation}
Standard Rindler coordinates $(\tau,\rho)$ are thus recovered by the identification $\rho=\frac{1}{a}+X$. In this case, Eq.\ \eqref{eqap:lorentztrans} corresponds to 
\begin{equation}
  x^\mu(\tau,\rho)
  = \Lambda^\mu{}_\nu(\tau)\,x'^\nu + R^\mu(\tau),
  \qquad x'^\nu = (\tau,\rho)\,,
\end{equation}
with $  R^0(\tau,\rho)
   = -\tau\cosh(a\tau),
  R^1(\tau,\rho)
   = -\tau\sinh(a\tau)$.

\section{Rindler modes in the standard canonical approach}\label{app:rindlerexpl}

Here we briefly describe the canonical quantization for Rindler observers according to standard quantum mechanics. This section serves as a reference for some comments in the main text, and to fix our conventions.

Consider a  scalar field $\phi$ with Lagrangian density $\mathcal{L}=\frac{1}{2}(g^{\mu\nu}\partial_\mu\phi \partial_\nu \phi)$ in arbitrary coordinates. The action $S=\int d^{d+1}x\, \sqrt{g}\mathcal{L}$ is diffeomorphism invariant. Let us also assume that the metric can be separated in time-like and space-like components ($g_{0i}=0$) so that one may introduce the momentum as
\begin{equation}
    \pi=\frac{\partial \mathcal{L}}{\partial (\partial_0 \phi)}=g^{00} \partial_0\phi
\end{equation}
according to this particular foliation. We define the corresponding Hamiltonian as
$
    H=\int d^{d}y \sqrt{g} (\pi \partial_0 \phi-\mathcal{L})
$
which is equal to the Noether's charge $H=\int d^{d}x\sqrt{g}\, T^{0}_{\;\;0}=\int d^dx \sqrt{h} \, n_\mu T^{\mu}_{\;\;0}$ for $T^\mu_{\;\; \nu}$ the stress-energy tensor, with $h_{ij}$ the spatial hypersurface's metric and $n^\mu$ its normal timelike vector satisfying $n_\mu n_\nu g^{\mu\nu}=1$. For the scalar field we have
\begin{equation}
    H=\int d^dy \sqrt{g}\left[\frac{1}{2}\frac{1}{g^{00
    }}\pi^2-\frac{1}{2}g^{ij}\partial_i \phi\partial_j\phi\right]\,.
\end{equation}
One can verify that the Hamilton equations $\{\phi,H\}=\dot{\phi}$, $\{\pi,H\}=\dot{\pi}$ (assuming a time-independent metric for simplicity) lead to 
 $$\frac{1}{\sqrt{g}}(\partial_\mu \sqrt{g}g^{\mu\nu}\partial_\nu \phi)=0\,.$$ Here the canonical algebra is imposed at fixed $x^0$ so that $\{\phi(\textbf{x}),\pi(\textbf{y})\}=\delta^{(d)}(\textbf{x}-\textbf{y})/\sqrt{g}$. One might define a canonical momentum $\Pi(\textbf{y})=\sqrt{g}\pi(\textbf{y})$ leading to a flat algebra of the form ${\{\phi(\textbf{x}),\Pi(\textbf{y})\}=\delta^{(d)}(\textbf{x}-\textbf{y})}$. Hamilton equations then hold in their standard form even for a time dependent metric. \\

We focus now on Rindler's observers. In $1+1$ dimensions we can use conformal coordinates defined by $$t=\frac{1}{a}e^{a\xi}\sinh(a\eta)\,,\;\;\;x=\frac{1}{a}e^{a\xi}\cosh(a\eta)\,.$$ This chart is valid in the region with $x>0$ and $x>|t|$ and leads to $g_{\alpha \beta}=\text{diag}(e^{2a\xi},-e^{2a\xi})$ for $\eta_{\mu\nu}=\text{diag}(1,-1)$ in Minkowski coordinates. We have $\sqrt{g}=e^{2a\xi}$, $g^{00}=e^{-2a\xi}=-g^{\xi\xi}$ and the Hamiltonian takes the form
\begin{equation}
    H=\int_{-\infty}^\infty d\xi e^{2a\xi}\left[\frac{1}{2}e^{2a\xi}\pi^2(\xi)+\frac{1}{2}e^{-2a\xi}(\partial_\xi \phi(\xi))^2 \right]\,,
\end{equation}
with $\pi=e^{-2a\xi}\partial_\eta \phi$. 
If we now define $\Pi=e^{2a\xi}\pi=\partial_\eta \phi$ we can rewrite the same Hamiltonian as
\begin{equation}
    H=\int_{-\infty}^\infty d\xi \left[\frac{1}{2}\Pi^2(\xi)+\frac{1}{2}(\partial_\xi \phi(\xi))^2 \right]\,,
\end{equation}
which has the form of a standard Hamiltonian in flat coordinates.
Thus the diagonalization of $H$ follows the standard inertial with the fields expanded in ladder operators as follows:
\begin{align}
    \phi_H(\eta,\xi)&=\int \frac{dp}{2\pi\sqrt{2 |p|}}\left[e^{-i|p| \eta}e^{i p \xi} b(p)+\text{h.c.}\right]\nonumber \\
     \Pi_H(\eta,\xi)&=(-i)\int  \frac{dp}{2\pi}\sqrt{\frac{|p|}{2}}\left[e^{-i|p| \eta}e^{i p \xi} b(p)-\text{h.c.}\right]\,, 
\end{align}
where we have already written the field and the momentum in the Heisenberg picture. The ladder operators satisfy the algebra $[b(p),b^\dag(p')]=2\pi \delta(p-p')$ while $[\phi(\xi),\Pi(\xi')]=i\delta(\xi-\xi')$. The normally ordered Hamiltonian is then given by 
\begin{equation}
    H=\int_{-\infty}^\infty \frac{dp}{2\pi} |p| \,b^\dag(p) b(p)\,.
\end{equation}
The previous relations can be easily inverted. The result is
\begin{equation}
\begin{split}
     b(p)&= \int_{-\infty}^\infty d\xi\, e^{-ip \xi} \left(\sqrt{\frac{|p|}{2}}\phi(0,\xi)+\frac{i}{\sqrt{2 |p|}}\Pi(0,\xi)\right)\\&=\int_{0}^\infty dx\,  \left((ax)^{-ip/a-1}\sqrt{\frac{|p|}{2}}\phi(0,\xi(x))+(ax)^{-ip/a-1}\frac{i}{\sqrt{2 |p|}}\Pi(0,\xi(x))\right)\,.
\end{split}
\end{equation}
Let us remark that this is formally the same expression as the one found in the extended formalism for the mode localized in time, namely, one should compare the $\xi$ expansion with Eq.\ \eqref{eq:b0fields}.

On the other hand, if one wishes to compare with Minkowski fields one must be a little more careful. In fact, while the scalar field must satisfy
$\phi(0,\xi(x))=\phi(0,x)$ (where it is implicit that the first field is the ``Rindler field'' while the second the Minkowski one) the momentum is not a scalar in the standard formulation. One must use instead its definition $\Pi(0,\xi(x))=\frac{\partial x^\mu}{\partial \eta}|_{\eta=0}\partial_\mu \phi(0,\xi(x))$ to obtain the complete
transformation rules (at $\eta=t=0$)
\begin{equation}\label{eq:standardtransrules}
\phi(0_\eta,\xi(x))=\phi(0_t,x)\,,\;\;\;\Pi(0_\eta,\xi(x))=ax\, \pi(0_t,x)\,.
\end{equation} 
We remark once again, the fundamental differences with the spacetime transformation rule \eqref{eq:diffeomor}, that holds for all spacetime points and according to which $\pi$ is a scalar.  
We can finally write 
\begin{equation}
    b(p)=\int_{0}^\infty dx\,  \left((a x)^{-ip/a-1}\sqrt{\frac{|p|}{2}}\phi(x)+(a x)^{-ip/a}\frac{i}{\sqrt{2 |p|}}\pi(x)\right)\,,
\end{equation}
where $\phi(x)=\phi(0_t,x)$, $\pi(x)=\pi(0_t,x)$ are the canonical fields of the Minkowski observer satisfying $[\phi(x),\pi(y)]=i\delta^{(d)}(x-y)$.
With these results at hand, one obtains
\begin{equation}\label{eq:unruhstandar}
\begin{split}
     \langle b^\dag(p)b(p)\rangle_M&=   \frac{1}{2}\int_0^\infty dx\int_0^\infty dx'\left[\frac{(ax)^{ip/a-1}}{(ax')^{ip/a+1}}\right]\Big(|p|\langle \phi_x \phi_{x'}\rangle_M+i(ax')\langle \phi_x\pi_{x'}\rangle_M\\&-i(ax)\langle \pi_x\phi_{x'}\rangle_M+|p|^{-1}(ax)(ax')\langle \pi_x\pi_{x'}\rangle_M\Big)\,.
\end{split}
\end{equation}
An explicit evaluation of these integrals, using e.g. that $\langle \phi_x \phi_{x'}\rangle_M\equiv {}_M \langle 0|\phi(x)\phi(x')|0\rangle_M=\int \frac{dk}{4\pi |k|}e^{ik(x-x')}$ leads one to the thermal result characterizing the Unruh's effect.

\section{Regularizations and partial traces}\label{app:regularization}

In this Appendix we clarify several continuum-related subtleties of the main text. In particular, we discuss the $\tau$-regularization, its relation to smearing, and how the partial traces employed in Section~\ref{sec:unruh} can be properly understood as the continuum time limit of an underlying discrete theory. We remark that the type of mathematical subtleties one encounters are the same as the ones already present in standard QFT, and in relation to entanglement entropies, but now extended to the time domain, as it follows from employing a Hilbert space structure across all spacetime dimensions.

Let us first discuss how the factors $\sqrt{\tau}$ used in the main text admit a temporal-smearing interpretation. We define smeared fields and momenta as
\begin{equation}
 \phi_j(x)=\int_{\tau j}^{\tau(j+1)}
 \frac{dt}{\sqrt{\tau}}\,\phi(t,x),
 \qquad
 \pi_j(x)=\int_{\tau j}^{\tau(j+1)}
 \frac{dt}{\sqrt{\tau}}\,\pi(t,x),
\end{equation}
so that the continuum algebra implies
$[\phi_j(x),\pi_{j'}(y)]=i\delta(x-y)\delta_{jj'}$.
Their correlators are therefore
\begin{equation}
 \langle\phi_j(x)\phi_{j'}(y)\rangle_\tau
 =
 \int_{\tau j}^{\tau(j+1)}\frac{dt}{\sqrt{\tau}}
 \int_{\tau j'}^{\tau(j'+1)}\frac{dt'}{\sqrt{\tau}}\,
 \langle\phi(t,x)\phi(t',y)\rangle_\tau.
\end{equation}
Provided the correlators vary negligibly across these intervals, this expression becomes
$\langle\phi_j(x)\phi_{j'}(y)\rangle_\tau
\simeq\tau\langle\phi(t_j,x)\phi(t_{j'},y)\rangle_\tau$,
where $t_j=\tau(j+1/2)$.
Thus, Theorem~\ref{th:map} can be expressed as
\begin{equation}
 \lim_{\tau\to0}
 \langle\phi_j(x)\phi_{j'}(y)\rangle_\tau
 =D(t-t',x-y),
\end{equation}
for the corresponding Feynman propagator $D(t-t',x-y)$. We see that no multiplicative factor $\tau$ now appears on the lhs.
In this sense, $\sqrt{\tau}\phi(t,x)$ may be understood as the short-interval approximation to the smeared field $\phi_j(x)$, with the approximation justified inside regulated correlators.
\\

Consider now the Euclidean construction of Section~\ref{sec:euclidean}. From now on we work in a discrete setting: we introduce the equally spaced regularization $\beta=\epsilon N$, with $\eta_l=\epsilon l$ and $l=0,\ldots,N-1$. We use the flat canonical momentum $\Pi=e^{2a\xi}\pi$ introduced in the main text, so that the discrete field algebra reads
\begin{equation}\label{eq:regularized-ray-algebra}
    [\phi_l(\xi),\Pi_{l'}(\xi')]
    =i\delta_{ll'}\delta(\xi-\xi')\,.
\end{equation}
The continuum fields are recovered, at $\eta_E=\eta_l$, by identifying $\phi(\eta_l,\xi)=\phi_l(\xi)/\sqrt{\epsilon}$ and $\Pi(\eta_l,\xi)=\Pi_l(\xi)/\sqrt{\epsilon}$. In particular,
$\epsilon[\phi(\eta_l,\xi),\Pi(\eta_{l'},\xi')]=i\delta_{ll'}\delta(\xi-\xi')$.
We remark the factor $\epsilon$ on the l.h.s. Dividing by $\epsilon$ and taking the limit $\epsilon\to0$, one has $\delta_{ll'}/\epsilon\to\delta(\eta_E-\eta'_E)$, recovering the continuum algebra of Section~\ref{sec:euclidean}. 
One may also regard this discrete setting as induced by the smearing described above.

The discrete algebra induces the Hilbert space factorization $\mathcal H=\otimes_{l=0}^{N-1}h_l$, where $h_l$ carries the usual canonical algebra of a single $\eta_E$-slice. In contrast, the continuum relation at coincident Euclidean times contains $\delta(0_{\eta_E})$, whose regulated meaning is $\delta(0_{\eta_E})\equiv 1/\epsilon$. Thus $\sqrt{\epsilon} \phi(\eta_l,\xi)$ and $\sqrt{\epsilon} \Pi(\eta_l,\xi)$ are the canonically normalized operators acting on a single slice $h_l$. This is the origin of the factors $\sqrt{\tau}$ used in the main text, with $\tau$ identified with $\epsilon$ when the continuum formulation is obtained from this regulator.

The Euclidean quantum action has the standard discrete form discussed in Section~\ref{sec:introspacetimeqm}. Its normalized spacetime state is
\begin{equation}\label{eq:ReuclideanR}
    \mathcal R^{(\epsilon)}_{E,R}
    =\frac{1}{Z}\,e^{i\epsilon\mathcal P}
      \otimes_{l=0}^{N-1}e^{-\epsilon H_{R,l}}\,,
      \end{equation}
      for    $H_{R,l}=\frac12\int d\xi\,
    \left[\Pi_l^2(\xi)+(\partial_\xi\phi_l(\xi))^2\right]$, 
where $e^{i\epsilon\mathcal P}$ cyclically permutes the Hilbert space factors, as in Eq.~\eqref{eq:timetras}, and $Z$ normalizes the trace. The Hamiltonian $H_{R,l}$ is a copy of the usual Rindler Hamiltonian $H_R$ acting on $h_l$. We assume the usual spatial regularization, including a separate treatment of the scalar zero mode, so that the thermal traces below are well defined.
The diagonalization of Eq.~\eqref{eq:ReuclideanR} proceeds exactly as in Section~\ref{sec:euclidean}, except that the Fourier label has a finite range. For even $N$ we may choose $k\in\mathcal K_N=\{-N/2,\ldots,N/2-1\}$ and $\omega_k=2\pi k/\beta$. In terms of these modes, the field expansions of Eq.~\eqref{eq:expans} remain the same with the sum in $k$ restricted to $\mathcal K_N$ and with factors $\sqrt{\beta}$ replaced by $\sqrt{N}$.
The modes satisfy $[b_k(p),b_{k'}^\dagger(p')]=\delta_{kk'}2\pi\delta(p-p')$. Choosing the Fourier generator of cyclic translations, the quadratic action takes the discrete time version of Eq.~\eqref{eq:diagsrindler},
\begin{equation}\label{eq:regulated-action-diagonal}
    \mathcal S_{E,R}^{(N)}
    =\sum_{k\in\mathcal K_N}\int\frac{dp}{2\pi}
     (|p|-i\omega_k)b_k^\dagger(p)b_k(p),
    \qquad
    \mathcal R^{(\epsilon)}_{E,R}=\frac{1}{Z}e^{-\epsilon\mathcal S_{E,R}^{(N)}}\,,
\end{equation}
where vacuum constants are omitted. The real part of the spectrum comes from $\sum_l H_{R,l}$, while the imaginary part implements the cyclic translation.

The inverse Fourier transform identifies the modes localized on a single ray. With the normalization inherited from Eq.~\eqref{eq:regularized-ray-algebra}, one finds
\begin{equation}\label{eq:regulated-ray-modes}
    b_l(p)=\frac{1}{\sqrt N}\sum_{k\in\mathcal K_N}
      e^{-i\omega_k\eta_l}b_k(p)
    =\int d\xi\,e^{-ip\xi}
      \left[\sqrt{\frac{|p|}{2}}\phi_l(\xi)
      +\frac{i}{\sqrt{2|p|}}\Pi_l(\xi)\right],
\end{equation}
so that $[b_l(p),b_{l'}^\dagger(p')]=\delta_{ll'}2\pi\delta(p-p')$. Comparing with the continuum Fourier transform defined below Eq.~\eqref{eq:binv}, we have $b_l(p)=\sqrt{\epsilon}\,b(\eta_l,p)$. In other words, the Fourier transform itself is unchanged, but a factor $\sqrt{\epsilon}$ is required to obtain an ordinary canonical ladder operator on a discrete ray.

With the previous regularization considerations let us discuss partial traces. The map of Eqs.\ \eqref{eq:euclideantheorem} implies, for any function $F$ and in its regularized form, 
\begin{equation}\label{eq:regularized-ray-functional}
    {\rm Tr}\!\left[\mathcal R_{E,R}^{(\epsilon)}\,F\big(\sqrt{\epsilon}\phi(0_\eta,\cdot),\sqrt{\epsilon}\Pi(0_\eta,\cdot)\big)\right]
    =\langle 0_M|F(\phi_R,\Pi_R)|0_M\rangle={\rm tr}[\rho_R F(\phi_R,\Pi_R)],
\end{equation}
where we focused on the right ray, thus defining a $\rho_R$, and employed a continuum notation of the fields on the l.h.s. to emphasize the relation with the $\tau$-dependent expressions of the main text. For the gaussian theory we are considering one can then write 
\begin{equation}
    \rho_R=\rho_R\left[{\rm Tr}\left(\mathcal R_{E,R}^{(\epsilon)}\,b^\dag_0(p)b_0(p')\right)\right]= \rho_R\left[{\rm Tr}\left(\mathcal R_{E,R}^{(\epsilon)}\,\epsilon\, b^\dag(0_\eta,p)b(0_\eta,p')\right)\right]\,,
\end{equation}
which is the rigorous version of Eq.\ \eqref{eq:quadraticops} under regularization.

Let us also show that working at finite $\epsilon$ we obtain the same results as in the $\tau\to 0$ limit. As a check, the same results follow from the finite Fourier diagonalization. Equation~\eqref{eq:regulated-action-diagonal} gives $\langle b_k^\dagger(p)b_{k'}(p')\rangle_\epsilon=2\pi\delta(p-p')\delta_{kk'}/[e^{\epsilon(|p|-i\omega_k)}-1]$. Substituting Eq.~\eqref{eq:regulated-ray-modes} and using finite Fourier orthogonality, one readily obtains
\begin{align}\label{eq:regulated-ray-correlators}
    \langle b_0^\dagger(p)b_0(p')\rangle_\epsilon
    &=2\pi\delta(p-p')\frac{1}{e^{\beta|p|}-1},\\
    \langle b_0^\dagger(p)b_{N/2}(p')\rangle_\epsilon
    &=2\pi\delta(p-p')\frac{e^{-\beta|p|/2}}{1-e^{-\beta|p|}}\,.
\end{align}
Indeed, defining $r=e^{-\epsilon|p|}$, the mode occupation
can be expanded as
\begin{equation}
\frac{1}{e^{\epsilon(|p|-i\omega_k)}-1}
=\sum_{m=1}^{\infty}r^m e^{2\pi ikm/N}.
\end{equation}
The finite Fourier sum satisfies
$N^{-1}\sum_k e^{2\pi ikm/N}=\delta_{m,0\;{\rm mod}\;N}$.
Thus, for the equal-ray correlator, only the terms
$m=N,2N,\ldots$ survive, yielding
$\sum_{j=1}^\infty r^{jN}
=r^N/(1-r^N)=(e^{\beta|p|}-1)^{-1}$.
For the antipodal correlator the additional factor
$(-1)^k=e^{2\pi ik(N/2)/N}$ instead selects
$m=N/2,3N/2,\ldots$, leading to
$\sum_{j=0}^\infty r^{(j+1/2)N}
=r^{N/2}/(1-r^N)$.
We have thus recovered exactly the thermal and antipodal
correlations used in Section~\ref{sec:unruh}, at finite
$\epsilon$ and independently of $N$.\\

For completeness,  we also recall the standard spatial regularization of putting the theory on a box of volume $V\equiv L$ in $1+1$ dimensions. Under a finite box with borders identified, the spatial momentum becomes discrete with $p\equiv p_l=\frac{2\pi l}{L}$.   
The corresponding standard normal modes of $H$ satisfy $[b_l,b_{l'}^\dag]=\delta_{ll'}$. In order to recover the continuum limit, one must define instead $b(p_l)=\sqrt{L}b_l$ so that
\begin{equation}
    [b(p),b^\dag(p')]= L \delta_{ll'}\to 2\pi \delta(p-p')\,,
\end{equation}
when $L\to \infty$, with the spacing $\Delta p=\frac{2\pi}{L}\to dp$.  At finite $L$ the Hilbert space can be factorized as a tensor product in momentum, thus justifying expressions such as the TFD state written as a product in $p$. If we also consider the temporal component, the fully regularized theory in time-momentum space is defined by $[b_{t,l},b^\dag_{t'l'}]=\delta_{tt'}\delta_{ll'}$, with the continuum limit requiring rescales operators $b(\eta,p)=\sqrt{\frac{L}{\epsilon}}b_{t,l}$. \\

Finally, let us discuss how  one can
 evaluate the partial traces of an Euclidean spacetime state without appealing to Gaussianity, thus generalizing the discussion to interacting theories. Let $U=e^{-\epsilon H_R}$ and identify the factors $h_l$ with copies of $h_R$. For arbitrary operators $A_l$ on these factors, the cyclic translation leads to
\begin{equation}\label{eq:regularized-cyclic-identity}
    {\rm Tr}\left[
    e^{i\epsilon\mathcal P}\bigotimes_{l=0}^{N-1}A_l\right]
    ={\rm tr}\left[A_{N-1}A_{N-2}\cdots A_0\right].
\end{equation}
Taking $A_l=U$ gives $Z={\rm tr}[U^N]={\rm tr}[e^{-\beta H_R}]$. More generally, with an operator $F$ at $l=0$ and $G$ at $l=m$, $0<m<N$, Eq.~\eqref{eq:regularized-cyclic-identity} gives
\begin{equation}\label{eq:regularized-two-ray-correlators}
    {\rm Tr}\!\left[\mathcal R^{(\epsilon)}_{E,R}
      \,(F_0G_m)\right]
    =\frac{1}{Z}\,{\rm tr}\!\left[
      U^{N-m}G\,U^m F\right],
\end{equation}
where identities on all the remaining slices are implicit. Setting $G=\mathbbm 1$, we obtain the exact single-ray reduction
\begin{equation}\label{eq:regularized-one-ray-trace}
    {\rm Tr}_{l\ne0}\!\left[\mathcal R^{(\epsilon)}_{E,R}\right]
    =\frac{U^N}{Z}=\frac{e^{-\beta H_R}}{Z}\,.
\end{equation}
This identity holds at every finite $N$ and for an arbitrary Hamiltonian for which the regulated trace exists.
Similarly, Eq.~\eqref{eq:regularized-two-ray-correlators} determines the complete two-ray operator. Using ${\rm Tr}[(A\otimes B)\,\text{SWAP}\,(F\otimes G)]={\rm tr}[AGBF]$, we obtain
\begin{equation}\label{eq:regularized-two-ray-trace}
    {\rm Tr}_{\overline{(0,m)}}\!\left[\mathcal R^{(\epsilon)}_{E,R}\right]
    =\frac{1}{Z}\left(U^{N-m}\otimes U^m\right)\text{SWAP}\,.
\end{equation}
For even $N$, taking $m=N/2$ yields
\begin{equation}\label{eq:regularized-antipodal-trace}
    {\rm Tr}_{l\ne0,N/2}\!\left[\mathcal R^{(\epsilon)}_{E,R}\right]
    =\frac{1}{Z}\left(e^{-\beta H_R/2}\otimes
       e^{-\beta H_R/2}\right)\text{SWAP}
    =\mathcal T_{0,\beta/2}\,,
\end{equation}
which is precisely Eq.~\eqref{eq:euclideansttwo} in the main text. In particular, neither of these partial trace identities requires taking a small $\epsilon$ nor a gaussian Hamiltonian.

\section{Analytic continuation of Euclidean modes and biorthogonality}
\label{app:global-action-diagonalization}

In this Appendix we explain how the normal modes of the Euclidean quantum action can be analytically extended to the global Lorentzian construction. The main point is that the continuation preserves the canonical mode algebra, but not the relation between annihilation and creation operators by Hermitian conjugation. We focus here on this mode construction.

We implement the analytic continuation by deforming Minkowski time itself. For $0<\varphi\leq\pi$, let
\begin{equation}\label{eq:ap-complex-time}
 t_\varphi=e^{-i\varphi/2}t\,,\qquad t\in\mathbb R\,.
\end{equation}
At $\varphi=\pi$ we identify $t=t_E$, so that $t_\pi=-it_E$, whereas $\varphi\to0^+$ returns Lorentzian time as a boundary value. Thus $dt_\varphi=e^{-i\varphi/2} dt$ and $\partial_{t_\varphi}=e^{i\varphi/2}\partial_t$. In particular, the boost flow and its norm become
\begin{equation}\label{eq:ap-complex-boost}
a\bigl(x\partial_{t_\varphi}+t_\varphi\partial_x\bigr)
 =e^{i\varphi/2}\partial_{n_\varphi},\qquad
\partial_{n_\varphi}=a\bigl(x\partial_t+e^{-i\varphi}t\partial_x\bigr),\qquad
 n_\varphi^2=a^2(x^2-t_\varphi^2).
\end{equation}
The canonical spacetime fields remain operators labeled by real $(t,x)$.
The corresponding complexified action is 
\begin{equation}\label{eq:ap-complex-action}
\begin{split}
\mathcal S_{B,\varphi}=\int_M dt\,dx\,\bigg\{&
 e^{-i\varphi/2}\pi\partial_{n_\varphi}\phi
 -\frac{e^{-i\varphi}}{2}\bigg[
 n_\varphi^2\pi^2+\frac{(\partial_\perp\phi)^2}{n_\varphi^2}
 \bigg]\bigg\}\,,
\end{split}
\end{equation}
 We introduce the associated spacetime state as
\begin{equation}\label{eq:ap-Rvarphi}
\mathcal R_\varphi=\frac{1}{Z_\varphi}
e^{i\tau e^{i\varphi/2}\mathcal S_{B,\varphi}},\qquad
Z_\varphi=\Tr\!\left[e^{i\tau e^{i\varphi/2}\mathcal S_{B,\varphi}}\right].
\end{equation}
The factor $e^{i\varphi/2}$ implements the continuation of the integration measure. Thus, at $\varphi=\pi$ we recover the Euclidean construction, $\mathcal R_\pi=\mathcal R_{E,R}$, while the Lorentzian expression $\mathcal R_B$ is formally its boundary value $\varphi\to0^+$.

Consider now the Euclidean normal modes of Eq.~\eqref{eq:expans},
\begin{equation}\label{eq:ap-euclidean-f}
 f_{k,p}(\eta_E,\xi)=e^{-i\omega_k\eta_E+ip\xi},
 \qquad \omega_k=ak\,.
\end{equation}
In Cartesian coordinates introduce $u_\pi=x+it$ and $v_\pi=x-it$. Since
\begin{equation}\label{eq:ap-euclidean-polar}
 u_\pi=\frac{e^{a\xi}}{a}e^{ia\eta_E},\qquad
 v_\pi=\frac{e^{a\xi}}{a}e^{-ia\eta_E},\qquad
 u_\pi v_\pi=x^2+t^2,
\end{equation}
we can write the same modes explicitly as
\begin{equation}\label{eq:ap-euclidean-cartesian}
 f_{k,p}(t,x)=
 \bigl[a^2(x^2+t^2)\bigr]^{ip/(2a)}
 \left(\frac{x-it}{x+it}\right)^{k/2}
 =\bigl(a^2u_\pi v_\pi\bigr)^{ip/(2a)}
 \left(\frac{v_\pi}{u_\pi}\right)^{k/2}.
\end{equation}
Here $u_\pi v_\pi$ is real and positive away from the origin, and $(v_\pi/u_\pi)^*=u_\pi/v_\pi$. Thus
\begin{equation}\label{eq:ap-f-conjugation}
f_{-k,-p}(t,x)= f_{k,p}^*(t,x)\,.
\end{equation}
This simple identity is the starting point for understanding the appearance of biorthogonal modes.
In fact, to continue away from $\varphi=\pi$, define
\begin{equation}\label{eq:ap-uv}
 u_\varphi=x-e^{-i\varphi/2}t,\qquad
 v_\varphi=x+e^{-i\varphi/2}t,
\end{equation}
and retain the branches fixed by the Euclidean endpoint. The analytic continuation of $f_{k,p}$ is then
\begin{equation}\label{eq:ap-g}
 g_{k,p}^{(\varphi)}(t,x)=
 \bigl(a^2u_\varphi v_\varphi\bigr)^{ip/(2a)}
 \left(\frac{v_\varphi}{u_\varphi}\right)^{k/2}.
\end{equation}
For $0<\varphi<\pi$, however, $u_\varphi v_\varphi=x^2-e^{-i\varphi}t^2$ is generally complex, and $(v_\varphi/u_\varphi)^*\neq u_\varphi/v_\varphi$. Thus the Euclidean conjugation identity does not survive in the form $g_{k,p}^{(\varphi)*}=g_{-k,-p}^{(\varphi)}$.

Instead, the correct continuation of $f_{k,p}^*$ is found by first using Eq.~\eqref{eq:ap-f-conjugation} and then continuing the resulting Euclidean mode. Namely, 
\begin{equation}\label{eq:ap-analytic-dual}
 g_{-k,-p}^{(\varphi)}
 =\bar g_{k,p}^{(\varphi)*}
 \neq g_{k,p}^{(\varphi)*},
\end{equation}
where we introduced the dual family, defined to satisfy the previous equation, as follows
\begin{equation}\label{eq:ap-bar-g}
 \bar g_{k,p}^{(\varphi)}(t,x)=
 \bigl(a^2\bar u_\varphi\bar v_\varphi\bigr)^{ip/(2a)}
 \left(\frac{\bar v_\varphi}{\bar u_\varphi}\right)^{-k/2},
 \qquad \bar u_\varphi=u_\varphi^*,\quad
 \bar v_\varphi=v_\varphi^*\,.
\end{equation}
At $\varphi=\pi$ we recover $\bar g_{k,p}^{(\pi)}=g_{k,p}^{(\pi)}=f_{k,p}$ but in general $\bar g_{k,p}^{(\varphi)}\neq g_{k,p}^{(\varphi)}$.
As we further explain below in first quantization language, the reason is that the Euclidean angular generator is Hermitian, whereas its complex-deformed counterpart is not.
They retain, however, the analytically continued biorthogonality relation
\begin{equation}\label{eq:ap-biorthogonality}
 \int_M\frac{dt\,dx}{n_\varphi^2(t,x)}\,
 \bar g_{k,p}^{(\varphi)*}(t,x)g_{k',p'}^{(\varphi)}(t,x)
 =\beta_\varphi\delta_{kk'}\,2\pi\delta(p-p'),
 \qquad \beta_\varphi=-\frac{2\pi i}{a}e^{i\varphi/2}\,.
\end{equation}
One can show that this biorthogonality relation also holds
by direct evaluation for any $0<\varphi\leq\pi$,
independently of the analytic continuation argument.
A corresponding completeness relation can also be understood
in a regularized sense, when acting on sufficiently regular
wave packets. 
The corresponding field expansions take the form
\begin{equation}\label{eq:ap-field-expansion}
\begin{split}
 \phi(t,x)&=\frac{1}{\sqrt{\beta_\varphi}}
 \sum_{k\in\mathbb Z}\int\frac{dp}{2\pi\sqrt{2|p|}}
 \left[g_{k,p}^{(\varphi)}(t,x)c_k(p)
 +\bar g_{k,p}^{(\varphi)*}(t,x)\bar c_k^\dagger(p)\right],\\
 \pi(t,x)&=-\frac{i}{n_\varphi^2(t,x)\sqrt{\beta_\varphi}}
 \sum_{k\in\mathbb Z}\int\frac{dp}{2\pi}\sqrt{\frac{|p|}{2}}
 \left[g_{k,p}^{(\varphi)}(t,x)c_k(p)
 -\bar g_{k,p}^{(\varphi)*}(t,x)\bar c_k^\dagger(p)\right].
\end{split}
\end{equation}
More explicitly, the mode operators are defined by the corresponding projections of the canonical fields:
\begin{equation}\label{eq:ap-inverse-modes}
\begin{split}
 c_k(p)&=\frac{1}{\sqrt{\beta_\varphi}}\int_M
 \frac{dt\,dx}{n_\varphi^2}\,\bar g_{k,p}^{(\varphi)*}(t,x)
 \left[\sqrt{\frac{|p|}{2}}\phi(t,x)
 +\frac{i n_\varphi^2}{\sqrt{2|p|}}\pi(t,x)\right],\\
 \bar c_k^\dagger(p)&=\frac{1}{\sqrt{\beta_\varphi}}\int_M
 \frac{dt\,dx}{n_\varphi^2}\,g_{k,p}^{(\varphi)}(t,x)
 \left[\sqrt{\frac{|p|}{2}}\phi(t,x)
 -\frac{i n_\varphi^2}{\sqrt{2|p|}}\pi(t,x)\right].
\end{split}
\end{equation}
The square root of $\beta_\varphi$ is fixed by continuation from its positive Euclidean value. At $\varphi=\pi$, Eqs.~\eqref{eq:ap-inverse-modes} are precisely the Fourier formulas for $b_k(p)$ and $b_k^\dagger(p)$. For general $\varphi$, however, the second projection is not the Hermitian conjugate of the first: $\bar c_k^\dagger(p)\neq c_k^\dagger(p)$. Nevertheless, the spacetime algebra and Eq.~\eqref{eq:ap-biorthogonality} imply
\begin{equation}\label{eq:ap-mode-algebra}
 [c_k(p),\bar c_{k'}^\dagger(p')]
 =\delta_{kk'}\,2\pi\delta(p-p'),\qquad
 [c_k(p),c_{k'}(p')]=[\bar c_k^\dagger(p),\bar c_{k'}^\dagger(p')]=0.
\end{equation}
We can therefore summarize the continuation of the Euclidean mode expansion as $b_k(p)\longrightarrow c_k(p)$ and $b_k^\dagger(p)\longrightarrow\bar c_k^\dagger(p)$, with the canonical algebra preserved but the ordinary adjoint relation replaced by a biorthogonal one.

Formally, substituting these expansions in Eq.~\eqref{eq:ap-complex-action} yields the continued normal form
\begin{equation}\label{eq:ap-normal-form}
 \mathcal S_{B,\varphi}=
 \sum_{k\in\mathbb Z}\int\frac{dp}{2\pi}
 \left[e^{-i\varphi/2}\omega_k^{(\varphi)}
 -e^{-i\varphi}|p|\right]\bar c_k^\dagger(p)c_k(p),
 \qquad \omega_k^{(\varphi)}=iak e^{-i\varphi/2},
\end{equation}
up to the vacuum contribution. At $\varphi=\pi$, this is Eq.~\eqref{eq:diagsrindler}. The analytic continuation thus provides a direct algebraic route to the biorthogonal mode structure. Establishing convergent traces and their Lorentzian boundary values requires additional analysis, which is not needed for the correlator-based reductions in the main text.

Let us make an observation concerning the relation between the extended modes and the standard Unruh modes. Although our formalism is intrinsically off-shell, with $k$ and $p$ independent, the corresponding on-shell expressions can be recovered through correlators of the quantum action. In particular, evaluating the analytically continued normal functions at the complex on-shell value $k=-i|p|/a$ gives
\begin{equation}
\begin{split}
\frac{1}{\sqrt{4\pi|p|}}
g^{(\varphi)}_{-i|p|/a,p}(t,x)
=\frac{1}{\sqrt{4\pi|p|}}
\left[a\left(x-\sgn(p)t_\varphi\right)\right]^{ip/a}\,,
\end{split}
\end{equation}
allowing us to write, for $t>0$ and $\varphi\to 0^+$,
\begin{equation}
  \frac{1}{\sqrt{4\pi|p|}}
g^{(\varphi)}_{-i|p|/a,p}(t,x)\to   W_p^R(t,x)
=\frac{1}{\sqrt{4\pi|p|}}
\left[a\left(x-\sgn(p)(t-i0^+)\right)\right]^{ip/a}\,.
\end{equation}
For $t<0$ the same expression is obtained by taking
$t_\varphi=e^{i\varphi/2}t$, so that in both cases the real
time axis is approached from below.
Here $W_p^R$ is precisely the standard Unruh mode, constructed by imposing analyticity in the lower complex-time plane. Remarkably, this analytic structure is already present in the off-shell modes of the quantum action. We notice however that the  on-shell condition is recovered  through  correlators, rather than imposed at the level of the normal-mode expansion.\\

It is also interesting to discuss how the appearance of binormal modes can also be understood directly from
the first-quantized generator entering the action, without first
analytically continuing the Euclidean eigenfunctions. Introducing
$p_t=-i\partial_t$ and $p_x=-i\partial_x$, consider
\begin{equation}\label{eq:ap-L-adjoint}
\begin{split}
L_\varphi
&=-xp_t-e^{-i\varphi}tp_x
=i\left(x\partial_t+e^{-i\varphi}t\partial_x\right),\\
L_\varphi^\dagger
&=-xp_t-e^{i\varphi}tp_x
=i\left(x\partial_t+e^{i\varphi}t\partial_x\right).
\end{split}
\end{equation}
Here the adjoint is understood with respect to the ordinary inner
product on the real $(t,x)$ plane, with boundary terms omitted.
At $\varphi=\pi$, $L_\pi$ is the Hermitian Euclidean angular momentum,
whereas $L_\varphi^\dagger\neq L_\varphi$ for $0<\varphi<\pi$.
The normal and binormal functions therefore correspond to
right eigenfunctions of two different operators.

Notice also that the kinematical Hilbert space of this
first-quantized problem is the same as the one associated
with the spacetime degrees of freedom in quantum-time \cite{giovannetti2015quantum}
approaches to relativistic particles \cite{diaz2019historystate,diaz2019history} based on the
Page and Wootters mechanism \cite{page1983evolution}
 and in the worldline formalism
\cite{schubert2001perturbative}. 
In particular, $[t,p_t]=[x,p_x]=i$, with all other
commutators vanishing, so that one has a basis of
orthogonal states $|t,x\rangle$ and, for example,
$\langle t|p_t|t'\rangle=-i\partial_t\delta(t-t')
=i\partial_{t'}\delta(t-t')$.

Since $L_\varphi$ is quadratic in coordinates and momenta, its
diagonalization can be performed using the normal-form construction
of Ref.~\cite{garcia2017spectrum}. Introduce auxiliary oscillator
operators through $t=(a_t+a_t^\dagger)/\sqrt{2}$,
$p_t=(a_t-a_t^\dagger)/(i\sqrt{2})$, and similarly for $x,p_x$,
and define $a_\pm=(a_t\mp ia_x)/\sqrt{2}$.
The required complex canonical transformation can be written as
\begin{equation}\label{eq:ap-first-quantized-modes}
\begin{split}
d_\pm
&=\cos\left(\frac{\pi-\varphi}{4}\right)a_\pm
+i\sin\left(\frac{\pi-\varphi}{4}\right)a_\pm^\dagger,\\
\bar d_\pm^\dagger
&=\cos\left(\frac{\pi-\varphi}{4}\right)a_\pm^\dagger
+i\sin\left(\frac{\pi-\varphi}{4}\right)a_\pm.
\end{split}
\end{equation}
These operators satisfy $[d_\pm,\bar d_\pm^\dagger]=1$, with
the two pairs commuting, but
$\bar d_\pm^\dagger\neq d_\pm^\dagger$ for $0<\varphi<\pi$.
Thus the canonical algebra is preserved while the ordinary adjoint
relation is lost, precisely as in the continuation of the field modes.
The operators $d_\pm$ belong to this auxiliary first-quantized problem
and should not be confused with the field modes $c_k(p)$.

Direct substitution gives the normal form
\begin{equation}\label{eq:ap-L-normal-form}
L_\varphi
=ie^{-i\varphi/2}
\left(\bar d_+^\dagger d_+-\bar d_-^\dagger d_-\right).
\end{equation}
The corresponding number states have right eigenvalues
$\lambda_k^{(\varphi)}=ie^{-i\varphi/2}k$, with
$k=n_+-n_-\in\mathbb Z$.
This recovers the discrete eigenvalue structure directly
from the quadratic operator, independently of the previous analytic
continuation. At $\varphi=\pi$ we recover a normal form for the standard angular momentum operator in the plane $(t_E,x)$, namely $L_E=t_E p_x-xp_{t_E}=a_+^\dag a_+ -a_-^\dag a_-$.

To connect this construction with the previous discussion, notice
that $L_\varphi$ commutes with the dilation $\partial_\perp = a(t \partial_t + x \partial_x)$.
The remaining freedom in its eigenfunctions can therefore be
organized by imposing the additional eigenvalue equation
$\partial_\perp g=ipg$.
Solving these differential equations gives the functions
$g_{k,p}^{(\varphi)}$ introduced above, while the corresponding
equations for the adjoint give $\bar g_{k,p}^{(\varphi)}$.
Explicitly, both families satisfy right eigenvalue equations:
\begin{equation}\label{eq:ap-right-eigenfunctions}
\begin{split}
L_\varphi g_{k,p}^{(\varphi)}
&=\lambda_k^{(\varphi)}g_{k,p}^{(\varphi)}
=ie^{-i\varphi/2}k\,g_{k,p}^{(\varphi)},\\
L_\varphi^\dagger\bar g_{k,p}^{(\varphi)}
&=\lambda_k^{(\varphi)*}\bar g_{k,p}^{(\varphi)}
=-ie^{i\varphi/2}k\,\bar g_{k,p}^{(\varphi)}.
\end{split}
\end{equation}
Both also obey
$\partial_\perp g_{k,p}^{(\varphi)}=ipg_{k,p}^{(\varphi)}$
and
$\partial_\perp\bar g_{k,p}^{(\varphi)}
=ip\bar g_{k,p}^{(\varphi)}$.
These are generalized eigenfunctions, with the independent labels
$k$ and $p$ characteristic of the off-shell construction.
At the Euclidean endpoint the two operators coincide and
$\bar g_{k,p}^{(\pi)}=g_{k,p}^{(\pi)}=f_{k,p}$.
Away from this endpoint, their distinction provides the
first-quantized explanation of the binormal structure obtained
by analytic continuation.
Finally, one can check that the auxiliary normal and binormal vacua are normalizable
for $0<\varphi\leq\pi$, but cease to be so as $\varphi\to0^+$.
The strictly Lorentzian boost generator is Hermitian again and
has a continuous spectrum. The finite-$\varphi$ construction
should therefore not be interpreted as a discrete spectral
decomposition of the unregulated boost generator.
\\

In summary, the analytic continuation interpolates between Euclidean
rotations and Lorentzian boosts, preserving the discrete
 eigenvalue structure of $L_\varphi$ for every
$0<\varphi\leq\pi$. The Euclidean normal-mode construction extends
algebraically along this deformation, but the loss of Hermiticity
of $L_\varphi$ for $0<\varphi<\pi$ requires distinct normal and
binormal partners. Accordingly, the continuation preserves the
canonical algebra while replacing $b_k(p)$ and $b_k^\dagger(p)$
with $c_k(p)$ and $\bar c_k^\dagger(p)$, respectively.
This structure suggests a direct normal-mode approach to the
reductions of $\mathcal R_B$, analogous to the Euclidean
reconstruction in Eqs.~\eqref{eq:quadraticops} and
\eqref{eq:quadraticcorr}, provided the appropriate convergence
prescriptions for the biorthogonal modes are taken into account.

\section{Numerical methods for entropies of reduced spacetime state}
\label{app:numerical-spectrum}

In this Appendix we describe our numerical methods employed in Sections \ref{sec:generaltwrays} and \ref{sec:worldline}.

We begin by describing the numerical regularization used to evaluate the entropies and the spectrum of $\mathcal{T}_{0,\beta/2}$. This differs slightly from the standard correlation-matrix method, in which the scalar field is discretized as a harmonic chain and the entropies are obtained from the corresponding covariance matrices, as in Ref.~\cite{casini2009entanglement}. Here we instead discretize directly the Rindler momentum representation of the thermofield double. This allows us to recover the same continuum scaling while working explicitly with the eigenvalues of the reduced spacetime state.

Let $X=aL_\xi=\log(L/\epsilon)$ denote the dimensionless Rindler length. Since the spectrum depends only on $|p|$, we combine the positive and negative momentum contributions and use a midpoint discretization of the positive axis,
\begin{equation}
 p_j=\left(j+\frac{1}{2}\right)\frac{\pi}{L_\xi},
 \qquad
 r_j=e^{-\beta p_j}
 =\exp\left[-\frac{2\pi^2}{X}\left(j+\frac{1}{2}\right)\right],
 \qquad j=0,1,\ldots .
\end{equation}
The half-integer shift avoids introducing a zero mode. The momentum tower is truncated once $r_j$ falls below a numerical tolerance $\varepsilon_p$. We use $\varepsilon_p=10^{-16}$ and retain the first mode below this value, which corresponds to taking
$j_{\max}=\lceil-\log(\varepsilon_p)X/(2\pi^2)-1/2\rceil$.

For every discrete momentum, the right-wedge density matrix has the geometric spectrum $q_n(p_j)=(1-r_j)r_j^n$, with $n=0,1,\ldots$. The von Neumann and Rényi-$1/2$ entropies can therefore be evaluated without an occupation-number cutoff:
\begin{equation}
\begin{split}
 S_1(X)
 &=
 \sum_{j=0}^{j_{\max}}
 \left[
 -\log(1-r_j)
 -\frac{r_j}{1-r_j}\log r_j
 \right],\\
 S_{1/2}(X)
 &=
 \sum_{j=0}^{j_{\max}}
 \log\left(\frac{1+\sqrt{r_j}}{1-\sqrt{r_j}}\right).
\end{split}
\end{equation}
For large $X$, these sums reproduce the expected continuum behavior
$S_1=X/6+\mathcal O(1)$ and $S_{1/2}=X/4+\mathcal O(1)$, where the constant terms depend on the regulator. Both linear fits shown in Figure \ref{fig:entropies} yield an intercept
of approximately $-\log(2)/2$.

To obtain the spectrum of $\mathcal{T}_{0,\beta/2}$ itself, consider the complete many-body eigenvalues of $\rho_R$,
$w_{\boldsymbol n}=\prod_j(1-r_j)r_j^{n_j}$. There are infinitely many such eigenvalues because every Rindler oscillator has an unbounded bosonic occupation number. We order them as $w_1\geq w_2\geq\cdots$ and retain the largest $D$. 
Let $P_D=\sum_{\alpha=1}^{D}w_\alpha$ be the retained probability and define $\widetilde w_\alpha=w_\alpha/P_D$. 
The normalized rank-$D^2$ approximation to the reduced spacetime state then has spectrum
\begin{equation}
 \operatorname{spec}\left(\mathcal{T}_{0,\beta/2}^{(D)}\right)
 =
 \left\{
 \widetilde w_\alpha,\,
 \pm\sqrt{\widetilde w_\alpha\widetilde w_\gamma}
 \;:\;
 1\leq\alpha<\gamma\leq D
 \right\}.
 \label{eq:numerical-T-spectrum}
\end{equation}
It contains $D(D+1)/2$ positive and $D(D-1)/2$ negative eigenvalues, for a total of $D^2$. No matrix of this dimension needs to be constructed or numerically diagonalized, since its eigenvalues follow directly from the Schmidt probabilities. In this precise sense, the numerical calculation is genuinely an eigenvalue calculation of the truncated $\mathcal{T}_{0,\beta/2}$.

Finally, we evaluate the pseudo-entropy directly as
$S(\mathcal{T}_{0,\beta/2}^{(D)})=-\sum_\lambda\lambda\log\lambda$, using the principal branch of the logarithm. Its real and imaginary parts provide the independent checks
\begin{equation}
 \operatorname{Re}S(\mathcal{T}_{0,\beta/2}^{(D)})
 =
 -\sum_{\alpha=1}^{D}
 \widetilde w_\alpha\log\widetilde w_\alpha,
 \qquad
 \log\left[
 1+\frac{2}{\pi}\operatorname{Im}S(\mathcal{T}_{0,\beta/2}^{(D)})
 \right]
 =
 2\log\sum_{\alpha=1}^{D}\sqrt{\widetilde w_\alpha}.
\end{equation}
Thus the two quantities converge respectively to $S_1$ and $S_{1/2}$ as $D$ is increased. In Figure \ref{fig:entropies} the values obtained at finite $D$ correspond to the black circles and squares.
In that numerical evaluation we use $D=1024$. One may verify convergence through the retained probability $P_D$; for example, at $aL_\xi=16$ for $D=512$ one finds $P_D\simeq0.9999187$ while for $D=1024$, $P_D\simeq 0.9999874$. The convergence to the value of the entropy $S_{1/2}$ is however rather slow, with the latter value of $D$ leading to an error of $-6\times 10^{-2}$ at the same $aL_\xi$. \\

Consider now the numerics of Section \ref{sec:worldline}. While the methods used in Figure \ref{fig:worldline-numeric-inout} are explained in the main text section, Figure \ref{fig:worldline-numeric-resolved} contains additional subtleties reported here. In particular, let us explain how we infer the limit $\epsilon\to0$ at fixed elapsed time
$t=\mathcal T/\sigma$. At $\xi_0=0$, the ray spacing satisfies
$\epsilon/\sigma=t/(N-1)$. For $0<t\leq64$ we use four even ray
counts, $N=M,2M,4M,8M$. The base count $M$ takes the values
$48,88,128,192,280$ on successive intervals ending at
$t=4,12,24,40,64$, respectively. Thus, for example, $t=2$ and
$t=4$ use the same ray counts, with twice the spacing at $t=4$.
For $64<t\leq256$, we keep four spacings fixed and add rays as
the duration increases. Specifically, we take $t=256k/513$ and
$N=1+rk$, with $k=129,131,\ldots,513$ and $r=5,9,17,33$.
Each $r$ then gives a fixed spacing $\epsilon/\sigma=256/(513r)$,
so the same grid can be reused across durations. This is done for optimization purposes. 

The extrapolation is the same in both regimes. At each fixed $t$,
we interpolate $\operatorname{Re}S_2$ at the three finest spacings
with a quadratic in $\epsilon/\sigma$ and take its intercept at
$\epsilon=0$ as the plotted value. Repeating the extrapolation
with the three coarsest spacings gives a convergence check.

Let us now comment on the evaluation of the momentum integrals. We divide the momentum interval $[\mu,U]$ into panels and use
24-point Gauss-Legendre quadrature on each panel. Starting at the
infrared cutoff $u=\mu$, we take the first panel to have width $\mu$
and double the width of each successive panel, subject to a maximum
width $h$. Once the width reaches $h$, we keep it fixed. The final
panel ends at $U$.
We set $h=0.65$ at short times and reduce it to $12/t_{\max}$
whenever this latter value is smaller than $h$. This ensures that the phase
$u t_{\max}$ varies by at most $12$ radians across each panel.
For example, when $\mu=0.01$ and $t_{\max}=256$, the successive
panel widths are $0.01$, $0.02$, $0.04$, and then
$h=12/256=0.046875$ for all remaining panels up to the final one.

We checked the momentum integration at four $N$
points by increasing the number of nodes per panel from $24$ to $32$
and the upper limit from $U=11$ to $U=13$. The largest change in
$\operatorname{Re}S_2$ at these points was below $2\times10^{-11}$.

We also checked the sensitivity of the late-time slope to the fit
interval. At $\sigma T_R=1/4$, shifting the fit from $192\leq t\leq256$
to $128\leq t\leq192$ changed the slope by less than $5\times10^{-6}$
for both $\sigma p_{\rm IR}=10^{-4}$ and $10^{-5}$.

\begingroup\raggedright

\end{document}